\documentclass[11pt]{article}

\usepackage[T1]{fontenc}

\usepackage[usenames,dvipsnames]{xcolor}
\definecolor{Maroon}{rgb}{0.15,0.33,0.52}
\definecolor{Mahogany}{rgb}{0.65,0.0975,0.0845}

\usepackage{amsmath, amssymb,amsthm}

\numberwithin{equation}{section}
\theoremstyle{plain}
\newtheorem{theorem}{Theorem}

\usepackage{bm,environ,mathrsfs,array,arydshln}
\usepackage[mathcal]{euscript}
\usepackage{mathabx}

\usepackage{graphicx,epsfig,epic}
\usepackage{subcaption,wrapfig}
\usepackage{tikz}
\usetikzlibrary{arrows.meta,calc,intersections,decorations.pathmorphing,decorations.markings}
\usepackage{tikz-feynman} 
\allowdisplaybreaks

\usepackage{framed}						% for shaded equations \begin{shaded} + \end{shaded} or \bs + \es
\definecolor{shadecolor}{rgb}{0.9996078, 0.984314, 0.960784}
\definecolor{framecolor}{rgb}{0,0,0}
\definecolor{TFTitleColor}{RGB}{1,1,1}
\definecolor{TFFrameColor}{RGB}{249	218	181}		
\definecolor{TFFrameColor}{RGB}{230 230 230 }

\newenvironment{frshaded}{%
    \MakeFramed {\FrameRestore}}%
    {\endMakeFramed}

\definecolor{newgreen}{RGB}{0,110,60}

\newif\ifshowcomments \showcommentstrue    % \showcommentsfalse hides all comments
\definecolor{MBcol}{RGB}{200,0,140}         % magenta

\usepackage{mdframed}

\definecolor{lightpeach}{RGB}{255, 247, 235}
\definecolor{mediumpeach}{RGB}{166, 83,1}

\newmdenv[
  backgroundcolor=lightpeach,%gray!5,
  linecolor=mediumpeach,%gray!40,
  roundcorner=5pt,
  innerleftmargin=8pt,
  innerrightmargin=8pt,
  innertopmargin=6pt,
  innerbottommargin=6pt,
]{remarkbox}

\usepackage{jheppub}
\usepackage{needspace}
\hypersetup{colorlinks=true,linkcolor=Maroon,citecolor=Maroon,urlcolor=Maroon}

\newcommand{\bs}{\begin{frshaded}}			% framed with background in shadecolor 
\newcommand{\es}{\end{frshaded}\noindent}

\def\ba#1\ea{\begin{align}#1\end{align}}		         %  clever way to bypass a known problem...
\newcommand{\be}{\begin{equation}}
\newcommand{\ee}{\end{equation}}
\newcommand{\bea}{\begin{equation} \begin{aligned}} 
\newcommand{\eea}{\end{aligned} \end{equation}}
\newcommand{\mc}{\mathcal }

\newcommand{\la}{\label}
\newcommand{\eps}{\varepsilon}

\DeclareMathOperator{\Tr}{\text{Tr}}
\DeclareMathOperator{\tr}{\text{tr}}

\newcommand{\gym}{g_{\scalebox{0.45}{\text{YM}}}}

\newcommand{\HI}{\mathcal{I}}        % alternatives: \mathbb{I}, \mathrm{I\!I}, \mathsf{II}

\newcommand{\sS}{\mathsf S}                 % shift on the lattice of modes (sections 5, app. C)
\newcommand{\CT}{\mathop{\mathrm{CT}}}          % constant term

\begin{document}

\title{Giant graviton expansions with Wilson lines: the Schur index and the Neumann half-index}
\author[a,b]{E. Alfinito}
\author[a,b]{and M. Beccaria}
\affiliation[a]{Universit\`a del Salento,
Dipartimento di Matematica e Fisica
\textit{Ennio De Giorgi},
Via Arnesano, I-73100 Lecce, Italy}
\affiliation[b]{INFN, Sezione di Lecce,
Via Arnesano, I-73100 Lecce, Italy}
\emailAdd{matteo.beccaria@le.infn.it}
\abstract{
The finite-$N$ corrections to the Schur index of $\mc N=4$ SYM with gauge group $U(N)$ admit an expansion in giant gravitons (giants), D3-branes wrapped on a three-sphere of $S^5$. A set of $K$ coincident giants contributes the index of the $U(K)$ gauge theory on the branes times a factor $t^{KN}$, where $t$ is one of the two fugacities of the index. We prove this expansion for the index decorated with any number of supersymmetric Wilson lines in any representations: the strings attached to the lines either join them in pairs, as at large $N$, or end on the giants, where their ends are lines of the $U(K)$ theory. The result holds order by order in the other fugacity at fixed $t$, and more generally for any single-letter index, in particular for a deformation of the Schur index by a further fugacity and for the half-index of the gauge theory with the Neumann boundary condition. When the two fugacities are instead small at fixed ratio, the Schur index has a second expansion, with giants wrapped on two different three-spheres (two species of giants); we prove this second expansion with lines as well, by a free-fermion argument. The result also applies to the Schur index with a bare 't~Hooft line, where D1-branes take the place of the strings: it proves the expansion recently proposed for it, order by order in the number of D1-branes. For the half-index with any number of pairs of fundamental boundary lines, we sum the expansion over all giants exactly, at any $N$: the result is a weighted sum of partition functions of free gases of giants. When the half-index depends on a single fugacity, the sum over all giants is a Fredholm determinant, which reproduces the half-index for up to $N+1$ pairs of lines.
}

\maketitle

%%%%%%%%%%%%%%%%%%%%%%%%%%%%%%%%%%%%%%%%%%%%%%%%%%%%%%%%%
\section{Introduction}
\label{sec:intro}

The superconformal index of $\mc N=4$ SYM with gauge group $U(N)$ does not depend on the coupling, and can therefore be compared with the
dual string theory on $AdS_5\times S^5$. We consider its Schur specialisation \cite{Gadde:2011ik,Gadde:2011uv}, which depends on the
fugacities $t$ and $u$ of two R-charges (an angular momentum on $S^3$ has fugacity $Q=tu$). At large $N$ it is the index of the gas of supergravity modes
\cite{Kinney:2005ej}. At finite $N$, at each order of its expansion in $u$, it differs from this limit by terms of order $t^{KN}$,
$K=1,2,\dots$ \cite{Arai:2019SFold,Arai:2020SchurAdS,Gaiotto:2021GGE}. These are attributed to D3-branes wrapped on a three-sphere of
$S^5$. Such a brane is a \emph{giant graviton}, or giant for short: a graviton with angular momentum of order $N$ on $S^5$ expands into it
\cite{McGreevy:2000cw,Grisaru:2000zn}. The term of order $t^{KN}$ is the contribution of $K$ coincident giants. Its coefficient is the index of the $U(K)$ gauge theory on the branes, analytically continued to 
unphysical values of the fugacities, such as $t^{-1}$ in place of $t$. This organisation of the index as a sum over the number of giants is what is usually called a giant graviton expansion.

The superconformal index can be decorated with half-BPS Wilson lines \cite{Gang:2012yr}, and in its Schur specialisation several lines can be placed on a great circle of $S^3$ \cite{Drukker:2015spa,Cordova:2016uwk}. In the dual string theory a
line is the boundary of a fundamental string, and at large $N$ the lines are joined in pairs by strings \cite{Gang:2012yr}. At
finite $N$ a string can also end on the giants, since a fundamental string can end on a D3-brane. The question we address is how the
Wilson lines enter the giant graviton expansion.

For the Schur index an answer was proposed from the string side in \cite{Imamura:2024LineGGE,Imamura:2024GeneralWilson}: both possibilities occur in each term with giants, and the end of a string on the giants is a line of the gauge theory on the branes. We call the strings that join two lines, as at large $N$, free strings. Each free string contributes a factor to the index, which we call its weight, and so does each end of a string on the giants. The weights were obtained by counting the fluctuation modes of the strings. Two further factors were fixed by comparison with the gauge theory: a sign for each string end, and a factor $t^{-1}$ for each pair of string ends ($t^{-k}$ for strings wound $k$ times around the time circle). The latter factor was later related to a Casimir energy of the string \cite{Beccaria:2024lbt}. The proposals were tested numerically at small $N$ in \cite{Imamura:2024LineGGE,Imamura:2024GeneralWilson,Beccaria:2024SchurLineGGE}; an analytic derivation was available only for the one-giant terms \cite{Beccaria:2024SchurLineGGE}.

Without lines the giant graviton expansion has been proved recently \cite{Huang:2026GGE}. It had been proved earlier \cite{Hatsuda:2024ETW} for the half-index of $\mc N=4$ SYM on a half-space with the Neumann boundary condition, the Neumann half-index for short, which counts the local operators on the boundary. For the half-index with lines, only the case of one pair of fundamental lines was known: it follows from a formula written for the deformed Schur index, a deformation of the Schur index by one more fugacity \cite{Hatsuda:2025DeformedSchur}.

In this paper we prove the giant graviton expansion with an arbitrary set of Wilson lines. All the indices
that we consider (the Schur index, its deformation and the Neumann half-index) are unitary matrix integrals of the form
\be
\label{eq:introZ}
Z_N[\varphi;\mc O]=\int_{U(N)}dU\,\exp\Big(\sum_{k\ge1}\frac{\varphi_k}{k}\,\Tr U^k\,\Tr U^{-k}\Big)\,\mc O(U),
\ee
where $dU$ is the Haar measure of $U(N)$, normalised to unit volume; $\varphi_k$ is the single-letter index, the index of the elementary fields and their derivatives (the letters) with all the fugacities raised
to the power $k$; and $\mc O(U)$ is an insertion. Our first result holds for any $\varphi_k$. Since the fugacity $t$ counts the giants, we separate it by writing
$\varphi_k=t^k+(1-t^k)\gamma_k$, which defines $\gamma_k$, and we set
\be
\label{eq:introfg}
f_k=\frac{1}{1-\varphi_k},\qquad g_k=\frac{1}{1-\gamma_k},\qquad\hat\varphi_k=1-\frac{(1-t^k)(1-t^{-k})}{1-\varphi_k}.
\ee
All the insertions of lines are generated by the sources $a_k$, $b_k$ of the traces $p_k(U)=\Tr U^k$ and $p_k(U^{-1})$.\footnote{Since the characters are polynomials in the traces, the coefficients of the sources give any number of lines in any representations.} We find
(Theorem~\ref{thm:general})
\be
\label{eq:introgeneral}
\begin{aligned}
\frac{Z_N\big[\varphi;\,e^{\sum_k(a_kp_k(U)+b_kp_k(U^{-1}))}\big]}{Z_\infty[\varphi]}
=\;&\exp\Big(\sum_{k\ge1}k\,a_kb_k\,f_k\Big)\;\sum_{K\ge0}t^{KN}\\
&\times Z_K\Big[\hat\varphi;\,\exp\Big(-\sum_{k\ge1}g_k\,t^{-k/2}\big(a_k\,p_k(V^{-1})+b_k\,p_k(V)\big)\Big)\Big],
\end{aligned}
\ee
with $V\in U(K)$ and $Z_\infty[\varphi]=\lim_{N\to\infty}Z_N[\varphi;1]$. The prefactor is the large-$N$ result, the contribution of the free strings, and it does not depend on the number $K$ of giants, over which the sum runs. The index on the $K$ giants is a matrix integral of the same form, with single-letter index $\hat\varphi$, and its insertion describes the
strings that end on the giants. The end of a string attached to a line of winding $k$, i.e.\ to a factor $p_k(U)$ or $p_k(U^{-1})$, is a line of the same winding in the $U(K)$ theory, with weight
$-g_k\,t^{-k/2}$. The identity holds order by order in the $\gamma_k$ and in the sources; the coefficient of $t^{KN}$ is a rational
function of $t$, given by the $U(K)$ integral for $|t|>1$. At each order in the $\gamma_k$ and in the sources, the sum over $K$ converges for $|t|<1$. For the Schur index, (\ref{eq:introgeneral}) proves the proposals above for this expansion: the sign of each string end and the factor $t^{-k}$ of a pair of ends
come out of the proof, as the minus sign and the factor $t^{-k/2}$ of the insertion.

\begin{figure}[t]
\centering
\begin{tikzpicture}[font=\footnotesize,>={Stealth[length=2mm]},
  box/.style={draw,rounded corners=2pt,align=center,inner sep=5pt},
  lab/.style={font=\scriptsize,fill=white,inner sep=1.5pt}]
% indices
\node[box,text width=3.3cm] (D) at (0,0) {deformed Schur index\\ $I_N(t,u;Q)$};
\node[box,text width=3.3cm] (H) at (-5.15,0) {Neumann half-index\\ $\HI_N(Q,t)$};
\node[box,text width=3.3cm] (S) at (5.15,0) {Schur index\\ $I_N(t,u)$};
\draw[->] (D)--node[lab]{$u=0$}(H);
\draw[->] (D)--node[lab]{$Q=tu$}(S);
% Theorem 1
\node[box,text width=13.6cm,inner sep=6pt] (T1) at (0,-1.95) {\textbf{Theorem 1}: one species of giants, any single-letter index\\[3pt]
\mbox{$\displaystyle\text{free-string factor}\;\times\;\sum_{K\ge0}t^{KN}\,\big[\,U(K)\text{ theory on the giants, with the string ends as its lines}\,\big]$}};
\draw[->] (D.south)--(D.south|-T1.north);
\draw[->] (H.south)--(H.south|-T1.north);
\draw[->] (S.south)--(S.south|-T1.north);
% row 3
\node[box,text width=5.0cm,inner sep=6pt,anchor=north] (R) at (-4.3,-3.75) {\textbf{Half-index with lines} (section~\ref{sec:half})\\[3pt]
one giant, all giants, \mbox{the unrefined point $t=Q^{1/2}$}};
\node[box,text width=7.8cm,inner sep=6pt,anchor=north] (T2) at (2.9,-3.75) {\textbf{Theorem 2}: two species of giants\\[3pt]
\mbox{$\displaystyle\text{free-string factor}\;\times\sum_{K,L\ge0}t^{KN}u^{LN}Q^{KL}\,\big[U(K)\big]\,\big[U(L)\big]$}};
\draw[->] (R.north|-T1.south)--node[lab]{$u=0$}(R.north);
\draw[->] (S.east)--++(0.55,0)|-(T2.east);
\end{tikzpicture}
\caption{The indices studied in this paper and the two expansions with Wilson lines. Theorem~\ref{thm:general} holds for the
deformed Schur index and its two special cases; Theorem~\ref{thm:double} only for the Schur index. The half-index is worked out
explicitly in section~\ref{sec:half}.}
\label{fig:summary}
\end{figure}
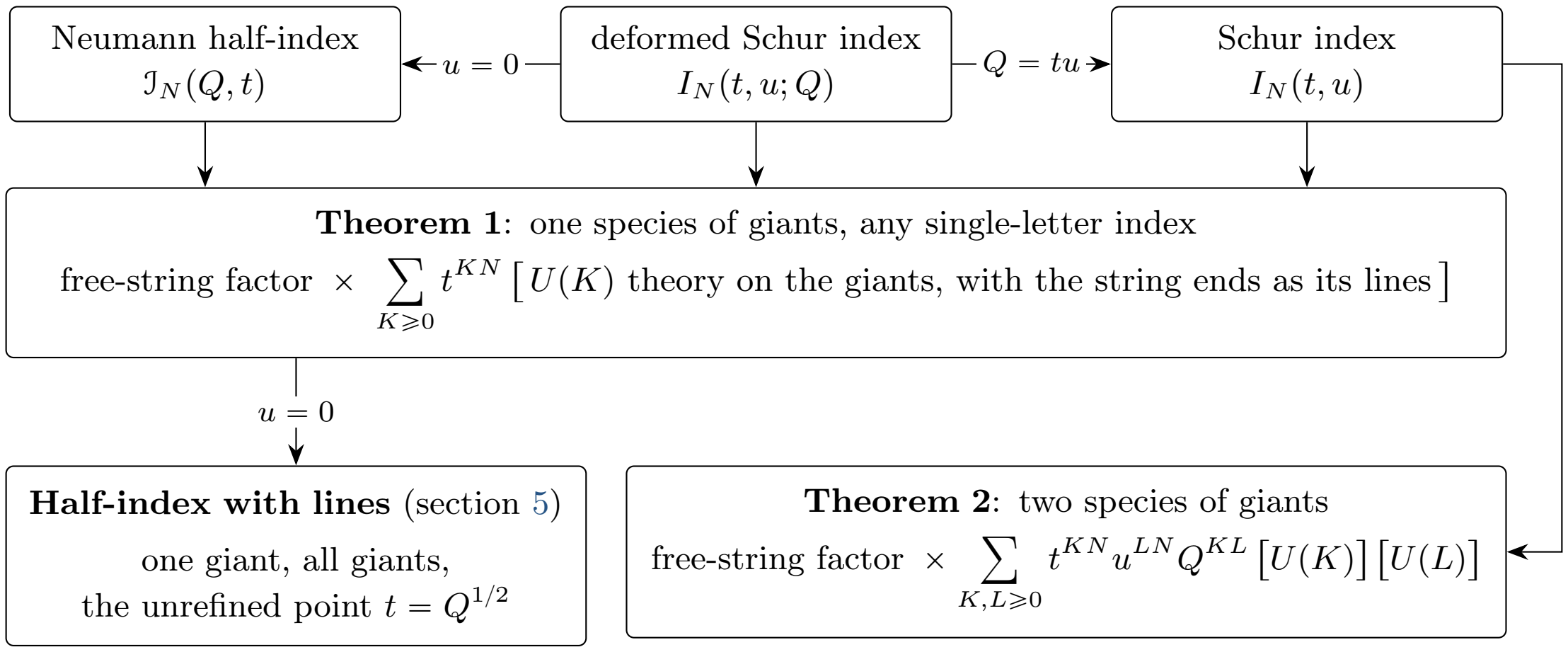

When $t$ and $u$ are small at fixed ratio, the Schur index has a second expansion, symmetric in $t$ and $u$, with two species of
giants wrapped on two different three-spheres \cite{Arai:2020SchurAdS}. Our second result (Theorem~\ref{thm:double}) is this expansion with lines, which we prove taking the case without lines of
\cite{Huang:2026GGE} as input. Writing $I_N(t,u)$ for the Schur index of $U(N)$ and $I_N[\mc O](t,u)$ for the index with an
insertion, we find
\be
\label{eq:introdouble}
\begin{aligned}
\frac{I_N\big[e^{\sum_k(a_kp_k(U)+b_kp_k(U^{-1}))}\big](t,u)}{I_\infty(t,u)}=\;&\exp\Big(\sum_{k\ge1}k\,a_kb_k\,f_k\Big)\sum_{K,L\ge0}t^{KN}u^{LN}Q^{KL}\\
&\times I_K\big[E^{(t)}(V)\big](t^{-1},Q)\;I_L\big[E^{(u)}(W)\big](u^{-1},Q).
\end{aligned}
\ee
Here $I_K(t^{-1},Q)$ and $I_L(u^{-1},Q)$ are the Schur indices of the theories on the two species. The insertion $E^{(t)}$ is that of
(\ref{eq:introgeneral}) for the Schur index, where $g_k=(1-Q^k)/(1-u^k)$, and $E^{(u)}$ is its image under $t\leftrightarrow u$. The string attached to a line can now end on giants of either species, while the free strings give the same prefactor as in (\ref{eq:introgeneral}).\footnote{Eq.~(\ref{eq:introdouble}) is an identity of series in $\eps$, with $t=\eps t_0$ and $u=\eps u_0$.} In both expansions the free strings do not feel the giants: whatever the number and the species of the giants, a free string has the weight that it has at large $N$, and the giants act on the lines only through the strings that end on them. The expansion (\ref{eq:introdouble}) was proposed in \cite{Imamura:2024LineGGE,Imamura:2024GeneralWilson} and tested there for small representations; we prove it for all of them. Theorem~\ref{thm:double} holds for any sources. With those of a bare 't~Hooft line, in whose expansion D1-branes take the place of the strings, it proves, order by order in the number of D1-branes, the expansion of the Schur index proposed in \cite{Imamura:2026TubularD3} (section~\ref{sec:d1}). The two theorems concern different expansions of the same function: (\ref{eq:introgeneral}) is an expansion in powers of $u$ at fixed $t$, as in the first paragraph, and contains only the first species. The indices and the two theorems are summarised in figure~\ref{fig:summary}.

The proofs of Theorems~\ref{thm:general} and \ref{thm:double} are different. That of Theorem~\ref{thm:general} is a direct extension of the proof of \cite{Huang:2026GGE} for the case without lines: at $N=\infty$ the traces are
free bosons, each giant is a vertex operator, and the lines are sources for the bosons. The contraction of two sources, which gives the free-string factor, does not involve the vertex operators. That of Theorem~\ref{thm:double} is harder. It uses the free-fermion form of the Schur index, in which the index is the partition function of a gas of free fermions whose Fermi sea has two edges, one for each fugacity, and the fermions of the two species of giants fill the states that the sea leaves empty. At each edge a redefinition of the fermions moves the lines onto the giants, which fixes the weights of the string ends. Its Jacobian on the infinite lattice is an anomaly localised at the edge, and the anomalies of the two edges add up to the exponent of the free-string factor (section~\ref{sec:doublederiv}). With a single edge the redefinition is the elimination of vertex operators in a thermal trace \cite{Okounkov:2003Schur,Betea:2018Periodic}, familiar from the periodic Schur process \cite{Borodin:2007Periodic}. We did not find the case of two edges at different temperatures in the literature.

Beyond the two theorems, we work out the consequences of Theorem~\ref{thm:general} for the Neumann half-index with lines on the boundary. The gauge theory on the half-space is the simplest holographic setting with a boundary, and the expansion of its half-index can be made explicit, since the indices on the giants are rational functions. In the brane construction of the Neumann boundary condition the $N$ D3-branes end on a single
NS5-brane, and the giants sit in the end-of-the-world region of the dual geometry, where the space closes off near the five-brane
\cite{Hatsuda:2024ETW}. For $n$ pairs of fundamental lines the one-giant term is
given by a Laguerre polynomial in the weight of a pair of string ends relative to a free string, and the two-giant term is given in closed form. The sum over all
giants, obtained from the norms of the Macdonald polynomials, is a weighted sum of partition functions of free gases of giants, one for each component of the insertion in the basis of these 
polynomials.\footnote{We show that the half-index with lines is the vacuum expectation value of an operator
that sums over the giants, and that the deformed Schur index with lines is a weighted trace of the same operator.} At $t=Q^{1/2}$ (the unrefined point), where the half-index depends on a single fugacity, the theory on the giants is a matrix quantum mechanics. The eigenvalues of its holonomy, one for each giant, are free fermions, as in any gauged matrix model, and the lines deform their Fermi sea. The sum over the giants is then a Fredholm determinant, which reproduces the half-index for up to $N+1$ pairs of lines.

On the string side, the weights of the half-index differ from those of the Schur index by one missing letter, that of the scalar
frozen at the boundary: for the free string, as found in \cite{Gorbenko:2026zcu}, and for each string end. For the Neumann boundary condition these weights cannot be obtained from a semiclassical string: the dual string sits
in the throat of the single NS5-brane, where the geometry is curved on the string scale \cite{Gorbenko:2026zcu}.

The paper is organised as follows. Section~\ref{sec:background} collects the background and fixes the notation.
Section~\ref{sec:general} contains Theorem~\ref{thm:general} and a solvable example, and section~\ref{sec:double} Theorem~\ref{thm:double}, with examples and the application to D1-branes. Section~\ref{sec:half} is devoted to the half-index. Section~\ref{sec:string} contains some comments on the string side, and section~\ref{sec:discussion} a summary and open problems. The proofs of the two theorems are in appendices~\ref{app:general} and \ref{app:double}, the second using properties of a Fermi sea with two edges at different temperatures that are proved in appendix~\ref{app:twoedge}; appendix~\ref{app:conventions} gives our conventions and appendix~\ref{app:gas}
the details of the gas of giants.

%%%%%%%%%%%%%%%%%%%%%%%%%%%%%%%%%%%%%%%%%%%%%%%%%%%%%%%%%
\section{Background: indices, Wilson lines and giant graviton expansions}
\label{sec:background}
In this section we collect what is needed about the indices, the Wilson lines and the giant graviton expansions, and we fix
the notation. Throughout, the gauge theory is $\mc N=4$ SYM with gauge group $U(N)$.

\subsection{The Schur index and its deformation}

The superconformal index of $\mc N=4$ SYM counts, with signs, the local operators annihilated by one supercharge
\cite{Kinney:2005ej,Romelsberger:2005eg}. It is the trace
\be
\label{eq:tracedef}
I_N=\mathrm{tr}\,(-1)^F\,Q^{J_1}\,p^{J_2}\,t^{R_x}\,u^{R_y}\,v^{R_z},\qquad Q\,p=t\,u\,v ,
\ee
over all the states of the theory on $S^3$, where $J_1,J_2$ are the two angular momenta and $R_x,R_y,R_z$ the three R-charges, in the
notation of \cite{Imamura:2022AnalyticGG}. The constraint on the fugacities makes the operator in the trace commute with the supercharge, so that the states cancel in pairs, except those that represent the cohomology of the supercharge \cite{Kinney:2005ej}.
Since the index does not depend on the coupling it can be computed in the free theory, where it is an integral over the holonomy
$U\in U(N)$ of the gauge field around the time circle \cite{Kinney:2005ej}, of the form (\ref{eq:introZ}) without insertion. There $\varphi_k$ is the single-letter index: $\varphi_1$ is the trace (\ref{eq:tracedef}) over the elementary adjoint fields and their derivatives, $\varphi_1=1-(1-t)(1-u)(1-v)/\big((1-p)(1-Q)\big)$, and $\varphi_k$ is the same function of the $k$-th powers of the fugacities. For short, we also call $\varphi_k$ the letter of the index.

We work on the slice $v=p=0$, where the constraint is satisfied for any $t$, $u$, $Q$. The index on this slice was studied in \cite{Hatsuda:2025DeformedSchur}, where it is called the
deformed Schur index (the same slice was considered for other gauge groups in \cite{Spiridonov:2010qv}):
\be
\label{eq:deformed}
I_N(t,u;Q)=\int_{U(N)}dU\,\exp\Big(\sum_{k\ge1}\frac{\varphi_k}{k}\,\Tr U^k\,\Tr U^{-k}\Big),\qquad
\varphi_k=1-\frac{(1-t^k)(1-u^k)}{1-Q^k}.
\ee
The notation is that of \cite{Hatsuda:2025DeformedSchur}, with our $Q$ in place of $q$ there. The
two variables $t$ and $u$ are the fugacities of two adjoint scalars and the index is symmetric under their exchange. The variable $Q$, the fugacity of the angular momentum $J_1$, plays
a different role: in the exact formulas it is the base of the Pochhammer symbols (appendix~\ref{app:conventions}). The slice contains
the cases we are interested in, listed in table~\ref{tab:points}.
\begin{itemize}
\item $Q=tu$, which we call the Schur point: the Schur index \cite{Gadde:2011ik,Gadde:2011uv} with its flavour fugacity, which we write $I_N(t,u)$. Here the
trace (\ref{eq:tracedef}) becomes $I_N(t,u)=\mathrm{tr}\,(-1)^F Q^{J_1}t^{R_x}u^{R_y}$, and the unflavoured index is at $t=u=Q^{1/2}$.
\item $u=0$: the half-index of $\mc N=4$ SYM on a half-space with the Neumann boundary condition, described in
section~\ref{sec:bghalf}. By the symmetry, $t=0$ gives the same function.
\item $Q=0$: the index that counts the $\tfrac14$-BPS operators, with $\varphi_k=t^k+u^k-t^ku^k$.
\item $u=Q$: here $\varphi_k=t^k$, and the index counts the $\tfrac12$-BPS operators made of one adjoint scalar, $I_N=1/(t;t)_N$.
\end{itemize}

\begin{table}[ht]
\centering
\small
\renewcommand{\arraystretch}{1.35}
\begin{tabular}{llll}
\hline
 & condition & letter $\varphi_k$ & large $N$\\
\hline
deformed Schur index & --- & $1-\dfrac{(1-t^k)(1-u^k)}{1-Q^k}$ & $\dfrac{(Q;Q)_\infty}{(t;t)_\infty(u;u)_\infty}$\\[2mm]
Schur index & $Q=tu$ & $\dfrac{t^k+u^k-2t^ku^k}{1-t^ku^k}$ & $\dfrac{(tu;tu)_\infty}{(t;t)_\infty(u;u)_\infty}$\\[2mm]
unflavoured Schur index & $t=u=q$, $Q=q^2$ & $\dfrac{2q^k}{1+q^k}$ & $\dfrac{(q^2;q^2)_\infty}{(q;q)_\infty^2}$\\[2mm]
Neumann half-index & $u=0$ & $\dfrac{t^k-Q^k}{1-Q^k}$ & $\dfrac{(Q;Q)_\infty}{(t;t)_\infty}$\\[2mm]
half-index, unrefined point & $u=0$, $t=q$, $Q=q^2$ & $\dfrac{q^k}{1+q^k}$ & $\dfrac{(q^2;q^2)_\infty}{(q;q)_\infty}$\\[2mm]
$\tfrac14$-BPS operators & $Q=0$ & $t^k+u^k-t^ku^k$ & $\dfrac{1}{(t;t)_\infty(u;u)_\infty}$\\[2mm]
$\tfrac12$-BPS operators & $u=Q$ & $t^k$ & $\dfrac{1}{(t;t)_\infty}$\\
\hline
\end{tabular}
\caption{The special cases of the deformed Schur index $I_N(t,u;Q)$ used in the paper, with their single-letter index and their
large-$N$ limit (\ref{eq:Iinf}); the unrefined point of the half-index is defined in section~\ref{sec:bghalf}.}
\label{tab:points}
\end{table}

At large $N$ the traces $\Tr U^k$ become independent Gaussian variables \cite{DiaconisShahshahani:1994} and the integral gives
\be
\label{eq:Iinf}
I_\infty(t,u;Q)=\prod_{k\ge1}\frac{1}{1-\varphi_k}=\frac{(Q;Q)_\infty}{(t;t)_\infty(u;u)_\infty} .
\ee
At $Q=tu$ this is the index of the gas of supergravity modes in $AdS_5\times S^5$ \cite{Maldacena:1997re,Gubser:1998bc,Witten:1998qj,Kinney:2005ej}, whose one-particle states are
counted by $t/(1-t)+u/(1-u)-Q/(1-Q)$.

At finite $N$ the integral (\ref{eq:deformed}) is known exactly in two forms. For general $Q$ it is a sum over partitions, obtained with
Macdonald polynomials \cite{Hatsuda:2025DeformedSchur}. At the Schur point it is the partition function of a gas of free fermions,
found in \cite{Bourdier:2015Schur} for $t=u$ and in \cite{Hatsuda:2022N2starSchur} for general $t$, $u$. Wilson lines were included in
this description in \cite{Drukker:2015spa} for $t=u$ and in \cite{Hatsuda:2023N2star} for general $t$, $u$. The free fermions are
used in section~\ref{sec:double} and appendix~\ref{app:double}. The Hall--Littlewood functions, which are the limit $Q=0$ of the Macdonald polynomials (appendix~\ref{app:conventions}), are used in section~\ref{sec:general} and appendix~\ref{app:general}, and the Macdonald polynomials in section~\ref{sec:half}.

\subsection{The Neumann half-index}
\label{sec:bghalf}

$\mc N=4$ SYM can be put on a half-space with boundary conditions that preserve half of the supersymmetry
\cite{Gaiotto:2008sa}. With the Neumann boundary condition the gauge field obeys Neumann conditions, $F_{\perp\mu}=0$ at the
boundary: it is not fixed there, and the whole gauge group $U(N)$ acts on the boundary. Of the six scalars, three are frozen at
the boundary and three fluctuate. In the brane construction of \cite{Hanany:1996ie}, the Neumann boundary condition is realised by $N$ D3-branes ending on a
single NS5-brane, and it is S-dual to the regular Nahm pole boundary condition, D3-branes ending on a single D5-brane
\cite{Gaiotto:2008ak}. The half-index counts the local operators at the boundary that are annihilated by a supercharge preserved by
the boundary condition \cite{Gaiotto:2019Corner}. For the Neumann boundary condition it is again an integral over the holonomy, in
which only the fields that fluctuate at the boundary contribute \cite{Gaiotto:2019Corner}. We write it in the form of eq.~(3.17) of
\cite{Hatsuda:2024ETW},\footnote{In the variables $(q,\mathsf t)$ of that paper, $Q=q$ and
$t=q^{1/2}\mathsf t^{-2}$, where $\mathsf t$ is the fugacity of the difference of the Cartan generators of the two $SU(2)$
R-symmetries preserved by the boundary. }
\be
\label{eq:halfindexdef}
\HI_N(Q,t)=\frac{1}{N!}\,\frac{(Q;Q)_\infty^N}{(t;Q)_\infty^N}\oint\prod_{i=1}^N\frac{dz_i}{2\pi iz_i}\;
\prod_{i\ne j}\frac{(z_i/z_j;Q)_\infty}{(t\,z_i/z_j;Q)_\infty} .
\ee
The integrand of (\ref{eq:halfindexdef}) is the weight function of the Macdonald polynomials
with parameters $(Q,t)$ (appendix~\ref{app:conventions}). Writing (\ref{eq:halfindexdef}) as an
integral over $U(N)$ of the form (\ref{eq:introZ}), one finds the single-letter index $\varphi_k=(t^k-Q^k)/(1-Q^k)$: the half-index is the deformed index at $u=0$,
$\HI_N(Q,t)=I_N(t,0;Q)$ \cite{Hatsuda:2025DeformedSchur}. The arguments of $\HI_N$ are in the order of the Macdonald parameters. The index $I_N(t,u;Q)$ at $u\neq0$, and in particular the Schur index, is that of the theory on the whole space: we call it the full index, as opposed to the half-index.

The half-index is known in closed form,
\be
\label{eq:halfexact}
\HI_N(Q,t)=\frac{(Q;Q)_\infty}{(t;t)_N\,(t^NQ;Q)_\infty},\qquad
\frac{\HI_N}{\HI_\infty}=\frac{(t^{N+1};t)_\infty}{(t^NQ;Q)_\infty} .
\ee
This is the constant-term identity of the Macdonald weight \cite[VI~\S9, Example~1(c)]{Macdonald:1995HallPolynomials}. For the
half-index the closed form was proposed in \cite[(2.22)]{Gaiotto:2019Corner}, as the half-index of the regular Nahm pole, and derived
from the norm of the Macdonald polynomials in \cite[(2.35)]{Hatsuda:2025DeformedSchur}, see also \cite[(3.18)]{Hatsuda:2024ETW}. For
$SU(N)$ the same integral was evaluated in \cite[(31)--(32)]{Spiridonov:2010qv}, as a limit of the superconformal index.

Two special cases of the half-index are used in section~\ref{sec:half}. At $t=Q^{1/2}$ the fugacity of the difference of the Cartan generators of the two $SU(2)$ R-symmetries preserved by the boundary is switched off, and the half-index depends on $Q$ only. We call this point the
unrefined point and write $t=q$, $Q=q^2$, as for the unflavoured Schur index in table~\ref{tab:points} (this $q$ is not that of \cite{Hatsuda:2024ETW}). For $Q\to0$ at fixed $t$ only the $\tfrac12$-BPS operators remain and $\HI_N=1/(t;t)_N$.

The gravity dual of the gauge theory on the half-space with this boundary condition
is a solution of type IIB supergravity of the form $AdS_4\times S^2\times S^2$ fibred over a
Riemann surface \cite{DHoker:2007Interface,Aharony:2011D3NS5}: far from the boundary it is $AdS_5\times S^5$, and the region near the
five-brane closes off the space. We call this region the end-of-the-world region, as in \cite{Hatsuda:2024ETW}.

\subsection{Wilson lines}
\label{sec:wilson}

The index counts the states of the theory on $S^3$, and its path integral is on $S^1\times S^3$. A supersymmetric Wilson line along a
ray from the origin of $\mathbb R^4$ is mapped to a line along the time direction at a point of $S^3$. On $S^1\times S^3$ this line
wraps the circle, so it is a Polyakov loop \cite{Drukker:2015spa}, and it inserts the character $\chi_R(U)$ of the holonomy in the
integral. We keep the name Wilson line, as in most of the literature on the index. On the compact $S^3$ the total charge must
vanish: the simplest case is a straight line through the origin, which gives two lines at the north and south poles of $S^3$, in
conjugate representations, and inserts $\chi_R(U)\,\chi_R(U^{-1})$ \cite{Gang:2012yr}. Several lines preserve the supercharges of the
Schur index if they sit at points of a great circle of $S^3$. The result does not depend on the positions of the lines, and
each line inserts its character \cite{Cordova:2016uwk}. The index with such an insertion is often called a line-defect correlator.  The half-index is computed on $S^1$ times a hemisphere of $S^3$. The lines sit at points of a great circle of its boundary $S^2$, and the integrand of
(\ref{eq:halfindexdef}) is multiplied by the characters in the same way \cite{Cordova:2016uwk,Hatsuda:2025yzp}. For the deformed index, at general $Q$, the lines are defined by inserting the characters in the integral (\ref{eq:deformed}), as in \cite{Hatsuda:2025DeformedSchur}.

We write
$I_N[\mc O](t,u;Q)$ and $\HI_N[\mc O](Q,t)$ for the integrals (\ref{eq:deformed}) and (\ref{eq:halfindexdef}) with an insertion $\mc O\equiv\mc O(U)$.
The characters are polynomials in the power sums of the eigenvalues of $U$ and of $U^{-1}$, $p_k(U)=\Tr U^k$ and $p_k(U^{-1})$, and we
take these as the basic insertions. We call $k$ the winding of $p_k(U)$.\footnote{The quantity $p_k(U)$ is the trace of the holonomy around a loop that wraps the time circle $k$ times, and in
the dual string theory this loop is the boundary of a world-sheet that wraps the circle $k$ times \cite{Imamura:2024GeneralWilson}. } For instance $\Tr U\,\Tr U^{-1}$ is a fundamental and an antifundamental line, that is one straight fundamental line in $\mathbb R^4$, and $(\Tr U)^n(\Tr U^{-1})^n$ gives the correlator of $n$ such pairs.\footnote{In the matrix integrals the vanishing of the total charge is the invariance of the weight under $U\to e^{i\alpha}U$: an insertion contributes
only if the total winding of its factors $p_k(U)$ is equal to that of its factors $p_k(U^{-1})$.}

At large $N$ the correlators are given by Wick's theorem. With
$\langle\mc O\rangle_N=I_N[\mc O]/I_N$,
\be
\label{eq:propagator}
\big\langle p_k(U)\,p_l(U^{-1})\big\rangle_\infty=\delta_{kl}\,\frac{k}{1-\varphi_k},\qquad
\big\langle(\Tr U)^n(\Tr U^{-1})^n\big\rangle_\infty=n!\,\sigma^{2n},\qquad\sigma^2=\frac{1}{1-\varphi_1},
\ee
so that the lines are joined in pairs, in all possible ways. For the Schur index, the large-$N$ correlators of lines of any winding were found in \cite{Hatsuda:2023N2star}, proved in \cite{Beccaria:2024SchurLineGGE}
and obtained by the character expansion in \cite{Imamura:2024GeneralWilson}; for the deformed index see eq.~(3.22) of \cite{Hatsuda:2025DeformedSchur}.

For the half-index little is known beyond two lines. The two-point functions of the fundamental, antisymmetric and rank-two
symmetric lines were computed at finite $N$ in \cite{Hatsuda:2025yzp} from the norms of the Macdonald polynomials; for
the fundamental line, in our variables,
\be
\label{eq:HOtwopoint}
\frac{\HI_N[\Tr U\,\Tr U^{-1}]}{\HI_N}=\frac{(1-Q)(1-t^N)}{(1-t)(1-Q\,t^{N-1})} .
\ee

In the dual string theory a Wilson line is the boundary of a fundamental string world-sheet \cite{Rey:1998ik,Maldacena:1998im}: its
expectation value is the string partition function with this boundary condition \cite{Maldacena:1998im}. At large $N$ the string is
free. At large 't~Hooft coupling $\lambda=\gym^2N$ its partition function can in addition be computed semiclassically, from a classical
world-sheet and its fluctuations. The index does not depend on $\lambda$, so its large-$N$ limit, computed in the free gauge theory,
can be compared with this semiclassical computation. The
comparison shows the lines joined in pairs by strings: at the Schur point
$1/(1-\varphi_1)=(1-Q)/\big((1-t)(1-u)\big)$ is the index of the fluctuations of a string stretched
between two lines in conjugate representations, and $1/(1-\varphi_k)$ that of a string wound $k$ times
\cite{Gang:2012yr,Imamura:2024LineGGE,Imamura:2024GeneralWilson}. We call such a string a free string. 

\subsection{Giant graviton expansions}

The corrections to (\ref{eq:Iinf}) at finite $N$ may be explained in terms of giant gravitons. A giant graviton is a D3-brane wrapped on a three-sphere inside $S^5$ and rotating in $S^5$, with the same energy, angular momentum and supersymmetry as a graviton with a large angular momentum on $S^5$ \cite{McGreevy:2000cw,Grisaru:2000zn}. The radius of the three-sphere
grows with the angular momentum, and it reaches the radius of $S^5$ when the angular momentum is $N$, the largest possible value for this brane. The branes that appear
in the expansions below are these maximal giant gravitons, wrapped on a three-sphere fixed by one of the R-symmetry generators, and their small fluctuations \cite{Gaiotto:2021GGE}. We call them simply giants. 

The simplest example is the $\tfrac12$-BPS index
$I_N=1/(t;t)_N$ \cite{Gaiotto:2021GGE},
\be
\label{eq:halfBPS}
\frac{I_N}{I_\infty}=(t^{N+1};t)_\infty=\sum_{K\ge0}t^{KN}\,\frac{(-1)^K\,t^{K(K+1)/2}}{(t;t)_K}
=\sum_{K\ge0}t^{KN}\,\Big[\frac{1}{(x;x)_K}\Big]_{x=t^{-1}} .
\ee
 The factor $t^{KN}$ is the classical weight of $K$ coincident giants, and its coefficient is the $\tfrac12$-BPS index of $U(K)$, the
gauge group of the theory on the giants, at the inverse fugacity $x=t^{-1}$. The coefficient has to be understood as a rational
function of $t$: the $U(K)$ index is a series in $x$, and it is its continuation that is expanded in $t$. In the dual string theory this expansion was derived by supersymmetric localisation on the moduli space of the giants \cite{Eleftheriou:2023jxr,Eleftheriou:2025lac}, where the continuation appears as a wall-crossing of the index of their fluctuations. It was also derived from the quantisation of the bubbling geometries of Lin, Lunin and Maldacena \cite{Deddo:2024liu}.

For the Schur index at $t=u=q$, the exact large-$N$ expansion found in \cite{Bourdier:2015Schur} is already a sum over $n\ge0$ of terms
of order $q^{nN}$, and these were tentatively attributed there to D3-branes.\footnote{Giant graviton expansions were then proposed for the indices
of S-fold, orbifold and toric quiver gauge theories \cite{Arai:2019SFold,Arai:2019wgv,Arai:2019aou}, and for the Schur index in
\cite{Arai:2020SchurAdS}, from the analysis of the D3-branes.} The expansion of the Schur index proposed in \cite{Arai:2020SchurAdS}
has two species of giants: a species is a stack of coincident D3-branes wrapped on the same three-sphere, and the two species are
wrapped on the three-spheres fixed by $R_x$ and by $R_y$, the R-charges counted by $t$ and by $u$. The expansion is a double sum,
\be
\label{eq:AFIM}
\frac{I_N(t,u)}{I_\infty(t,u)}=\sum_{K,L\ge0}t^{KN}u^{LN}\,Q^{KL}\;I_K(t^{-1},Q)\;I_L(u^{-1},Q),\qquad Q=tu ,
\ee
in the form given in \cite{Imamura:2022AnalyticGG}: the theory on each stack is again $\mc N=4$ SYM, and its Schur index appears at the fugacities $(t^{-1},Q)$ for the first species and $(u^{-1},Q)$ for the second. The single-letter index of this theory was reproduced from the fluctuations of a probe D3-brane in \cite{Deddo:2025lfm}.

Gaiotto and Lee \cite{Gaiotto:2021GGE} proposed instead, and tested, an expansion with a single
sum, for a large class of integrals of the form (\ref{eq:introZ}),
\be
\label{eq:GL}
\frac{Z_N[\varphi]}{Z_\infty[\varphi]}=\sum_{K\ge0}t^{KN}\,Z_K[\hat\varphi],\qquad
(1-\varphi_k)(1-\hat\varphi_k)=(1-t^k)(1-t^{-k}) ,
\ee
 Here $Z_N[\varphi]=Z_N[\varphi;1]$ is the integral (\ref{eq:introZ}) without insertion, with a letter that contains one adjoint boson
of fugacity $t$. The factor $Z_K[\hat\varphi]$ is the index of the $U(K)$ theory on $K$ giants, which we call the index on the giants, and the coefficients are again defined by continuation from $|t|>1$. For the deformed index $\hat\varphi$ is the same letter with $t\to t^{-1}$ and $u\leftrightarrow Q$, so the index on the giants is
$I_K(t^{-1},Q;u)$, and at the Schur point this is the first factor of (\ref{eq:AFIM}): only the first species appears.

The double sum (\ref{eq:AFIM}) and the single sum (\ref{eq:GL}) are not in conflict: they are expansions of the same function in two different regimes. The indices on the giants are meromorphic functions of the fugacities, with poles where powers of $t$ and $u$ coincide, so their expansion depends on the order in which the fugacities are taken small \cite{Lee:2022vig,Imamura:2022AnalyticGG}. In (\ref{eq:AFIM}) the two fugacities are small at fixed ratio, the natural variable being a common scale $\eps$, with $t=\eps t_0$ and $u=\eps u_0$ \cite{Huang:2026GGE}, and both species contribute. In (\ref{eq:GL}) one expands first in $u$ at fixed $t$. In this regime the giants of the second species are not visible. For one giant, $I_1(u^{-1},Q)=(t;t)_\infty^2/\theta(u^{-1};t)$ has poles at $u=t^l$ that accumulate at $u=0$, and it vanishes at all orders in $u$ \cite{Imamura:2022AnalyticGG,Beccaria:2023zjw}. For more giants the same was argued in \cite{Lee:2022vig,Beccaria:2023zjw}. Their contribution is not lost. The indices on the giants of the first species are the same functions in the two expansions \cite{Beccaria:2023zjw}, and expanded in $u$ at fixed $t$ they contain the terms that in (\ref{eq:AFIM}) are supplied by the second species. A systematic prescription for the continuation in a given regime was given in \cite{Imamura:2022AnalyticGG}.

Both expansions were conjectures supported by tests at small $N$. They have been proven recently in \cite{Huang:2026GGE}: the single sum
(\ref{eq:GL}) for a general letter, and the double sum (\ref{eq:AFIM}) as an identity of series in $\eps$.\footnote{A different expansion of the integrals (\ref{eq:introZ}) without insertions, also for a general letter, was proven earlier in \cite{Murthy:2022GGE} with free fermions and the Borodin--Okounkov formula \cite{Borodin:2000Fredholm}. Its $m$-th term is of the same order as the contribution of $m$ giants, but in general it differs from the term $K=m$ of (\ref{eq:GL}), as later clarified in \cite{Liu:2022olj,Eniceicu:2023GGE,Ezroura:2024AnalyticCont}. See also \cite{Chen:2024cvf,Budzik:2025vzr} for interpretations of its terms.} On the string side, the
one-giant terms of (\ref{eq:AFIM}), one for each species, were reproduced from the semiclassical
partition function of a D3-brane wrapped on $S^1\times S^3$ in a twisted $AdS_5\times S^5$ background, without using
supersymmetry directly. This was done in \cite{Beccaria:2024vfx} and, at the unflavoured point, in \cite{Gautason:2024nru}.

For the half-index an expansion of the same kind is known. It was proven earlier in \cite{Hatsuda:2024ETW}, directly from
(\ref{eq:halfexact}): the ratio is expanded in
$t^N$ with Euler's identities, and the coefficient of $t^{KN}$ is, as in (\ref{eq:halfBPS}), the continuation of an index of $U(K)$, the index on the giants (section~\ref{sec:half}).
In that case the giants are D3-branes in the end-of-the-world region, wrapped on a three-cycle made of one of the two-spheres
fibred over a segment \cite{Hatsuda:2024ETW}; their semiclassical analysis was carried out there in the $\tfrac12$-BPS limit, for
the S-dual configuration with a D5-brane.

The expansions with lines proposed
for the Schur index in \cite{Imamura:2024LineGGE,Imamura:2024GeneralWilson}, and written for the deformed index with one pair of
fundamental lines in \cite{Hatsuda:2025DeformedSchur}, are described in sections~\ref{sec:general} and \ref{sec:double}, where we prove
them. The half-index with lines is the subject of section~\ref{sec:half}.

%%%%%%%%%%%%%%%%%%%%%%%%%%%%%%%%%%%%%%%%%%%%%%%%%%%%%%%%%
\section{Wilson lines in the giant graviton expansion}
\label{sec:general}

In this section we show how Wilson lines enter the expansion in the number of giants, for a general single-letter index: the strings attached to the lines either join them in pairs (the free strings) or end on the giants, as proposed for the Schur index in \cite{Imamura:2024LineGGE,Imamura:2024GeneralWilson}. For the half-index the same two possibilities remain, with different weights (section~\ref{sec:half}), and there is no third one: a fundamental string cannot end on the NS5-brane.

\subsection{Free strings and string ends}

All the indices of section~\ref{sec:background} are integrals of the form (\ref{eq:introZ}); for $\mc N=4$ SYM on our slice the letter is (\ref{eq:deformed}). The variable $t$ is the one that counts the giants, through $t^N$, and it is convenient to separate it:
\be
\label{eq:gammadef}
\varphi_k=t^k+(1-t^k)\,\gamma_k .
\ee
Any letter can be written in this way, and Theorem~\ref{thm:general} holds for arbitrary $\gamma_k$. For the deformed index
(\ref{eq:deformed}), $\gamma_k=(u^k-Q^k)/(1-Q^k)$, with the Schur index at $Q=tu$ and the Neumann half-index at $u=0$.
A general insertion of Wilson lines is a polynomial in the $p_k(U)$ and $p_k(U^{-1})$ (section~\ref{sec:wilson}). All such insertions are
generated by the source-dependent insertion
\be
\label{eq:sources}
\mc O_{\bm a,\bm b}(U)=\exp\sum_{k\ge1}\big(a_k\,p_k(U)+b_k\,p_k(U^{-1})\big),\qquad\bm a=(a_1,a_2,\dots),\quad\bm b=(b_1,b_2,\dots).
\ee

\begin{theorem}
\label{thm:general}
Let
\be
\label{eq:fgdef}
f_k=\frac{1}{1-\varphi_k},\qquad g_k=\frac{1}{1-\gamma_k},\qquad\hat\varphi_k=1-\frac{(1-t^k)(1-t^{-k})}{1-\varphi_k}.
\ee
Then
\be
\label{eq:general}
\begin{aligned}
\frac{Z_N\big[\varphi;\,\mc O_{\bm a,\bm b}(U)\big]}{Z_\infty[\varphi]}
=\;&\exp\Big(\sum_{k\ge1}k\,a_kb_k\,f_k\Big)\;\sum_{K\ge0}t^{KN}\\
&\times Z_K\Big[\hat\varphi;\,\exp\Big(-\sum_{k\ge1}g_k\,t^{-k/2}\big(a_k\,p_k(V^{-1})+b_k\,p_k(V)\big)\Big)\Big],
\end{aligned}
\ee
with $V\in U(K)$, order by order in the $\gamma_k$ and in the sources $a_k,b_k$. The coefficient of $t^{KN}$ is a rational function of
$t$, given by the $U(K)$ integral for $|t|>1$. At each order in the $\gamma_k$ and in the sources, the sum over $K$ converges for $|t|<1$.
\end{theorem}

\noindent The three ingredients of (\ref{eq:general}) have a direct interpretation.
\begin{itemize}
\item \emph{Giants.} The sum is over the number $K$ of giants, with the classical weight $t^{KN}$. The index on $K$ coincident giants is
again an integral of the form (\ref{eq:introZ}), with gauge group $U(K)$ and single-letter index $\hat\varphi$. For the deformed index
$Z_K[\hat\varphi]=I_K(t^{-1},Q;u)$ (section~\ref{sec:background}).
\item \emph{Free strings.} The prefactor $\exp\big(\sum_kk\,a_kb_k\,f_k\big)$ is the large-$N$ result: the lines $p_k(U)$ and $p_k(U^{-1})$ are joined in pairs, with
the propagator $\langle p_k(U)\,p_k(U^{-1})\rangle_\infty=k\,f_k$. It does not depend on $K$.
\item \emph{Strings ending on the giants.} In the terms with $K\ge1$ the string attached to a line can instead end on the giants: this is the
insertion in $Z_K$. The end of a string attached to a line of winding $k$ is a line of the same winding in the $U(K)$ theory, with the weight $-g_k\,t^{-k/2}$, which does not depend on $K$. Since only insertions of zero total charge contribute, a rescaling of $V$ cannot change the sign of a string end or the factor $t^{-k}$ of a pair of ends.
\end{itemize}
For the deformed index
\be
\label{eq:fgindex}
f_k=\frac{1-Q^k}{(1-t^k)(1-u^k)},\qquad g_k=\frac{1-Q^k}{1-u^k}.
\ee

As usual in giant graviton expansions \cite{Gaiotto:2021GGE,Imamura:2022AnalyticGG}, the indices on the giants appear outside the domain
where their integrals converge: the left-hand side of (\ref{eq:general}) is defined for $|t|<1$, the integrals on the right for $|t|>1$,
and each $Z_K$ enters through the rational function of $t$ that it defines at a given order. For the half-index the coefficients are
rational functions of $Q$ as well, and the $U(K)$ integrals give them exactly in $Q$, not only order by order. The sum over $K$ at fixed $Q$ is discussed in section~\ref{sec:several}.

Consider one pair of fundamental lines and one giant. On one giant $\Tr V\,\Tr V^{-1}=1$, so at order $a_1b_1$ the insertion is the number $g_1^2/t$, and
the term $K=1$ of the coefficient of $a_1b_1$ in (\ref{eq:general}) is $t^N\,Z_1[\hat\varphi]\,(f_1+g_1^2/t)$. Relative to the free string, the pair of
string ends has the weight
\be
\label{eq:ydef}
y=\frac{g_1^2}{t\,f_1}=\frac{(1-Q)(1-t)}{t\,(1-u)} ,
\ee
where the last expression is for the deformed index. At the Schur point this is the factor of eqs.~(22) and (34) of
\cite{Imamura:2024LineGGE}, whose fugacities are our $t$ and $u$. It is also the factor of eq.~(1.15) of \cite{Beccaria:2024SchurLineGGE}, where the one-giant term for one pair of lines is proven, with $t=\eta q$ and $u=q/\eta$ there. For a pair of lines of winding $k$ the same computation gives the relative weight $g_k^2/(k\,t^k f_k)$, in agreement with eq.~(3.51) of \cite{Beccaria:2024SchurLineGGE}.

\paragraph{Which proposals are proved by Theorem~\ref{thm:general}.} Without lines, $a_k=b_k=0$, eq.~(\ref{eq:general}) is the expansion of \cite{Gaiotto:2021GGE} in the form proven in
\cite{Huang:2026GGE} for a general letter, see (2.60) there. With lines, Theorem~\ref{thm:general} proves the single-sum
form of the proposals for the Schur index, made in \cite{Imamura:2024LineGGE} for one pair of fundamental lines and in
\cite{Imamura:2024GeneralWilson}, eqs.~(38)--(39), for general representations. It also proves the formula for one pair of fundamental lines
written for the deformed index in \cite{Hatsuda:2025DeformedSchur}, eq.~(3.51), and it extends them to the half-index and to a general
letter. The insertions $p_\lambda(U)\,p_\lambda(U^{-1})$, with the same windings in $U$ and in $U^{-1}$, can also be obtained from the expansion without lines of \cite{Huang:2026GGE} by
differentiating with respect to the $\gamma_k$. Those with different windings, such as $p_1(U)^2\,p_2(U^{-1})$, cannot, and they are needed
already for the symmetric and antisymmetric representations of rank two.

\subsection{A solvable example: the \texorpdfstring{$\tfrac12$}{1/2}-BPS letter}

It is instructive to see (\ref{eq:general}) at work in the simplest model, $\gamma_k=0$, where every term is elementary. Then
$\varphi_k=t^k$, $f_k=1/(1-t^k)$, $g_k=1$, and the letter on the giants is $\hat\varphi_k=t^{-k}$. With $T=t^N$, for one pair of fundamental
lines the coefficient of $a_1b_1$ in (\ref{eq:general}) is
\be
\label{eq:toy}
\sum_{K\ge0}T^K\Big(f_1\,Z_K[\hat\varphi]+\frac{g_1^2}{t}\,Z_K\big[\hat\varphi;\Tr V\,\Tr V^{-1}\big]\Big)
=\underbrace{\frac{1}{1-t}}_{K=0}\;\underbrace{-\,\frac{T}{(1-t)^2}}_{K=1}\;\underbrace{+\,\frac{t\,T^2}{(1-t)^3(1+t)}}_{K=2}\;+\;\dots
\ee
The first term in the bracket is the contribution of a free string in the presence of $K$ giants, and the second that of a pair of string ends on
them. For $K=1$ the bracket is $Z_1[\hat\varphi]\,(f_1+g_1^2/t)$, as in the derivation of (\ref{eq:ydef}). The indices on the giants are $Z_K[\hat\varphi]=\prod_{j=1}^K(1-t^{-j})^{-1}$, so that after the continuation to $|t|<1$
\be
Z_1=-\frac{t}{1-t},\qquad Z_2=\frac{t^3}{(1-t)^2(1+t)},\qquad Z_2\big[\Tr V\,\Tr V^{-1}\big]=\frac{t^2}{(1-t)^2}.
\ee
On the gauge theory side this model is solvable: $\langle\Tr U\,\Tr U^{-1}\rangle_N=(1-t^N)/(1-t)$ and $Z_N/Z_\infty=(t^{N+1};t)_\infty$, so the coefficient of $a_1b_1$ on the left-hand side of (\ref{eq:general})
is
\be
\frac{(T;t)_\infty}{1-t}=\frac{1}{1-t}\Big(1-\frac{T}{1-t}+\frac{t\,T^2}{(1-t)(1-t^2)}-\dots\Big),
\ee
in agreement with (\ref{eq:toy}) term by term. 

The model is the $\tfrac12$-BPS case: it is the limit $u\to0$ of the Schur index at fixed $t$, so that also $Q=tu\to0$, and the limit $Q\to0$ of the half-index, whose two-point function (\ref{eq:HOtwopoint}) reduces to the one above. Without lines it is the example of \cite{Gaiotto:2021GGE} and of section 6 of \cite{Murthy:2022GGE}. With one pair of lines, it was noted in \cite{Imamura:2024LineGGE} that the single-sum expansion can be proved analytically in this limit, see (40) there. Its one-giant term also follows from the finite-difference formula of \cite{Beccaria:2024SchurLineGGE}.

The same model shows the sign of the string ends. For pairs of fundamental lines the number of ends is even and the sign cancels. The sign is visible only with an odd number of ends, which requires different windings in $U$ and in $U^{-1}$. For $p_1(U)^2\,p_2(U^{-1})$ the gauge theory gives\footnote{We use (\ref{eq:PiN}) and the Hall--Littlewood functions $P_{(2)}=\tfrac12\big((1-t)\,p_1^2+(1+t)\,p_2\big)$ and $P_{(1,1)}=\tfrac12(p_1^2-p_2)$ of appendix~\ref{app:general}, whose norms are $1/(1-t)$ and $1/\big((1-t)(1-t^2)\big)$. Then $p_1^2=P_{(2)}+(1+t)P_{(1,1)}$ and $p_2=P_{(2)}-(1-t)P_{(1,1)}$, and $\Pi(T)$ multiplies $P_{(2)}$ by $(T;t)_\infty$ and $P_{(1,1)}$ by $(T/t;t)_\infty$. The same formula at rank two, with $x=t^{-1}$ in place of $t$ and $T=x^2$, gives the value of $Z_2$ quoted below, $x/(1-x)^2$.}
\be
\label{eq:toyodd}
\frac{Z_N\big[\varphi;\,p_1(U)^2\,p_2(U^{-1})\big]}{Z_\infty[\varphi]}=\frac{T\,(T;t)_\infty}{t\,(1-t)}=\frac{1}{t\,(1-t)}\Big(T-\frac{T^2}{1-t}+\dots\Big),
\ee
while by the coefficient of $a_1^2\,b_2$ in (\ref{eq:general}) the same ratio is $-t^{-2}\sum_KT^K\,Z_K\big[\hat\varphi;\,p_1(V^{-1})^2\,p_2(V)\big]$. There is no term $K=0$, since no free string can join lines of different windings. On one giant the insertion is $1$, and the term $K=1$ is $-t^{-2}\,T\,Z_1=T/\big(t(1-t)\big)$. For two giants $Z_2\big[\hat\varphi;\,p_1(V^{-1})^2\,p_2(V)\big]=t/(1-t)^2$ after the continuation, and the term $K=2$ is $-T^2/\big(t(1-t)^2\big)$. Both agree with (\ref{eq:toyodd}). The minus sign is that of the three string ends, and $t^{-2}$ is the product of their factors $t^{-k/2}$.

Two features of the general case are already visible. First, a pair of string ends
carries an inverse power of $t$. Second, the indices on the giants, continued to $|t|<1$, are not small: the expansion is in
powers of $T=t^N$ with coefficients that are rational functions of $t$, not in powers of $t$.

\subsection{Outline of the proof of Theorem~\ref{thm:general}: free bosons and one operator per giant}
\label{sec:genderiv}

The proof of Theorem~\ref{thm:general} is given in appendix~\ref{app:general}. It extends the proof of \cite{Huang:2026GGE} for
the case without lines, and it has three steps that we sketch here.

First, at $N=\infty$ the traces $p_k$ are free bosons, and the whole dependence of the integral (\ref{eq:introZ}) on $N$ can be
put in a single operator $\Pi(t^N)$ that acts on their Fock space. Second, the expansion of $\Pi(t^N)$ in powers of $t^N$ is an
expansion in powers of one operator, the zero mode of a vertex operator of the free bosons
\cite{Feigin:2009FHHSY,Huang:2026GGE}. The term of order $t^{KN}$ is then a correlator of $K$ vertex operators, integrated over
their positions, and these positions become the eigenvalues of the holonomy $V$ of the $U(K)$ theory on the giants. Third, the
Wilson lines are sources for the bosons. For each mode $k$ the computation reduces to the thermal trace of one oscillator, with
$[c,c^\dagger]=1$,
\be
\label{eq:onemode}
\frac{\tr\big(\gamma^{c^\dagger c}\,e^{\beta c}\,e^{Ac^\dagger}\,e^{Bc}\,e^{\alpha c^\dagger}\big)}{\tr\,\gamma^{c^\dagger c}}
=\exp\Big(\frac{\gamma}{1-\gamma}\,AB+\frac{\alpha\beta+\beta A+\alpha B}{1-\gamma}\Big).
\ee
Here $\gamma=\gamma_k$, the sources of the lines are $\alpha\,\propto\, a_k$ and $\beta\,\propto\, b_k$, and $A$, $B$ come from the vertex
operators and are proportional to $p_k(V)$ and $p_k(V^{-1})$. The four terms of the exponent give the three ingredients of (\ref{eq:general}). By themselves the vertex operators give the letter $t^{-k}$ on the giants, that of the solvable example, and the term $AB$ changes it to $\hat\varphi_k$. The term
$\alpha\beta$ does not involve the giants: it is the exponent of the free-string factor, $k\,a_kb_kf_k$. The terms $\beta A$ and $\alpha B$ are linear in
the lines and in the traces of $V$: they are the strings that end on the giants, and the factor $1/(1-\gamma_k)=g_k$ is their
weight. The sign and the power of $t$ are not conventions. The two exponentials of the vertex operator have the coefficients $(1-t^{-k})/k$ and $-1$, fixed by the condition that its zero mode measures the length of the partition, i.e.\ by the trace relations (appendix~\ref{app:general}). The second is the minus sign of a string end attached to a line $p_k(U)$. The first, with the norm $k/(1-t^k)$ of the mode, gives $(1-t^{-k})/(1-t^k)=-t^{-k}$ for an end attached to a line $p_k(U^{-1})$. Only the symmetric split of $t^{-k}$ into $t^{-k/2}$ for each end is a choice, made by a rescaling of $V$. Without the sources, (\ref{eq:onemode}) is the trace used in \cite{Huang:2026GGE}, which extends the free-field trace formula of \cite[Prop.~2.3]{Koshida:2021Periodic}.

%%%%%%%%%%%%%%%%%%%%%%%%%%%%%%%%%%%%%%%%%%%%%%%%%%%%%%%%%
\section{Two species of giants with lines}

\label{sec:double}

At the Schur point, when $t$ and $u$ are small at fixed ratio, the index has the second expansion of section~\ref{sec:background}, the double sum (\ref{eq:AFIM}) with two species of giants. Expansions with several species are expected for general fugacities, as in the three-species expansion of the superconformal index proposed in \cite{Imamura:2021ytr},\footnote{The third species wraps the three-sphere of $S^5$ fixed by $R_z$, whose fugacity $v$ vanishes on our slice.} but the two-species expansion is known in closed form only at the Schur point. For the half-index, $u=0$, there is a single species: the ratio (\ref{eq:halfexact}) depends on $N$ only through $t^N$. In this section we prove the expansion with lines proposed in \cite{Imamura:2024LineGGE,Imamura:2024GeneralWilson}, in which the string attached to a line can end on giants of either species, taking (\ref{eq:AFIM}), proven in \cite{Huang:2026GGE}, as input. The proof is a free-fermion computation, possible only at the Schur point. Its physical content is described in section~\ref{sec:doublederiv}, and the details are in appendices~\ref{app:double} and \ref{app:twoedge}.

\subsection{The double sum with lines}
\label{sec:doublesumlines}

As in section~\ref{sec:background}, $I_N(t,u)=I_N(t,u;tu)$ is the Schur index and $I_N[\mc O](t,u)$ the index with an insertion. The
index and its large-$N$ limit $I_\infty(t,u)=(Q;Q)_\infty/\big((t;t)_\infty(u;u)_\infty\big)$ are symmetric under $t\leftrightarrow u$.
The theory on each stack of giants enters, as in (\ref{eq:AFIM}), through its Schur index $I_K(t',u')=I_K(t',u';t'u')$, with $(t',u')=(t^{-1},Q)$ for the first species and $(u^{-1},Q)$ for the second.
We call the product $q'=t'u'$ the nome of $I_K(t',u')$: it is the base of the theta functions in which the Schur index is expressed.
Since $Q=tu$, the nome is $u$ for the first species and $t$ for the second.

\begin{theorem}
\label{thm:double}
At the Schur point $Q=tu$, with $f_k$ of (\ref{eq:fgindex}), define
\be
\label{eq:gtu}
g^{(t)}_k=\frac{1-Q^k}{1-u^k},\qquad g^{(u)}_k=\frac{1-Q^k}{1-t^k}.
\ee
 Then, for the insertion (\ref{eq:sources}),
\be
\label{eq:double}
\begin{aligned}
\frac{I_N\big[\mc O_{\bm a,\bm b}(U)\big](t,u)}{I_\infty(t,u)}=\;&\exp\Big(\sum_{k\ge1}k\,a_kb_k\,f_k\Big)\sum_{K,L\ge0}t^{KN}u^{LN}Q^{KL}\\
&\times I_K\big[E^{(t)}(V)\big](t^{-1},Q)\;I_L\big[E^{(u)}(W)\big](u^{-1},Q),
\end{aligned}
\ee
with $V\in U(K)$, $W\in U(L)$, where the insertions on the two species of giants, which describe the ends of the strings, are
\be
\label{eq:Etu}
\begin{aligned}
E^{(t)}(V)&=\exp\Big(-\sum_{k\ge1}g^{(t)}_k\,t^{-k/2}\big(a_k\,p_k(V^{-1})+b_k\,p_k(V)\big)\Big),\\
E^{(u)}(W)&=\exp\Big(-\sum_{k\ge1}g^{(u)}_k\,u^{-k/2}\big(a_k\,p_k(W^{-1})+b_k\,p_k(W)\big)\Big).
\end{aligned}
\ee
The identity holds for every $N$ and at every order in the sources, as an identity of series in $\eps$, with $t=\eps t_0$,
$u=\eps u_0$ and $t_0^n\ne u_0^n$ for $n\ge1$. The indices on the giants are the meromorphic continuations in their first
argument, at fixed nome $u$ and $t$ respectively, from the integrals, which converge for $1<|t|<|u|^{-1}$ and $1<|u|<|t|^{-1}$. At each order in $\eps$ only finitely many $(K,L)$ contribute.
\end{theorem}

\noindent The structure is similar to that of Theorem~\ref{thm:general}, with the following remarks.
\begin{itemize}
\item \emph{Two species of giants.} There are $K$ giants of the first species, with the classical weight $t^{KN}$, and $L$ of
the second, with $u^{LN}$; the two are coupled by $Q^{KL}$. The index on the first species, $I_K(t^{-1},Q)$ with nome $u$, is the
index on the giants of Theorem~\ref{thm:general} at the Schur point, and the second is its image under $t\leftrightarrow u$.
\item \emph{Free strings.} The prefactor is the same as in Theorem~\ref{thm:general}: lines joined in pairs by the large-$N$
propagator, independently of the giants.
\item \emph{Strings ending on the giants.} The string attached to a line that is not joined to another one ends on one of the two species. On the
first species its end has the weight of Theorem~\ref{thm:general}, $-g^{(t)}_k\,t^{-k/2}$, and on the second species the image of this
weight. Every line has therefore three options; they are the three terms of the decomposition $\lambda=\lambda_0+\lambda_x+\lambda_y$ of the
lines in \cite{Imamura:2024GeneralWilson}.
\end{itemize}
The weights of the string ends are those of the proposals. At $k=1$, $g^{(t)}_1=(1-Q)/(1-u)$ is the index of the
fluctuations of a semi-infinite string ending on a giant of the first species, eq.~(19) of \cite{Imamura:2024GeneralWilson}
in our variables, and $g^{(t)}_k$ is the same function of $t^k,u^k$, as for a string wound $k$ times. For the insertion $p_\lambda(U)\,p_\mu(U^{-1})$ (their $\lambda'$ is our $\mu$), the minus signs of the ends give the sign $(-1)^{\ell(\lambda)+\ell(\mu)}$. This sign was found necessary in
\cite{Imamura:2024GeneralWilson} by comparison with the gauge theory, and interpreted there as a fermionic ground state of the
semi-infinite string. The factor $t^{-k}$ for a pair of string ends is the factor introduced in \cite{Imamura:2024LineGGE} to
match the gauge theory, and reproduced from the zero-point charges of the string in \cite{Beccaria:2024lbt}.
In (\ref{eq:double}) all three come out of the proof.

\paragraph{Analytic continuation and expansion parameter.} As in Theorem~\ref{thm:general}, the indices on the giants are needed for $|t|,|u|<1$, outside the domains where their integrals converge. They are meromorphic, with poles at $t^n=u^l$, where $n\ge1$ and $l$ are integers. The individual
terms of (\ref{eq:double}) are therefore singular at $t=u$, and the poles cancel in the sum \cite[section~3.5]{Huang:2026GGE}, as in
the examples below. At each order in $\eps$ the sum of the terms is then a polynomial in $t_0$, $u_0$, and (\ref{eq:double}) holds also
at $t_0^n=u_0^n$, in particular at the unflavoured point $t=u$, provided the terms of a given order are added before $t$ and $u$ are
set equal. The giants of the two species then combine, as in (\ref{eq:onegiantdouble}). Without lines the term $(K,L)$ starts no
earlier than the order $\eps^{(K+L)^2+N(K+L)}$ \cite[(3.8)]{Huang:2026GGE}.

Theorem~\ref{thm:general} also applies at $Q=tu$, but in the other regime of section~\ref{sec:background}: order by order in $\gamma_k=(u^k-Q^k)/(1-Q^k)$, i.e.\ in powers of $u$ at fixed $t$. In this regime the second species is not visible \cite{Gaiotto:2021GGE}, see also \cite[section~3]{Imamura:2024GeneralWilson}. As stressed in \cite[section~3.5]{Huang:2026GGE} for the case without lines, the first theorem does not by itself imply the second.

\paragraph{Proposals in the literature proved by Theorem~\ref{thm:double}.} Without lines, (\ref{eq:double}) is the expansion proposed in
\cite{Arai:2020SchurAdS}, eqs.~(8) and (15) there, studied in \cite{Beccaria:2023zjw,Beccaria:2024szi}, and
proven in \cite{Huang:2026GGE}, eq.~(3.6), from the free-fermion form of the index
\cite{Bourdier:2015Schur,Hatsuda:2022N2starSchur}. With lines, it is the proposal of \cite{Imamura:2024LineGGE} for one pair of
fundamental lines, in the form of eq.~(18) of \cite{Imamura:2024GeneralWilson}. It is also the proposal of \cite{Imamura:2024GeneralWilson} for general
representations, eqs.~(21)--(22) there, which is written for the insertions $p_\lambda(U)\,p_\mu(U^{-1})$, the coefficients of
(\ref{eq:sources}). It was tested numerically there for $N\le4$ and $|\lambda|=|\mu|\le4$, including insertions with $\lambda\ne\mu$. Theorem~\ref{thm:double} proves it for all $\lambda$ and $\mu$, as series in $\eps$, the radial expansion of \cite{Huang:2026GGE}. A further proposal, for the Schur index with a bare 't~Hooft line \cite{Imamura:2026TubularD3}, is obtained from these by replacing the strings with D1-branes. Theorem~\ref{thm:double} proves it order by order in the number of D1-branes (section~\ref{sec:d1}).

\subsection{Examples: one giant of each species}
\label{sec:onegiantex}

We illustrate Theorem~\ref{thm:double} with its simplest corrections to the large-$N$ result, the terms with one giant, $(K,L)=(1,0)$ and $(0,1)$. They show the two features discussed above: each term is singular at $t=u$, and the poles cancel between the two species. In the expansions below a monomial $t^au^b$ is of order $\eps^{a+b}$. We write the expansions directly in $t$ and $u$, and $O(\eps^n)$ stands for
terms of total degree at least $n$.

The index of one giant is elementary. Indeed, for $U(1)$ one has $\Tr V^k\,\Tr V^{-k}=1$
in (\ref{eq:introZ}), so the index is $\exp\sum_k\varphi_k/k$ with the Schur letter $\varphi_k=(t'^k+u'^k-2q'^k)/(1-q'^k)$ of
table~\ref{tab:points}, and, since $u'=q'/t'$, 	we obtain
\be
I_1(t',u')=\frac{(q';q')_\infty^2}{(t';q')_\infty\,(u';q')_\infty}=\frac{(q';q')_\infty^2}{\theta(t';q')},\qquad q'=t'u',
\ee
with 
$\theta(x;q)=(x;q)_\infty(q/x;q)_\infty$ (appendix~\ref{app:conventions}).
Further closed forms of the indices on the giants, continued as required here, were obtained in
\cite{Beccaria:2024szi} from the exact results for the $U(N)$ Schur index of \cite{Pan:2021mrw,Hatsuda:2022N2starSchur}; for one giant
see (3.3) there. 

For the first species, $I_1(t^{-1},Q)=(u;u)_\infty^2/\theta(t^{-1};u)$
has simple poles at $t=u^l$ for every integer $l$, where the theta function vanishes, in particular at $t=u$. Without lines, one giant of each species gives
\be
\label{eq:onegiantdouble}
t^N I_1(t^{-1},Q)=-\frac{t^{N+2}}{t-u}+\dots,\qquad u^N I_1(u^{-1},Q)=+\frac{u^{N+2}}{t-u}+\dots,
\ee
where the dots are of higher order in $\eps$, i.e.\ of total degree higher than $N+1$ in $t$ and $u$. The poles at $t=u$ cancel in the sum of the two terms, whose leading part is the polynomial
$-(t^{N+2}-u^{N+2})/(t-u)=-(t^{N+1}+t^Nu+\dots+u^{N+1})$. For $N=1$, for instance,
\be
\frac{I_1(t,u)}{I_\infty(t,u)}=1-(t^2+tu+u^2)-(t^3-t^2u-tu^2+u^3)-(t^4-t^3u-tu^3+u^4)+O(\eps^6),
\ee
and one giant of each species, i.e.\ the sum of the terms $(1,0)$ and $(0,1)$, reproduces all the terms shown, including the vanishing of the terms of order $\eps^5$. Two giants
enter at order $\eps^6$.

In the expansion of Theorem~\ref{thm:general}, in powers of $u$ at fixed $t$, the second term of (\ref{eq:onegiantdouble}) vanishes at all orders, and the first, $-t^{N+1}(1+u/t+u^2/t^2+\dots)$ at leading order, contains negative powers of $t$ from the order $u^{N+2}$ on. In the double sum these terms are cancelled by the second species; in the single sum they are cancelled by the terms with more giants of the first species \cite{Gaiotto:2021GGE}.

With one pair of fundamental lines, since $\Tr V\,\Tr V^{-1}=1$, the insertion on a single giant is a number and, as in
section~\ref{sec:general}, the one-giant terms are $t^NI_1(t^{-1},Q)\,(f_1+(g_1^{(t)})^2/t)$ for the first species and $u^NI_1(u^{-1},Q)\,(f_1+(g_1^{(u)})^2/u)$ for the second. Relative to the free
string, a pair of string ends on the first species has the weight $y$ of (\ref{eq:ydef}), and the leading one-giant term
becomes $-(t^{N+1}-u^{N+1})/(t-u)$: a pair of string ends lowers the order of a giant by one. For
$N=2$, one finds
\be
\begin{aligned}
\frac{I_2\big[\Tr U\,\Tr U^{-1}\big](t,u)}{f_1\,I_\infty(t,u)}=\;&1-(t^2+tu+u^2)-(t^3+u^3)-(t^4-2t^3u-3t^2u^2-2tu^3+u^4)\\
&+(t^4u-t^3u^2-t^2u^3+tu^4)+O(\eps^6),
\end{aligned}
\ee
 and again the terms $(1,0)$ and $(0,1)$, with their string ends, reproduce all the terms shown.

The sign of the string ends is tested by an insertion with an odd number of ends, such as $p_1(U)^2\,p_2(U^{-1})$. For $N=1$ every insertion of zero total charge is $1$, so the left-hand side of (\ref{eq:double}) is $I_1(t,u)/I_\infty(t,u)$, given above. Since there is no free string, it must be reproduced by the giants alone. On one giant of the first species the insertion is the number $-(g^{(t)}_1)^2\,g^{(t)}_2/t^2$, so the two one-giant terms are
\[
-(g^{(t)}_1)^2\,g^{(t)}_2\;t^{-1}\,I_1(t^{-1},Q)=\frac{t+t^2+u^2}{t-u}+O(\eps^2)
\]
and its image under $t\leftrightarrow u$. Their sum is $1+O(\eps^2)$, as required: the three ends lower the order of a giant by two, the poles at $t=u$ cancel between the two species, and the minus sign of the three ends compensates the sign of the index on one giant. The terms with two giants enter at order $\eps^2$ for $(2,0)$ and $(0,2)$, and at order $\eps^4$ for $(1,1)$. With them the sum reproduces $I_1(t,u)/I_\infty(t,u)$ through order $\eps^5$, and three giants enter at order $\eps^6$.

\subsection{Other sources: D1-branes and a bare 't~Hooft line}
\label{sec:d1}

Theorem~\ref{thm:double} holds for any sources $a_k$, $b_k$, and they need not come from Wilson lines. In \cite{Imamura:2026TubularD3} the holographic dual of the bare 't~Hooft line of charge $(k,0,\dots,0)$ is identified with a tubular D3-brane, wrapped on $AdS_2\times S^2$ and carrying $k$ units of electric flux. Bare means that only the contribution of the monopole itself is kept, and monopole bubbling is neglected. For $k\ge2$ the charge is not minuscule,\footnote{That is, the weights of the corresponding representation of the dual group do not form a single orbit of the Weyl group.} and the bare contribution is not the full line. The line breaks the gauge group to $U(1)\times U(N-1)$, and its Schur index is $I_1(t,u)$ times the Schur index of $U(N-1)$ with the insertion (\ref{eq:sources}) at
\be
\label{eq:d1sources}
a_m=b_m=-\frac{\delta^m}{m\,f_m},\qquad \delta=Q^{k/2}.
\ee
The W-bosons act as sources in $U(N-1)$. In this subsection $k$ is the charge and $m$ the winding. On the string side the sources are D1-branes. A D1-brane stretched along a diameter of the two-sphere of the D3-brane has index $Q^k/f_1$. Unlike the string of a Wilson line, which reaches the boundary of $AdS_5$ and whose number is fixed by the line, it is an excitation of finite energy, and the index contains a sum over the number of such D1-branes. At $N=\infty$ the index of the line is the index without lines, $I_\infty(t,u)$, times that of the fluctuations of the D3-brane, $I_1(t,u)$, times that of the gas of these D1-branes. At finite $N$ the D1-branes can also end on the giants, and \cite{Imamura:2026TubularD3} proposes the expansion of the Wilson lines with D1-branes in place of the strings, eq.~(63) there, at rank $N-1$ because the D3-brane screens one unit of flux. With the sources (\ref{eq:d1sources}), (\ref{eq:double}) at rank $N-1$ is this expansion: the free-string factor is the index of the gas of D1-branes, and the string-end weights are those of the D1-branes ending on the giants, with the sign chosen there. If $\delta$ is treated as a variable independent of $t$ and $u$, to be set to $Q^{k/2}$ at the end, the terms of order $\delta^{2n}$ are those with $n$ D1-branes, and Theorem~\ref{thm:double} proves the expansion order by order in $n$.

In \cite{Imamura:2026TubularD3} the sum over $n$ is done first, at fixed numbers of giants. The expansion was verified there numerically when the total number of giants is smaller than $2k$, and found to fail at $2k$; the origin of the failure was left open. It can be traced to the order of the two sums, as we now explain.

\paragraph{Two giants.} For an insertion $\prod_ah(z_a)$, with $h(z)=\sum_d\hat h_dz^d$, the Fermi-gas form of the index (appendix~\ref{app:reduction}) gives, by partial fractions and Kronecker's identity $\sum_jt^j/(1-wQ^j)=(Q;Q)_\infty^2\,\theta(wt;Q)/\big(\theta(w;Q)\,\theta(t;Q)\big)$ \cite{Kronecker:1881,Zagier:1991},
\be
\label{eq:I2h}
I_2[h](t',u')=\hat h_0^{\,2}\,I_2(t',u')-\frac{(q';q')_\infty^2}{\theta(t'^2;q')}\sum_{d\ge1}\hat h_d\,\hat h_{-d}\;t'^{\,d-1}\,\frac{1-(q'/t'^2)^d}{1-q'^d},
\ee
where $I_2(t',u')$ is the index without lines, given in closed form in \cite[section~3]{Beccaria:2024szi}. It agrees with the direct integral where the latter converges. With the sources (\ref{eq:d1sources}), the term with two giants of one species and $n$ D1-branes starts at $\eps^{4+2(N-1)+2n(k-1)}$: each D1-brane contributes $\delta^2=Q^k$, of order $\eps^{2k}$, and its two ends on the giants lower the order by $2$.

\paragraph{More giants.} We expect the same for any number of giants: a counting argument, sketched in the footnote, gives that the term with $K$ giants of one species and $n$ D1-branes starts at $\eps^{K^2+K(N-1)+n(2k-K)}$, i.e.\ each D1-brane lowers the order by $K$.\footnote{In the Fermi-gas form of the index on the giants (appendix~\ref{app:reduction}), the lowest order comes from the configurations in which the leftmost fermion is at distance $n$ from the others and exchanges its place with the nearest of them: the hops give $t^{-n}$, and the weights of the $K-1$ fermions to its right give $t^{-(K-1)n}$.} For $K=1,2$ this follows from the exact formulas above, and we checked it numerically for $K=3$ and $n\le4$. For $K=2k$ all the values of $n$ then contribute at the same order in $\eps$, and for $K>2k$ the order decreases with $n$ without bound, so that the sum over $n$ at a fixed number of giants is not a series in $\eps$. The value $K=2k$ is the number of giants at which the expansion fails in the tables of \cite{Imamura:2026TubularD3}. For $k=1$ this is the case $K=2$ derived above; for $k\ge2$ it relies on the counting argument.

\paragraph{The case $N=1$, $k=1$.} Here the rank is zero, the left-hand side of (\ref{eq:double}) is $1/I_\infty(t,u)$, and the terms with $n\ge1$ D1-branes must add up to zero. In \cite{Imamura:2026TubularD3} the failure was found with two giants, at order $\eps^4$. At this order the terms of (\ref{eq:double}) with $(K,L)=(2,0)$ and $(0,2)$ and $n\ge1$ D1-branes are
\be
\label{eq:d1two}
-\frac{t^{7-n}\,u^{n-1}}{t^2-u^2}\qquad\text{and}\qquad+\frac{u^{7-n}\,t^{n-1}}{t^2-u^2},
\ee
and the term with $(K,L)=(1,1)$ is of higher order. For each $n$ the poles at $t=\pm u$ cancel in the sum of the two species. This sum is $-(t^4+t^2u^2+u^4)$, $-tu(t^2+u^2)$, $-t^2u^2$, $0$ for $n=1,\dots,4$, and it changes sign under $n\to8-n$. For $n\le4$ it is cancelled by the terms with at most one giant, as the theorem requires. For $n\ge5$ those terms are of higher order, and the terms with two giants, $t^2u^2$ at $n=5$, are cancelled by the terms with three or more giants at the same $n$.

The sum over $n$ at a fixed number of giants is a different matter. The two terms of (\ref{eq:d1two}) are geometric in $n$, with ratios $u/t$ and $t/u$, so their sums over $n$ converge on opposite sides of $|t|=|u|$. Summed over $n\ge1$ and continued separately they give $-(t^7+u^7)/\big((t-u)^2(t+u)\big)$, which is not a polynomial and has a double pole at $t=u$. Coefficients of this kind are those found in \cite{Imamura:2026TubularD3} at $2k$ giants. In the expansion at fixed $n$ nothing fails. The failure arises when the D1-branes are summed first and the number of giants is bounded afterwards: this separates terms with $2k$ giants from the terms with more giants that cancel them.

\paragraph{The index at $\delta=Q^{k/2}$.} Theorem~\ref{thm:double} gives an expansion of the index of the bare line itself, with the two sums in a definite order. The coefficient of $\delta^{2n}$ on the left-hand side of (\ref{eq:double}) is a series in non-negative powers of $\eps$, so at $\delta=Q^{k/2}$ the terms with $n$ D1-branes are at least of order $\eps^{2kn}$. At a given order in $\eps$ only finitely many $n$ contribute, each with finitely many $(K,L)$: the index is obtained by summing over the giants at a fixed number of D1-branes, and then over the D1-branes. The expansion in the other order, with the D1-branes summed at fixed numbers of giants, is the one that fails at $2k$ giants. Whether a resummation over $n$ can give a meaning to its terms beyond that point is an open question.
\subsection{Outline of the proof of Theorem~\ref{thm:double}: a Fermi sea with two edges}
\label{sec:doublederiv}

\begin{figure}[t]
\centering
\begin{tikzpicture}[font=\footnotesize,>={Stealth[length=2mm]}]
% occupation of the gauge theory: a plateau between the two edges
\def\seaprofile{(-6.6,0) -- (-4.1,0) .. controls (-3.5,0) and (-2.9,2.0) .. (-2.3,2.0) -- (2.3,2.0)
   .. controls (2.9,2.0) and (3.5,0) .. (4.1,0) -- (6.6,0)}
\fill[NavyBlue!18] \seaprofile -- cycle;
\draw[thick,NavyBlue] \seaprofile;
% lattice of modes
\draw[->] (-6.8,0)--(7.0,0) node[below] {$j$};
\foreach \x in {-6.4,-6.0,...,6.41} \fill (\x,0) circle (0.9pt);
% edges
\draw[dashed] (-3.2,-0.25)--(-3.2,3.0);
\draw[dashed] (3.2,-0.25)--(3.2,3.0);
\node[above] at (-3.2,3.0) {$B\,u^j\sim1$};
\node[above] at (3.2,3.0) {$A\,t^j\sim1$};
% regions
\node at (-5.2,2.7) {(II)};
\node at (0,2.7) {(III)};
\node at (5.2,2.7) {(I)};
\node[align=center] at (-5.4,1.75) {second species\\ of giants};
\node[align=center] at (5.4,1.75) {first species\\ of giants};
\node at (0,1.6) {Fermi sea};
% a line makes a fermion hop
\draw[->,thick] (-0.8,0.12) to[bend left=65] (0.8,0.12);
\node at (0,-0.35) {line of winding $k$: hop by $k$ sites};
% lines moved out of the sea: string-end insertions
\draw[->,thick,Mahogany] (2.1,0.95) to[bend left=18] node[above,pos=0.72] {$E^{(t)}$} (5.0,0.65);
\draw[->,thick,Mahogany] (-2.1,0.95) to[bend right=18] node[above,pos=0.72] {$E^{(u)}$} (-5.0,0.65);
% free strings: boundary terms at the edges
\node at (-3.2,-0.85) {$\dfrac{1+u^k}{1-u^k}$};
\node at (3.2,-0.85) {$\dfrac{1+t^k}{1-t^k}$};
\node at (0,-0.85) {free-string factor: boundary terms};
\draw[->] (-2.05,-0.85)--(-2.6,-0.85);
\draw[->] (2.05,-0.85)--(2.6,-0.85);
\end{tikzpicture}
\caption{Outline of the proof of Theorem~\ref{thm:double}. The fermions of the index fill a band of the lattice of momenta. A line makes a fermion hop. The lines can be moved out of the sea to the right or to the left, where
they become the string-end insertions $E^{(t)}$ and $E^{(u)}$ on the first and on the second species of giants. Each edge of the sea leaves a
boundary term; moving the lines onto the giants of one species leaves the boundary term of the other edge, and the two boundary terms add up to the exponent of the free-string factor. The labels (I), (II), (III) are the regimes of appendix~\ref{app:radial}.}
\label{fig:sea}
\end{figure}
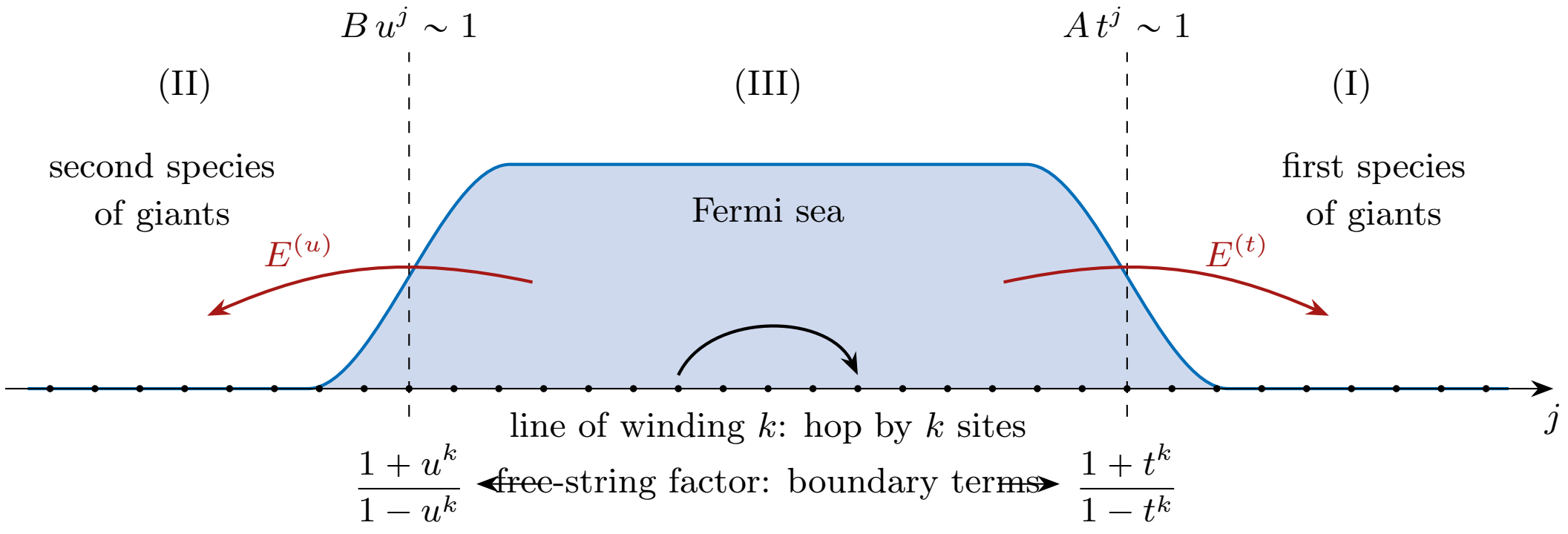

The proof of Theorem~\ref{thm:double} is given in appendix~\ref{app:double}, with general properties of a Fermi sea with two edges proved in appendix~\ref{app:twoedge}. Since it is rather long and technical, we describe here its physical content, summarised in figure~\ref{fig:sea}. There are four steps. The index and the indices on the two species of giants are
written as partition functions of three gases of free fermions on the same lattice. The effect of the lines on the index is shown to come only from the edges of the Fermi sea of its fermions. At each edge a redefinition of the fermions moves the lines onto the giants, which fixes the weights of
the string ends. Finally, the Jacobians of the two redefinitions give the free-string factor.

\paragraph{Three gases of free fermions.} 

At the Schur point the integral over the eigenvalues of $U$ representing the index is the partition function of $N$ free fermions on a circle, by the elliptic Cauchy identity \cite{Frobenius:1882,Bourdier:2015Schur,Hatsuda:2022N2starSchur,Huang:2026GGE}. The eigenvalues $z_1,\dots,z_N$ of $U$ lie on the unit circle, and they are the positions of the fermions. Their one-particle states are labelled by an integer $j$, the momentum on the circle, and form a one-dimensional lattice.  Without lines this partition function is, up to a known factor, a sum over the sets of $N$ distinct momenta of the product of the weights of the occupied states. The state of momentum $j$ has the weight $t^j/(1-wQ^j)$, where $w$ is a free parameter of the Cauchy identity, on which the index does not depend. 

A line is a one-body operator in this gas: $p_k(U)=\Tr U^k=\sum_iz_i^k$ multiplies the wave function of each fermion in turn by $z^k$, which adds $k$ to its momentum. We call this operator $J_k$: it makes one fermion hop (in momentum space) by $k$ sites, and $p_k(U^{-1})$ is $J_{-k}$. The index with lines is therefore a correlator of the operators $J_{\pm k}$ in this gas of fermions, as found for the Wilson lines of the index at $t=u$ in \cite{Drukker:2015spa} and for general $t$, $u$ in \cite{Hatsuda:2023N2star}. 

Following \cite{Huang:2026GGE} we set $w=-AB$ and give each fermion the fugacity $A$, so that the state of momentum $j$ has the weight $A\,t^j/(1+AB\,Q^j)$. In this grand canonical ensemble the fermions are free and their number is not fixed, so each state is filled or empty independently of the others. The grand partition function is then a determinant on the lattice: without lines, the product over the states of one plus their weight; with lines, the determinant of a matrix on the one-particle states. For $A$ large and $B$ small the weight is small for large positive $j$, where it is $A\,t^j$, and for large negative $j$, where it is $1/(B\,u^j)$, and it is large in between. The fermions therefore fill a band of the lattice: a Fermi sea with a right edge at $A\,t^j\sim1$, which knows only about $t$, and a
left edge at $B\,u^j\sim1$, which knows only about $u$. The sizes of $A$ and $B$ matter only for this picture: Theorem~\ref{thm:double} holds order by order in $\eps$, and $A$ and $B$ are
scaled with a negative and a positive power of $\eps$ so that at each order the sea is wide enough to separate the two edges. 

The grand partition function is a sum over the rank $n$ of the indices of $U(n)$, each multiplied by a known function of $A$ and $B$, and the index of $U(N)$ is recovered, up to a known factor, as the coefficient of $A^NB^0$ \cite[section~3.4]{Huang:2026GGE}.
The two species of giants of Theorem~\ref{thm:double} are described in the same way. The theory on $K$ giants of the first species is again $\mc N=4$ SYM, with gauge group $U(K)$, so its index is also the partition
function of $K$ free fermions. The sum over $K$, with fugacity $1/A$, is the grand partition function of a gas on the same lattice.
The same holds for the second species, with fugacity $B$. At every site the occupations of the three gases add up to one: the sea is
filled by the fermions of the index, the sites to its right by those of the first species, and the sites to its left by those of the
second. In this sense the fermions of the giants are the holes of the gas of the index, one species for each edge. 

Without lines the three grand partition functions are products over the states, and the giant graviton expansion (\ref{eq:AFIM}) is the statement that the product for the index factorises into those for the two species. This is the identity proved in \cite[(3.17)]{Huang:2026GGE}. With lines the states are coupled by the hops, and the partition functions are determinants that are no longer products. Theorem~\ref{thm:double} is equivalent to the same factorisation with two changes: the determinants of the two species contain the insertions $E^{(t)}$ and $E^{(u)}$ of (\ref{eq:Etu}), and there is one more factor, the free-string factor $\exp\big(\sum_kk\,a_kb_kf_k\big)$. The proof without lines compares infinite products factor by factor, which is not possible for determinants of operators that do not commute. Neither the insertions nor the free-string factor has a counterpart there. Their derivation, described in the next paragraphs, is what is new here.

\paragraph{The lines are felt only at the edges.} If the lines are turned on gradually, the logarithm of each of the three partition functions
changes by a sum over the sites of the lattice. Each term is a local density, the response of the gas to the lines at that site, and it depends only on the occupations within the reach of
the hops. Where a stretch of the lattice is completely filled or completely empty the density vanishes: an empty stretch has nothing
to move, and a filled one is invariant under translations, so the hops do not change it. The response to the lines
is therefore concentrated where the occupations jump. For the index this is at both edges of the sea. The sea itself, however wide, is
inert, and this is what allows the two edges to be treated one at a time.

\paragraph{One edge at a time: the weights of the string ends.} The index on the giants of the first species is given by its integral
for $1<|t|<|u|^{-1}$, and is defined elsewhere by continuation. In that range the weight $A\,t^j$ of the states of large positive momentum in the gas of the index
does not decay: the right edge is absent, and the sea extends to $j\to+\infty$. Everything then happens at the left edge. There,
consider a redefinition of the fermion fields, i.e.\ a change of basis of the one-particle states, by a function of the hop operators. The weights of the fermions are geometric in
$j$, so a hop does not commute with them: it rescales them. One can therefore choose the redefining function so that it absorbs the lines acting
on the fermions of the index, and this fixes it completely. The same function then acts on the fermions of the giants, and there it
does not cancel: it reappears as an operator of the same form, which is the insertion $E^{(t)}$ of (\ref{eq:Etu}), with the weight
$g^{(t)}_k$, the sign of each end and the factor $t^{-k}$ of a pair of ends. For the second species the same holds for $1<|u|<|t|^{-1}$, where
only the right edge is left, with the insertion $E^{(u)}$.\footnote{In the language of free fermions this change of basis is the
``$\Gamma$-elimination'' of \cite{Okounkov:2003Schur,Betea:2018Periodic}.} \emph{The string-end weights are fixed by moving the lines from
the fermions of the index to those of the giants.}

\paragraph{The anomaly of an edge.} For finite matrices a change of basis would leave the determinant unchanged: the lines on the index
and the lines on the giants would give the same result, and there would be no free-string factor. On the infinite lattice the Jacobian is not one: it is a c-number localised at the edge, analogous to the anomalous Jacobian of a
chiral rotation in a gauge theory, and we call its logarithm the anomaly of the edge. As the lines are turned on, the change of the anomaly is the trace of a commutator. Such a trace is a sum of differences along the lattice, so it equals the difference between
the values of a local quantity at the two ends, deep in the sea and far outside it. Only the edge contributes. This is the mechanism
of the Schwinger term of a current algebra: for the hop operators, in a state with occupations $\hat\pi(j)$,
$\langle[J_k,J_{-k}]\rangle=\sum_j\big(\hat\pi(j+k)-\hat\pi(j)\big)$, which is $\pm k$ for each jump of the occupation between $0$ and
$1$, whatever the profile of the edge. For the left edge the result is 
\[
\frac12\sum_kk\,a_kb_k\,\frac{1+u^k}{1-u^k},
\]
exactly quadratic in the sources: the redefinition is the exponential of a function linear in them, and the boundary term is bilinear in
this function and in the lines. Writing $(1+u^k)/(1-u^k)=1+2u^k/(1-u^k)$, the $1$ is the Schwinger term\footnote{The Schwinger terms of the two edges add up to $\sum_kk\,a_kb_k$, the exponent of the free-string factor at $t=u=0$. There the index with lines is the Toeplitz determinant of the function $\exp\sum_k(a_kz^k+b_kz^{-k})$, and $\exp\sum_kk\,a_kb_k$ is its large-$N$ limit, the constant of the strong Szeg\H{o} limit theorem, see \cite[Remark~1]{Borodin:2000Fredholm}.}; the rest comes
from the change of basis itself. This must compensate the factor $u^k$ picked up by the weights at each hop of $k$ sites, which gives a
geometric series in $u^k$. The right edge gives the same with $t$ in place of $u$.

\paragraph{Gluing the two edges: the free-string factor.} The index has both edges, and the sum of its response
over the lattice is the sum of those over two lattices with one edge each. In each of them the sea continued to infinity is summed as a
geometric series, which is how the continuation of the indices on the giants is realised on the lattice. The two continued seas
cancel in the sum. The sum of the anomalies of the two edges reproduces the exponent of the free-string factor,
\[
\frac12\sum_kk\,a_kb_k\Big[\frac{1+t^k}{1-t^k}+\frac{1+u^k}{1-u^k}\Big]=\sum_kk\,a_kb_k\,f_k .
\]
\emph{The exponent of the free-string factor is the sum of the anomalies of the two edges of the Fermi sea.} Since the anomalies of the edges are exactly
quadratic in the sources, all the higher orders, including the insertions with $\lambda\ne\mu$, are carried by the giants.

\paragraph{Relation to known results.} Two limits of this mechanism are known in the literature. With a single edge, the gas is a thermal state of free
fermions, and moving the lines across it is the elimination of vertex operators in a thermal trace, as in the free-fermion treatment
\cite{Betea:2018Periodic} of the periodic Schur process \cite{Borodin:2007Periodic}. At zero temperature, $t=u=0$, the edges are sharp and the two anomalies add up to the logarithm of the constant
of the strong Szeg\H{o} limit theorem. The exact form of this limit is the Borodin--Okounkov formula \cite{Borodin:2000Fredholm}; we do not know an analogue for a sea with thermal edges, and its terms are not the contributions of the giants one by one (section~\ref{sec:background}). Theorem~\ref{thm:double} requires more: a sea whose two edges, at different temperatures set by $t$ and $u$, are joined by its interior, and gases of giants continued outside the domain where they converge. We did not find this case in the literature. The Schur process with free boundaries \cite{Betea:2017FreeBoundary} has two boundary parameters, but they belong to the first and the last state of the process, not to two edges of the sea. The proof in appendix~\ref{app:double} follows the steps described above. They rest on four properties of the Fermi sea, proved in appendix~\ref{app:twoedge} without reference to the index: the lines are felt only at the edges, the edges do not interact, the anomaly is a boundary term, and the gases of the giants see the sea continued past the missing edge.

%%%%%%%%%%%%%%%%%%%%%%%%%%%%%%%%%%%%%%%%%%%%%%%%%%%%%%%%%
\section{The half-index with boundary lines}
\label{sec:half}

We now specialise Theorem~\ref{thm:general} to the Neumann half-index, $u=0$. The strings attached to the lines join them in pairs or end on the giants, as in section~\ref{sec:general}. The boundary shows up in the weights and in the index on the giants:
compared with the full index, the free string and each string end lose a factor $1/(1-u^k)$, and the index on the giants is
$Z_K[\hat\varphi]=I_K(t^{-1},Q;0)$:
\be
\label{eq:halfweights}
f_k=\frac{1-Q^k}{1-t^k},\qquad g_k=1-Q^k,\qquad\hat\varphi_k=t^{-k}+Q^k-(Q/t)^k .
\ee

\subsection{The expansion in giants}

For $n$ pairs of fundamental lines, the coefficient of $(a_1b_1)^n$ in (\ref{eq:general}) at $u=0$ gives, with
$\sigma^2=f_1=(1-Q)/(1-t)$ as in (\ref{eq:propagator}),
\be
\label{eq:braneGGE}
\frac{\HI_N\big[(\Tr U)^n(\Tr U^{-1})^n\big]}{\sigma^{2n}\,\HI_\infty}
=\sum_{K\ge0}t^{KN}\sum_{m=0}^{n}\binom nm^2(n-m)!\;y^m\;
I_K\big[(\Tr V)^m(\Tr V^{-1})^m\big]\big(t^{-1},Q;0\big),
\ee
where $y$ is the weight (\ref{eq:ydef}) of a pair of string ends relative to a free string, here $y=(1-Q)(1-t)/t$.\footnote{Keep only $a=a_1$ and $b=b_1$. On the left of (\ref{eq:general}) the
coefficient of $(ab)^n$ is $\HI_N\big[(\Tr U)^n(\Tr U^{-1})^n\big]/\big((n!)^2\,\HI_\infty\big)$. On the right, a factor $(ab)^{n-m}$
comes from the prefactor, with coefficient $f_1^{\,n-m}/(n-m)!$, and a factor $a^mb^m$ from the insertion, with coefficient
$(g_1^2/t)^m\,(\Tr V)^m(\Tr V^{-1})^m/(m!)^2$; the minus signs of the $2m$ string ends cancel. Terms with different powers of $a$ and
$b$ in the insertion cannot combine with the prefactor into $(ab)^n$. Multiplying by $(n!)^2/f_1^{\,n}$ and using
$(n!)^2/\big((n-m)!\,(m!)^2\big)=\binom nm^2(n-m)!$ and $y=g_1^2/(t f_1)$ gives (\ref{eq:braneGGE}).} 
In the term with $y^m$, the strings attached to $m$ of the $n$ fundamental lines and to $m$ of the $n$ antifundamental ones end on the giants, where their ends are lines of the $U(K)$ theory, and the other $n-m$ lines of each kind are joined in pairs by free strings. The factor $\binom nm^2(n-m)!$ counts these
choices.

The index on the giants has a measure made of rational factors only,
\be
\label{eq:branemeasure}
I_K[\mc O](t^{-1},Q;0)=\frac{\kappa^K}{K!}\oint\prod_{a=1}^K\frac{dz_a}{2\pi iz_a}\prod_{a\ne b}\frac{(1-z_a/z_b)(1-Q\,z_a/(t z_b))}{(1-z_a/(t z_b))(1-Q\,z_a/z_b)}\;\mc O(z),
\ee
with $\kappa=(1-Q/t)/\big((1-Q)(1-t^{-1})\big)$,
and for the first two ranks, without lines, one finds
\be
\label{eq:I1I2}
I_1=\frac{Q-t}{(1-Q)(1-t)},\qquad I_2=\frac{(t-Q)\,(t^2-Q+Qt-Q^2t)}{(1-Q)^2(1+Q)(1-t)^2(1+t)} .
\ee
These are the coefficients of $T=t^N$ and $T^2$ in the half-index without lines,
$\HI_N/\HI_\infty=(tT;t)_\infty/(QT;Q)_\infty$. The index on the giants is not a half-index: the three-cycle wrapped by the giants is topologically a three-sphere
\cite{Hatsuda:2024ETW}, and $I_K(t^{-1},Q;0)$ is the index of table~\ref{tab:points} that counts the $\tfrac14$-BPS operators, for the
gauge group $U(K)$ and the fugacities $t^{-1}$ and $Q$. In closed form it is
$\sum_{\ell=0}^K x^\ell/\big((x;x)_\ell\,(Q;Q)_{K-\ell}\big)$ at $x=t^{-1}$. It coincides with the large-$N$ two-point function of the
rank-$K$ symmetric (or antisymmetric) Wilson lines of the Schur index with $(x,Q)$ in place of $(t,u)$, found in \cite[(5.16)--(5.18)]{Hatsuda:2023N2star} and \cite[(3.29)]{Hatsuda:2023LargeN}, as observed in \cite[(3.43)--(3.44)]{Hatsuda:2024ETW}. Both are $K$-th symmetric powers of the same function. On the one hand, $\sum_Kz^K I_K(t^{-1},Q;0)=\mathrm{PE}\big[z\,(1-xQ)/((1-x)(1-Q))\big]$, where the coefficient of $z$ is the index on one giant. On the other hand, at $N=\infty$ the two-point function of these lines is the $K$-th symmetric power of the index $f_1=(1-tu)/((1-t)(1-u))$ of one free string. The letters $x$, $Q$, $-xQ$ of one giant have the form of those of a free string at the Schur point, $t$, $u$, $-tu$.

\paragraph{Known cases and new results.} Without lines, (\ref{eq:braneGGE}) is the expansion of the Neumann half-index in
giants located in the end-of-the-world region, proven in \cite{Hatsuda:2024ETW}, see (3.37) there, from the exact half-index and
Euler's identities. With the index $I_K(t^{-1},Q;0)$ on the giants it is eq.~(3.31) of \cite{Hatsuda:2025DeformedSchur} at $u=0$. For
$n=1$ it is the $u=0$ case of eq.~(3.51) of \cite{Hatsuda:2025DeformedSchur}. For $n\ge2$ it is new. The giant graviton expansion
of line correlators in the half-index was mentioned as an open problem in \cite{Hatsuda:2025yzp,Hatsuda:2026OrthoSymplectic}.

\paragraph{Explicit expansions.} For one pair of lines the left-hand side is known in closed form \cite{Hatsuda:2025yzp}: by (\ref{eq:HOtwopoint}), its ratio to the value at $n=0$, $\HI_N/\HI_\infty$, is $(1-T)/(1-QT/t)$. Its expansion,
\be
\label{eq:onepair}
\frac{1-T}{1-\frac Qt\,T}=1-\Big(1-\frac Qt\Big)T-\frac Qt\Big(1-\frac Qt\Big)T^2-\dots,
\ee
is reproduced by the same ratio on the right-hand side of (\ref{eq:braneGGE}): at first order the coefficient is $I_1\,y=(Q-t)/t$, and
at second order it involves $I_2$ and $I_2[\Tr V\,\Tr V^{-1}]=(t-Q)(t^2-Q+Q^2-Q^2t)/\big(t(1-Q)^2(1-t)^2\big)$. As a second
illustration take the gauge group $U(2)$ at the unrefined point, $t=q$ and $Q=q^2$, where $T=q^2$. The two sides of (\ref{eq:braneGGE})
are then series in $q$:
\begin{center}
\small
\begin{tabular}{ll}
\hline
$n=1$, gauge theory & $1-q^2-q^5+q^{12}+\dots$\\
\quad no giant & $1$\\
\quad one giant & $-q^2-q^5-q^7-q^9-q^{11}-\dots$\\
\quad two giants & $+q^7+q^9+q^{11}+q^{12}+\dots$\\
\hline
$n=2$, gauge theory & $2-q-2q^2+2q^3-2q^4-q^5+2q^6-2q^7+q^8-q^{10}+2q^{11}+\dots$\\
\quad no giant & $2$\\
\quad one giant & $-q-2q^2+2q^3-2q^4-q^5-2q^7-2q^9-2q^{11}-\dots$\\
\quad two giants & $+2q^6+q^8+2q^9-q^{10}+4q^{11}+\dots$\\
\hline
\end{tabular}
\end{center}
The three contributions add up to the gauge-theory series up to the order at which three giants enter, $q^{14}$ for $n=1$
and $q^{13}$ for $n=2$ (the term with $K$ giants starts at $q^{K(N+K)-n}$, see (\ref{eq:braneN4})). For $n=1$, the terms $-q^7-q^9-q^{11}$ of one giant are cancelled by two giants: the expansion is organised by the
number of giants and not by powers of $q$.

\subsection{Contribution of one giant}

For $K=1$ the holonomy $V$ is a phase, so $(\Tr V)^m(\Tr V^{-1})^m=1$ and the lines do not change the index on the giant:
$I_1[(\Tr V)^m(\Tr V^{-1})^m]=I_1$ for every $m$. The one-giant term of
(\ref{eq:braneGGE}) is therefore the term without lines, $G_N=t^N I_1$, times a factor that depends only on the lines:
\be
\label{eq:single}
\frac{\HI_N\big[(\Tr U)^n(\Tr U^{-1})^n\big]}{\sigma^{2n}\,\HI_\infty}
=n!+G_N\sum_{m=0}^{n}\binom nm^{2}(n-m)!\;y^m+\dots=n!+G_N\;n!\,L_n(-y)+\dots,
\ee
 where $L_n$ is the Laguerre polynomial and the dots are the terms with two or more giants, of order $t^{2N}$. The Laguerre polynomial only counts the ways of attaching the string ends to the giant. The same factor, with $y$ of (\ref{eq:ydef}), multiplies the one-giant term for any letter: for the Schur index and $n=2$ it is $L_2(-y)=1+2y+\tfrac12y^2$, eq.~(1.16) of \cite{Beccaria:2024SchurLineGGE} and eq.~(28) of \cite{Imamura:2024GeneralWilson}.

It is convenient to normalise by $\HI_N$ instead of $\HI_\infty$. Since $\HI_N/\HI_\infty=1+G_N+\dots$, this removes the term
$m=0$, and $L_n(-y)$ is replaced by $L_n(-y)-1$. At the
unrefined point, $G_N=-q^{N+1}/(1-q^2)$ is the one-giant term of \cite{Hatsuda:2024ETW}, and
\be
\frac{\HI_N\big[(\Tr U)^n(\Tr U^{-1})^n\big]}{\sigma^{2n}\,\HI_N}=n!-q^{N+1-n}\,\Gamma_n(q)+\dots,\quad \Gamma_n(q)=\frac{n!\,q^n\,[L_n(-y)-1]}{1-q^2},
\ee
 where again the dots are the terms with two or more giants. The functions $\Gamma_n$ are polynomials:
\be
\Gamma_1=1-q,\qquad \Gamma_2=1+2q-4q^2+2q^3-q^4,\qquad \Gamma_3=1+6q+q^2-13q^3+13q^4-10q^5+3q^6-q^7 .
\ee
The leading correction is of order $q^{N+1-n}$, because each pair of string ends lowers the order of the giant by one.

\subsection{Contributions of several giants}
\label{sec:several}

\paragraph{Two giants.} For $K=2$ the index (\ref{eq:branemeasure}) with lines is a one-variable integral: with $r=z_1/z_2$ the
insertion is $(2+r+r^{-1})^m$. Evaluating it for $|t|>1$ gives the index on two giants with lines in closed form,
\be
\label{eq:twogiant}
I_2\big[(\Tr V\,\Tr V^{-1})^m\big]=\frac{\kappa^2}{2}\Big[\binom{2m}{m}+\beta_Q\,h_m(Q)+\beta_t\,h_m(t^{-1})\Big],\quad h_m(x)=\sum_{l=-m}^m\binom{2m}{m+l}x^{|l|},
\ee
\be
\beta_Q=-\frac{(t-Q^2)(1-Q)(1-t)}{(t-Q)(1+Q)(1-Qt)},\qquad\beta_t=\frac{(t^2-Q)(1-Q)(1-t)}{(t-Q)(1+t)(1-Qt)} .
\ee
 The terms with $\beta_Q$ and $\beta_t$ come from the two poles of the measure inside the unit circle, at $r=Q$ and at $r=t^{-1}$.

\paragraph{All orders: a gas of giants.} The sum over all $K$ can be done after expanding the insertion in Macdonald polynomials. Let
$(\Tr U)^n=\sum_{\lambda\vdash n}c_\lambda\,P_\lambda(U;Q,t)$, and let $w_\lambda=c_\lambda^2\langle P_\lambda,P_\lambda\rangle_{Q,t}/\sigma^{2n}$, with $\sum_\lambda w_\lambda=n!$
(see appendix~\ref{app:conventions} for the notation). The half-index weight is the Macdonald measure, the $P_\lambda$ are orthogonal for it, and their norms at finite $N$ are (\ref{eq:normbox}). This gives, for every $N$ (the steps are in appendix~\ref{app:gas}),
\be
\label{eq:gas}
\frac{\HI_N\big[(\Tr U)^n(\Tr U^{-1})^n\big]}{\sigma^{2n}\,\HI_\infty}=\sum_{\lambda\vdash n}w_\lambda\,\Phi_\lambda(t^N),\qquad
\Phi_\lambda(T)=\exp\Big(\sum_{k\ge1}\frac{T^k}{k}\,\frac{t^k-Q^k}{1-Q^k}\,p_k(\mathsf s_\lambda)\Big),
\ee
where $p_k(\mathsf s_\lambda)=\sum_i\big(Q^{k\lambda_i}-1\big)t^{-ik}+1/(t^k-1)$ is the $k$-th power sum of the variables $Q^{\lambda_i}t^{-i}$, $i\ge1$, one for each row of $\lambda$ including the empty ones, continued from $|t|>1$ (appendix~\ref{app:gas}). Each component $P_\lambda$ of the insertion contributes with the weight
$w_\lambda$, and for each $\lambda$ the giants form a free gas. Indeed, $\Phi_\lambda$ is a plethystic exponential, in which the term of order
$T^K$ is the contribution of $K$ giants and the lines enter only through the one-giant letter (appendix~\ref{app:gas}). For
$\lambda=\emptyset$ it is the half-index without lines. For generic $t$ and $Q$, $\Phi_\lambda(t^N)$ vanishes when $\lambda$ has more
than $N$ rows, so the sum runs over all $\lambda\vdash n$ and $N$ enters only through $T=t^N$. The expansion in $T$ is
(\ref{eq:braneGGE}). The dependence on $N$ in (\ref{eq:gas}) is that of Macdonald's norm formula (\ref{eq:normbox}), which was used for the two-point functions of the half-index in \cite{Hatsuda:2025yzp,Li:2026ncg}. What is new here is its form as an expansion in $T=t^N$: by Theorem~\ref{thm:general} the term of order $T^K$ is the contribution of $K$ giants with their string ends, and the sum over $K$ exponentiates.

\paragraph{Convergence.} The right-hand side of (\ref{eq:braneGGE}) is a series in $T$ whose coefficients contain negative powers of
$t$, up to $t^{-Kn}$. By (\ref{eq:gas}) it is the expansion of the functions $\Phi_\lambda(T)$, whose singularities are the poles of
$1/(QT;Q)_\infty$ and of the product over the boxes of $\lambda$ in (\ref{eq:Phiprod}). The nearest one is the pole at $T=t^n/Q$ of the
box $(n,1)$, present for $\lambda=(1^n)$, so at $T=t^N$ the series converges if and only if $|t|^{\,n-N}>|Q|$, in particular for all
$N\ge n$. The pole belongs to the totally antisymmetric component of the insertion, $\lambda=(1^n)$, which vanishes on $U(N)$ for $n>N$. The condition can therefore fail only for $N<n$, when the $n$ lines are too many for their antisymmetric combination to exist in $U(N)$. The series then has to be resummed, which is the analytic continuation familiar from the full index \cite{Imamura:2022AnalyticGG}. At a fixed order in $Q$ the sum over $K$ converges for every $N$, by Theorem~\ref{thm:general}. The condition arises because the coefficients are first summed in $Q$. The failure of the expansion with D1-branes at a number of giants equal to twice the charge of the line (section~\ref{sec:d1}) is an exchange of two sums of the same kind.

\paragraph{'t~Hooft lines at the Nahm pole.} Under S-duality a Wilson line in a representation $R$ is mapped to the 't~Hooft line
whose magnetic charge is the highest weight of $R$ \cite{Kapustin:2005py}. Correspondingly, the Neumann boundary condition with Wilson
lines is expected to be mapped to the regular Nahm pole boundary condition with 't~Hooft lines. In \cite{Hatsuda:2025yzp} the
two-point functions of the 't~Hooft lines dual to the antisymmetric Wilson lines were proposed to follow from the Dirichlet
half-index by a Higgsing prescription, and they were found to agree, after the substitution $t\to Q/t$, with those of the Wilson
lines, among them (\ref{eq:HOtwopoint}). If this proposal is assumed, the expansions of this section are also, after the same substitution, expansions in giants of
the two-point functions of these 't~Hooft lines. These are (\ref{eq:braneGGE}) at $n=1$ and, for the antisymmetric line of rank $k$, whose
character is $P_{(1^k)}$ \cite{Hatsuda:2025yzp}, the expansion in powers of $t^N$ of $\HI_N\big[P_{(1^k)}(U)\,P_{(1^k)}(U^{-1})\big]/\HI_\infty=\langle P_{(1^k)},P_{(1^k)}\rangle_{Q,t}\,\Phi_{(1^k)}(t^N)$, which follows from (\ref{eq:normbox}) and (\ref{eq:Phiprod}).

\subsection{A relation between the half-index and the full index}

The free-gas representation (\ref{eq:gas}) can be phrased as a statement about operators, which also relates the half-index to the
full index. On the Fock space of the traces, with the inner product (\ref{eq:Macscalar}), not that of appendix~\ref{app:general}, let $G^\perp$ be the adjoint of the
multiplication by $G$ and $|0\rangle=1$ the vacuum. We call $D(T)=\sum_KT^KD_K$ the giant operator, where $D_K$ is the $U(K)$ integral
(\ref{eq:branemeasure}) with the normal-ordered product of $K$ vertex operators of \cite{Feigin:2009FHHSY} inserted,
\[\eta(z)=\exp\Big(\sum_{k\ge1}\frac{1-t^{-k}}{k}\,p_k\,z^k\Big)\exp\Big(-\sum_{k\ge1}(1-Q^k)\,z^{-k}\frac{\partial}{\partial p_k}\Big),\]
which at $Q=0$ are those of (\ref{eq:vertex}). In the notation
of \cite{Feigin:2009FHHSY}, $D_K$ is $\kappa^K/K!$ times the element $\mathcal O(\epsilon_K(z;Q/t))$ of their commutative family, with
$(q_1,q_2,q_3)=(Q^{-1},t,Q/t)$, so it is diagonal on the Macdonald functions \cite[Props.~1.16, 1.18]{Feigin:2009FHHSY}.

The eigenvalue of $D(T)$ follows from Theorem~\ref{thm:general}. For the sources, i.e.\ for $F=\mc O_{\bm a,0}$ and $G=\mc O_{\bm b,0}$, the matrix element $\langle0|\,G^\perp D_K\,F\,|0\rangle$ is computed as in appendix~\ref{app:general}, with the vacuum in place of the thermal trace: for the mode $k$ it is (\ref{eq:onemode}) at $\gamma=0$, with $\alpha=a_k$, $\beta=k\,b_k\,(1-Q^k)/(1-t^k)$, $A=(1-t^{-k})\,p_k(z)/k$ and $B=-(1-Q^k)\,p_k(z^{-1})$. Its exponent $\alpha\beta+\beta A+\alpha B$ is the exponent $k\,a_kb_kf_k$ of the free-string factor plus, after the rescaling $z_a\to t^{1/2}z_a$ of appendix~\ref{app:general}, the insertion of (\ref{eq:general}) with the weights (\ref{eq:halfweights}). The matrix element is therefore the term with $K$ giants of (\ref{eq:general}) at $u=0$. By Theorem~\ref{thm:general}, the half-index with this insertion, divided by $\HI_\infty$, is $\langle0|\,G^\perp D(t^N)\,F\,|0\rangle$. On the other hand, by the orthogonality of the $P_\lambda$ at finite $N$ and their norms (\ref{eq:normbox}), the same ratio is the matrix element, between $G$ and $F$, of the operator that is diagonal on the $P_\lambda$ with eigenvalue $\Phi_\lambda(t^N)$, as in (\ref{eq:gas}). The two agree for every $N$. At each order in $Q$ both are entire functions of $T$, the first by appendix~\ref{app:general} and the second by (\ref{eq:Phiprod}), and the points $T=t^N$ accumulate at $T=0$, so the eigenvalue of $D(T)$ on $P_\lambda$ is $\Phi_\lambda(T)$. For general insertions, generated by the sources, the half-index and the full index are
\be
\label{eq:vacuumtrace}
\begin{aligned}
\frac{\HI_N\big[F(U)\,G(U^{-1})\big]}{\HI_\infty}&=\langle0|\,G^\perp\,D(t^N)\,F\,|0\rangle,\\
\frac{I_N\big[F(U)\,G(U^{-1})\big](t,u;Q)}{\HI_\infty}&=\tr\Big(u^{\mathsf d}\,G^\perp\,D(t^N)\,F\Big),
\end{aligned}
\ee
where $\mathsf d=\sum_kk\,p_k\partial_{p_k}$ is the degree operator. \emph{The half-index is thus the vacuum expectation value of the giant operator, and the
full index is its trace}, with a fugacity $u$ for the degree. The second formula follows in the same way, from (\ref{eq:onemode}) at $\gamma=u^k$ and Theorem~\ref{thm:general} for the deformed index. In the trace each oscillator of the mode $k$ contributes the
factor $1/(1-u^k)$ by which the weights of the free string and of the string ends of the two cases differ, eqs.~(\ref{eq:fgindex}) and
(\ref{eq:halfweights}). Without lines the second formula is the expression of the deformed index as a sum over partitions of
\cite{Hatsuda:2025DeformedSchur}.

Taking the trace in the basis of the Macdonald functions, the second line of (\ref{eq:vacuumtrace}) reads
\be
\label{eq:cauchyglue}
I_N\big[F(U)\,G(U^{-1})\big](t,u;Q)=\sum_\lambda u^{|\lambda|}\,b_\lambda(Q,t)\;\HI_N\big[F(U)P_\lambda(U)\,G(U^{-1})P_\lambda(U^{-1})\big](Q,t).
\ee
 Thus the full index is the half-index with a pair of boundary lines $P_\lambda$ inserted and summed over $\lambda$. Without $F$ and $G$ this is the Cauchy identity used in \cite[(2.17), (3.3)]{Hatsuda:2025DeformedSchur}. Its kernel, $\exp\sum_k\frac{u^k}{k}\frac{1-t^k}{1-Q^k}\,p_k(U)p_k(U^{-1})$, has in its exponent the difference between the single-letter indices of the full index and of the half-index, i.e.\ it restores the letters that are frozen at the Neumann boundary. Other decompositions of full indices into half-indices with lines are those of \cite{Lu:2025ecb} for pure $\mc N=2$ SYM and \cite{Gaiotto:2024osr} for Dirichlet boundary conditions.

\subsection{The unrefined point: a Fermi sea deformed by the lines}
\label{sec:N4point}

For general $t$ and $Q$ the sum over the giants is not the partition function of fermions alone: in $\HI_N/\HI_\infty=(tT;t)_\infty/(QT;Q)_\infty$ the numerator has the form of a
partition function of fermions with weights $t^{N+1+j}$, $j\ge0$, and the denominator that of bosons with weights $t^NQ^{j+1}$. Only
the fermionic factor is left when the bosonic one is absent, at $Q\to0$, or when it cancels against half of the fermionic one, at the unrefined point $Q=t^2$. This cancellation was noted in \cite{Hatsuda:2024ETW}. There, with $t=q$ and $Q=q^2$, the expansion becomes much simpler. Without lines,
\be
\frac{\HI_N}{\HI_\infty}=(q^{N+1};q^2)_\infty=\sum_{K\ge0}(-1)^K\frac{q^{K(N+K)}}{(q^2;q^2)_K} .
\ee
This is the grand partition function of fermions with levels $N+1+2j$, $j\ge0$, and fugacity $-1$: the term with $K$ giants is the sum over the states of $K$ fermions, and it starts with the Fermi sea in which the lowest $K$ levels are filled, $q^{K(N+K)}$.\footnote{This sum over the states of fermions should not be read as Fermi statistics of the giants in the bulk.} As shown below, the fermions are the eigenvalues of the holonomy $V$ of the $U(K)$ theory on the giants, one for each giant, and the level $N+1+2j$ belongs to an eigenvalue of momentum $j$ on the circle. The exclusion is that of the eigenvalues of a gauged matrix model, as for the fermions of the index in section~\ref{sec:doublederiv}. The expansion above is that of \cite{Hatsuda:2024ETW} at the unrefined point. A Fermi sea of the same kind, with levels $N+1+j$, appears in the $\tfrac12$-BPS limit $Q\to0$ at fixed
$t$, eq.~(\ref{eq:halfBPS}). In \cite{Hatsuda:2024ETW} it was obtained from the semiclassical analysis of the D3-brane, see (2.102) there, matched to the gauge-theory expansion (3.28)--(3.29). The sign $(-1)^K$ of the $\tfrac12$-BPS expansion was explained in the bulk in different ways in \cite{Lee:2022vig,Eleftheriou:2023jxr,Lee:2024hef}.

At the unrefined point the index on the giants reduces to the partition function of a matrix quantum mechanics. The measure (\ref{eq:branemeasure}) collapses: since
$Q/t=t$, two of its four factors cancel, and
\be
\label{eq:MQM}
I_K[\mc O](q^{-1},q^2;0)=(-1)^Kq^{K^2}\,\mc Z_K[\mc O],\qquad
\mc Z_K[\mc O]=\frac1{K!}\oint\prod_{a=1}^K\frac{dz_a}{2\pi iz_a}\;\frac{\prod_{a\ne b}(1-z_a/z_b)}{\prod_{a,b}(1-Q\,z_a/z_b)}\;\mc O(z).
\ee
Here $\mc Z_K$ describes a $U(K)$ gauged quantum mechanics with one adjoint boson $Z$ of weight $Q$, and without insertion
$\mc Z_K=1/(Q;Q)_K$. The lines put $m$ fundamental and $m$ antifundamental charges in it, and their correlators
$\langle(\Tr V\,\Tr V^{-1})^m\rangle_K=\mc Z_K[(\Tr V\Tr V^{-1})^m]/\mc Z_K$ are polynomials in $Q$:
\begin{center}
\small
\renewcommand{\arraystretch}{1.2}
\begin{tabular}{cccc}
\hline
& $m=1$ & $m=2$ & $m=3$ \\
\hline
$K=1$ & $1$ & $1$ & $1$ \\
$K=2$ & $1+Q$ & $(1+Q)(2+Q)$ & $(1+Q)(5+4Q+Q^2)$ \\
$K=3$ & $1+Q+Q^2$ & $2+4Q+5Q^2+3Q^3+Q^4$ & $6+17Q+26Q^2+24Q^3+14Q^4+5Q^5+Q^6$ \\
\hline
\end{tabular}
\end{center}
The first column, $1+Q+\dots+Q^{K-1}$, counts the states $\bar a\,Z^ka$ with $k<K$, where $a,\bar a$ are the two charges: an open string
made of $k$ quanta of $Z$ stretched between the two string ends, cut off by the Cayley--Hamilton relation of a $K\times K$ matrix.
This is the matrix-model form of the open strings attached to giant gravitons of
\cite{Balasubramanian:2002OpenStrings,Balasubramanian:2004EmergentGauge}, see also \cite{deMelloKoch:2007rqf}. With (\ref{eq:MQM}), the expansion (\ref{eq:braneGGE}) reads
\be
\label{eq:braneN4}
\frac{\HI_N\big[(\Tr U)^n(\Tr U^{-1})^n\big]}{\sigma^{2n}\,\HI_\infty}
=\sum_{K\ge0}(-1)^K\frac{q^{K(N+K)}}{(q^2;q^2)_K}\sum_{m=0}^n\binom nm^2(n-m)!\;y^m\;\langle(\Tr V\,\Tr V^{-1})^m\rangle_K ,
\ee
with $\sigma^2=1+q$ and $y=(1-q)^2(1+q)/q$. It holds for $N\ge n-1$ (appendix~\ref{app:gas}), which is the condition of section~\ref{sec:several} at $Q=t^2$. For smaller $N$ the series sums, at this point, to
the continuation in $q^N$, which differs from the half-index.

With lines the Fermi sea is deformed, and the sum over giants can still be done. At $Q=t^2$ the gas (\ref{eq:gas}) telescopes along
the columns of $\lambda$, and
\be
\label{eq:N4fermi}
\frac{\HI_N\big[(\Tr U)^n(\Tr U^{-1})^n\big]}{\sigma^{2n}\,\HI_\infty}
=\sum_{\lambda\vdash n,\ \ell(\lambda)\le N}w_\lambda\;\prod_{j\ge1}\big(1-q^{\,N+2j-1-\lambda'_j}\big),
\ee
where $\lambda'_j$ is the height of the $j$-th column of $\lambda$. For $n=1$ this is the two-point function
(\ref{eq:HOtwopoint}) of \cite{Hatsuda:2025yzp} at $Q=t^2$. The lines lower the $j$-th level of the fermions by $\lambda'_j$, and the expansion in
giants is the expansion of this deformed Fermi sea. For instance, for $N\ge n-1$ the right-hand side is
$(q^{N+2n+1};q^2)_\infty\,\mathcal P_n(q^N)$, with $\mathcal P_1(X)=1-X$ and $\mathcal P_2(X)=\big(2q-(1+2q-2q^2+2q^3+q^4)X+2q^3X^2\big)/q$.

Finally, the fundamental lines can all be collected in one determinant. The measure of (\ref{eq:MQM}) is a Cauchy determinant: the eigenvalues $z_a$ of $V$ are the positions of $K$ free fermions on a circle, and the state of momentum $i$ has the weight $Q^i$, so the sum over $K$ with a
one-body insertion is a Fredholm determinant. For the generating function of the fundamental lines (see appendix~\ref{app:gas} for details),
\be
\label{eq:N4fred}
\frac{\HI_N\big[e^{a\Tr U+b\Tr U^{-1}}\big]}{\HI_\infty}
=e^{ab(1+q)}\,\det_{i,j\ge0}\Big(\delta_{ij}-q^{N+1+2i}\,I_{i-j}(2c)\Big),\qquad c^2=\frac{(1-q^2)^2}{q}\,ab ,
\ee
with $I_k$ the modified Bessel functions. As for (\ref{eq:braneN4}), the two sides agree in the terms $(ab)^n$ with $n\le N+1$. Beyond this order,
the determinant is the continuation in $q^N$. Without lines the matrix is diagonal, and the determinant is $(q^{N+1};q^2)_\infty$, the product over the levels of the 
fermions. The lines act on them by multiplication with $e^{c(z+1/z)}$, where $z$ is the position of a fermion: each string end changes the momentum of one eigenvalue by one unit. In the expansion of
the determinant in its principal minors, the term with $K$ giants is the sum of the minors of order $K$, each with the factor
$(-1)^Kq^{K(N+1)}$.\footnote{The minor with rows and columns $i_1<\dots<i_K$ is $(-1)^Kq^{K(N+1)+2(i_1+\dots+i_K)}\det_{a,b}I_{i_a-i_b}(2c)$. The
lowest minor is $\tau_K(2c)$, with $\tau_\ell(s)=\det_{1\le j,k\le\ell}I_{j-k}(s)$, the average of $e^{c(\Tr V+\Tr V^{-1})}$ over $U(K)$, written as a Toeplitz determinant as in \cite{Gessel:1990}.}

That the expansion of a Fredholm determinant is a sum over giants is the mechanism of
\cite{Murthy:2022GGE}, although in that case the terms of the
expansion are not the contributions of the giants one by one (section~\ref{sec:background}). For the $\tfrac12$-BPS index these terms have recently been attributed to pairs of D5-branes extended in $AdS_5$ \cite{Dowd:2026pkl}. Here the
determinant is that of the matrix quantum mechanics on the giants, and the lines enter through the Toeplitz matrix $I_{i-j}(2c)$,
whose symbol, i.e.\ generating function $\sum_kI_k(2c)z^k$, is $e^{c(z+1/z)}$.

%%%%%%%%%%%%%%%%%%%%%%%%%%%%%%%%%%%%%%%%%%%%%%%%%%%%%%%%%
\section{Comments on the string side}
\label{sec:string}
The expansions of the previous sections were derived in the gauge theory. In this section we read their weights in the dual
string theory. For the Schur index every factor of the weights has a counterpart in the semiclassical string in $AdS_5\times S^5$. For the half-index the same structure is found, with one letter missing, but it cannot be checked in the same way: the dual string sits in the throat of a single NS5-brane, where it has no controlled semiclassical description \cite{Gorbenko:2026zcu}.

\subsection{Free strings and string ends: one missing letter}

Consider a pair of fundamental lines, $k=1$. In terms of the plethystic exponential (\ref{eq:PE}), the weights of
Theorem~\ref{thm:general} at the Schur point are
\be
\label{eq:dictfull}
f_1=\frac{1-Q}{(1-t)(1-u)}=\mathrm{PE}[\,t+u-Q\,],\qquad
g_1=\frac{1-Q}{1-u}=\mathrm{PE}[\,u-Q\,],\qquad t^{-1}\ \text{per pair of ends} ,
\ee
and for the half-index, (\ref{eq:halfweights}),
\be
\label{eq:dicthalf}
f_1=\frac{1-Q}{1-t}=\mathrm{PE}[\,t-Q\,],\qquad g_1=1-Q=\mathrm{PE}[\,-Q\,],\qquad t^{-1}\ \text{per pair of ends} .
\ee

For the Schur index the three factors have a counterpart on the string side. The first is the index of the fluctuations of the free string
(section~\ref{sec:wilson}), a fundamental string with world-sheet $AdS_2\subset AdS_5$ that ends on the two lines. Of its fluctuations, two bosons from $S^5$ and one fermion are BPS, with fugacities $t$, $u$ and $-Q$ \cite{Gang:2012yr}. The second was identified
in \cite{Imamura:2024LineGGE}: when a giant is present the string can break on it, and each of the two halves, stretched from a line
to the D3-brane, keeps the modes $u$ and $-Q$, while the mode $t$ is absent. The factor $t^{-1}$ and the sign of each string end
were fixed in \cite{Imamura:2024LineGGE,Imamura:2024GeneralWilson} by comparison with the gauge theory
(section~\ref{sec:doublesumlines}), and the factor was related in \cite{Beccaria:2024lbt} to a supersymmetric Casimir energy of the two half-strings. In
Theorems~\ref{thm:general} and \ref{thm:double} the three factors come out of the gauge theory, for any set of lines and any number of giants. At winding $k$ each string end on the giants has the weight $-g_k\,t^{-k/2}$.

At the same $t$ and $Q$, i.e.\ with $u=Q/t$ in (\ref{eq:dictfull}), the weights (\ref{eq:dicthalf}) lack the letter $u$, in the free string and in each string end, and nothing else has changed. In particular, the factor $t^{-1}$ of a pair of ends is the same. The weight of a pair of string ends relative to a free string, $y$ of (\ref{eq:ydef}), is therefore that of the Schur
index times $1-u$, and at winding $k$ times $1-u^k$. In the gauge theory the origin of the missing letter is clear. At the Schur
point $t$ and $u$ are the fugacities of the two adjoint scalars that contribute to the index. At the Neumann boundary one of the
two is frozen and only the other fluctuates \cite{Hatsuda:2025yzp}, so the scalar of fugacity $u$ does not contribute to the single-letter index, and the letter $u$ is absent from the weights $f_k$ and $g_k$.\footnote{This counting applies to the weights of the strings. It does not relate the giants themselves in a simple way: the index on $K$ giants is $I_K(t^{-1},Q;u)$ for
the deformed index and $I_K(t^{-1},Q;0)$ for the half-index, which at $K=1$ are a ratio of theta functions and the rational
function (\ref{eq:I1I2}), respectively.}

For the free string the weight $f_1$ of (\ref{eq:dicthalf}) was found in \cite{Gorbenko:2026zcu}. It is the planar index of a fundamental Wilson line on the Neumann boundary computed there, eq.~(3.84), with $t=\xi/\eta$ and $Q=\xi^3/\eta$ in terms of the fugacities used there. As noted there, it also follows from the large-$N$ limit of the two-point function of fundamental boundary lines in \cite{Hatsuda:2025yzp}. It is generated by the displacement multiplet of the line alone, as is the index of the line without boundary. What
Theorem~\ref{thm:general} adds are the strings that end on the giants: each string end lacks the same letter, and the factor
$t^{-1}$ of a pair of ends is unchanged.

\paragraph{Free strings and giants.} In both theorems the free-string factor does not depend on the number or the species of the giants. In the proposals of \cite{Imamura:2024LineGGE,Imamura:2024GeneralWilson} this is part of the form of the expansion: the index is a product over the components of a configuration, the giants with their string ends and the unbroken strings. It is not obvious, since an unbroken string can break on the same giants. The proofs show that it is exact, and how it arises in the gauge theory: in Theorem~\ref{thm:general} the contraction of two sources does not involve the vertex operators of the giants, and in Theorem~\ref{thm:double} the anomalies of the two edges are exactly quadratic in the sources and do not depend on the fugacities $A$, $B$ of the gases of the giants (section~\ref{sec:doublederiv}). We do not know a derivation on the string side, which would have to show that the BPS modes of an unbroken string are not changed by the giants.
\subsection{The dual string}

The string dual to a line on the boundary was studied in \cite{Gorbenko:2026zcu}, in the supergravity solutions of
\cite{DHoker:2007Interface,Aharony:2011D3NS5} for $N$ D3-branes ending on $N_5$ NS5-branes. The Neumann boundary condition is
$N_5=1$. The string has world-sheet $AdS_2\subset AdS_4$, and it preserves half of the supersymmetries of the background at one
point of the internal space \cite{Coccia:2021AdSBCFT}, which at large 't~Hooft coupling, $\lambda\gg N_5^2$, lies in the throat of the five-branes. There its eight transverse fluctuations see two different scales, with the expansion parameters \cite{Gorbenko:2026zcu}, eq.~(3.46)
\be
\label{eq:twoparameters}
\frac{\alpha'}{R^2_{AdS}}=\frac{4N_5}{\lambda}\qquad\text{and}\qquad\frac{\alpha'}{R^2_{S^3}}=\frac{1}{N_5} .
\ee
The first parameter controls the two directions in $AdS_4$ and the two along the
two-sphere wrapped by the five-branes, as $1/\sqrt\lambda$ does for the string of a Wilson line in $AdS_5\times S^5$. The second
controls the four directions of the throat: three are tangent to the three-sphere that carries the flux of the five-branes, and
one is radial. For the Neumann boundary condition the second parameter is one. Increasing $\lambda$ does not move the string out of
the throat, where the curvature remains of order one in string units, and the semiclassical description of the string is not
controlled even at strong coupling \cite{Gorbenko:2026zcu}.

The gauge theory locates the missing letter. The three directions tangent to the three-sphere are rotated by the $SU(2)$
R-symmetry of the three scalars that are frozen at the boundary \cite{Coccia:2021AdSBCFT,Gorbenko:2026zcu}. The scalar of fugacity $u$ at the Schur point is a complex combination of two of them. So the letter that the exact weights (\ref{eq:dicthalf}) do not contain is the one carried by the
fluctuations of the string in the throat, those that are strongly coupled on the world-sheet when $N_5=1$. In \cite{Gorbenko:2026zcu} the index of
the line was taken to suggest that for a single five-brane the world-sheet theory has fluctuations only in $AdS_4$ and along the
two-sphere, the directions of the throat being absent. Such a description should account for two features of the string ends found here. First, $g_1=1-Q$: the index of a string that ends on a giant of the end-of-the-world region contains one fermionic letter and no bosonic one. Second, the factor $t^{-1}$ of a pair of ends is the same as for the Schur index. By Theorem~\ref{thm:general} it is the same for every letter, while its relation to a Casimir energy \cite{Beccaria:2024lbt} was found for a semiclassical string, a description that is not controlled here. A derivation of (\ref{eq:dicthalf}) from the string
side is not available, either for the free string or for the strings that end on the giants of the end-of-the-world region.

%%%%%%%%%%%%%%%%%%%%%%%%%%%%%%%%%%%%%%%%%%%%%%%%%%%%%%%%%
\section{Summary and outlook}
\label{sec:discussion}
We have proved the giant graviton expansions of the Schur index of $\mc N=4$ $U(N)$ SYM with any number of Wilson lines in any
representations, as identities between formal series, in the sense stated in Theorems~\ref{thm:general} and
\ref{thm:double}. The first expansion, Theorem~\ref{thm:general}, has one species of giants and holds for a general single-letter index; its proof extends that of \cite{Huang:2026GGE}, with the lines added as sources. The second, Theorem~\ref{thm:double}, has two species and holds only for the Schur index; we prove it taking the case without lines of \cite{Huang:2026GGE} as input. The new ingredients of the proof are the anomalies of the two edges, at different temperatures, of the Fermi sea formed by the fermions of the index, and their gluing. 

Applied to the Schur index, the two theorems give expansions of the same function in two different regimes of the fugacities (section~\ref{sec:background}). In both, at each number of giants, the strings attached to the lines either join them in pairs, as at large $N$, or end on the giants, where their ends are lines of the gauge theory living on the branes. The weights of the strings come out of the proofs with no additional input,
including the factor $t^{-k}$ for a pair of string ends of winding $k$ and the sign of each end, which in the proposals had been fixed
by comparison with the gauge theory. With D1-branes as sources, Theorem~\ref{thm:double} proves the expansion proposed in \cite{Imamura:2026TubularD3} for a bare 't~Hooft line order by order in the number of D1-branes, and it traces the failure found there, at a number of giants equal to twice the charge of the line, to the sum over the D1-branes being done first (section~\ref{sec:d1}).

For the Neumann half-index the structure is the same, free strings and string ends, with different weights. There the expansion can be made explicit (section~\ref{sec:half}): the one-giant term is given by a Laguerre polynomial, the sum over all giants is a weighted sum of partition functions of free gases of giants, and at the unrefined point $t=Q^{1/2}$ the lines deform the Fermi sea of the eigenvalues of the holonomy on the giants. There the sum over the giants is a Fredholm determinant, which reproduces the half-index for up to $N+1$ pairs of lines. On the string side the weights of the half-index lack one letter with respect to those of the Schur index, and they cannot be compared with a semiclassical string, because the Neumann boundary condition corresponds to a single five-brane \cite{Gorbenko:2026zcu} (section~\ref{sec:string}). We close with some open
problems that seem worth examining in future work.

\paragraph{Beyond the Schur point.} Our proof of Theorem~\ref{thm:double} uses the free-fermion form
of the index, which is special to the Schur point. It would be useful to obtain the expansion with two species in the free-boson language of
section~\ref{sec:general}, where a giant of the first species is a vertex operator. Such a derivation would relate the two theorems, and it might extend the second one beyond the Schur
point, for instance to a symmetric expansion of the deformed index. The form of such an extension is not obvious: for free multi-matrix models, expansions with several species of giants were found to involve indices on the giants that depend on $N$ \cite{Bottesi:2026chs}. The three-species expansion of the superconformal index proposed in \cite{Imamura:2021ytr} is also open \cite{Huang:2026GGE}. 

\paragraph{Large representations.} Both theorems cover every representation, since the characters are polynomials in
the power sums. A line in a representation with $n$ boxes is the end of $n$ fundamental strings. When $n$ is of order $N$, these
strings are more naturally described by a single D-brane that carries their charge as electric flux: a D3-brane for the symmetric
representations \cite{Drukker:2005DFiol} and a D5-brane for the antisymmetric ones \cite{Yamaguchi:2006tq}, see also
\cite{Imamura:2024AntiSym}. For the D3-brane the identification is subtle: the index of its fluctuations does not agree with that of
the symmetric Wilson line \cite{Imamura:2024AntiSym,Imamura:2025fqa}, and it was matched instead, once the D1-branes are included, to that of the bare 't~Hooft line of
charge $(n,0,\dots,0)$ \cite{Imamura:2026TubularD3}. For the symmetric lines the one-giant correction to the two-point function is known exactly at large $n$ \cite{Beccaria:2024LargeReps}. It has not been compared with the fluctuations of the D3-brane in the presence of a giant. The corrections to the limit $n\to\infty$ of the index of the D3-brane are organised in powers
of $Q^n$, one for each D1-brane stretched along a diameter of its two-sphere. The leading one, with one D1-brane, was computed at
$N=\infty$ in \cite{Imamura:2025fqa}. 
Section~\ref{sec:d1} extends this to finite $N$ and to every order in $Q^n$: by Theorem~\ref{thm:double}, each of these corrections has its own expansion in giants.

For the antisymmetric lines an expansion was proposed, and tested numerically, in \cite{Imamura:2024AntiSym}, with D3-branes of a
different kind: disks that end on the D5-brane, which divides the three-spheres wrapped by the giants. Its leading term for $1\ll n\ll N$, the half-index of the Maxwell theory on one disk, was derived from the gauge theory in \cite{Beccaria:2024LargeReps}. At $N=\infty$, the observation
of \cite{Imamura:2024AntiSym} that the corrections at finite $n$ to the two-point function of the antisymmetric lines are given by
half-indices was proven analytically in \cite{Hatsuda:2024ETW}. Since these corrections are present already at $N=\infty$, in
Theorem~\ref{thm:general} they come from the free-string factor alone, not from the sum over giants: the two-point function at
$N=\infty$ is its coefficient $\sum_{\lambda\vdash n}\prod_if_{\lambda_i}/z_\lambda$ \cite{Hatsuda:2023N2star}, and the D3-branes of
\cite{Imamura:2024AntiSym} organise its expansion at large $n$. For the half-index the analogous expansion is
elementary.\footnote{At $N=\infty$ the two-point function of the antisymmetric line with $n$ boxes of the half-index is
$\langle P_{(1^n)},P_{(1^n)}\rangle_{Q,t}=(Q;t)_n/(t;t)_n$, by (\ref{eq:Macnorm}), and by the $q$-binomial theorem its ratio to the
value at $n=\infty$ is $(t^{n+1};t)_\infty/(Q\,t^n;t)_\infty=\sum_{m\ge0}t^{nm}\,Q^m\,(t/Q;t)_m/(t;t)_m$.} Pairs of the D5-branes dual to antisymmetric lines, ending on lines in conjugate representations, were proposed in \cite{Dowd:2026pkl} as the origin of the expansion of \cite{Murthy:2022GGE} for the $\tfrac12$-BPS index (section~\ref{sec:N4point}), which is different from the expansions considered here.

\paragraph{Other gauge groups and boundary conditions.} The proof of Theorem~\ref{thm:general} uses the free-boson
(vertex-operator) realisation of the Hall--Littlewood functions of $U(N)$, and that of Theorem~\ref{thm:double} the free-fermion
form of the $U(N)$ Schur index. Half-indices with lines are known in other cases: for orthogonal and symplectic gauge groups with
the Neumann and Nahm pole boundary conditions \cite{Hatsuda:2025yzp}, for the interfaces made by a single NS5- or
D5-brane with D3-branes on both sides \cite{Hatsuda:2025zvi}, and for interfaces between orthogonal and symplectic
theories \cite{Hatsuda:2026OrthoSymplectic}. Their giant graviton expansions are listed as open problems in
\cite{Hatsuda:2025yzp,Hatsuda:2025zvi,Hatsuda:2026OrthoSymplectic}. For the interfaces, a double-sum
expansion without lines was conjectured in \cite{Hatsuda:2024ETW}. For orthogonal and symplectic groups the expansions are expected
to have a different structure, because the D3-branes can wrap the torsion cycles of $\mathbb{RP}^5$
\cite{Hatsuda:2026OrthoSymplectic}, as observed for the indices of orientifold and S-fold theories
\cite{Arai:2019SFold,Fujiwara:2023SimpleSum} and derived in the bulk for the $\tfrac12$-BPS index \cite{Eleftheriou:2025lac}. For the Schur index of the S-fold theories, which include $\mc N=4$ SYM with
orthogonal gauge groups, the leading finite-$N$ corrections in the presence of lines, due to singly wrapped giants, were computed on the string side and compared with the gauge theory in \cite{Imamura:2026SfoldLines}. For orthogonal and symplectic gauge groups the line-defect correlators of the full index were computed in \cite{Hatsuda:2025jze}, the deformed Schur index was written with Koornwinder and Macdonald polynomials in \cite{Ren:2025tvx}, and the unflavoured Schur index was given a Fermi-gas form in \cite{Du:2023kfu}. None of these integrals has the form (\ref{eq:introZ}), and it would be interesting to examine 
whether the arguments of sections~\ref{sec:general} and \ref{sec:double} have an analogue for them.

\paragraph{Other 't~Hooft lines at the Nahm pole.} For the 't~Hooft lines dual to the antisymmetric Wilson lines, the expansions of
section~\ref{sec:half} apply if a proposal of \cite{Hatsuda:2025yzp} is assumed (section~\ref{sec:several}). It is an open question whether the expansion in giants carries over to 't~Hooft lines whose charge is not minuscule, such as those dual to the symmetric Wilson lines or those that appear in the product of
several fundamental lines. The prescription of \cite{Hatsuda:2025yzp} is formulated for one pair of lines of minuscule magnetic charge, and the 't~Hooft lines whose charge is not minuscule are affected by monopole bubbling \cite{Kapustin:2006pk}. For the symmetric representations, the
Neumann two-point functions of the Wilson lines were written in \cite{Li:2026ncg} as finite-$N$ sums over Macdonald polynomials, by
the same mechanism as (\ref{eq:boxsum}), and reproduced by operators of the spherical double affine Hecke algebra proposed to describe
the dual 't~Hooft lines. Their identification with the two-point functions at the Nahm pole was left open there. If it holds, these
sums, expanded in $t^N$ as in (\ref{eq:gas}), give the expansion in giants of the 't~Hooft two-point functions.

\paragraph{Many five-branes.} For $N_5\gg1$ NS5-branes, with $N/N_5$ D3-branes ending on each, the string dual to a boundary line is semiclassical at
large $\lambda$ \cite{Gorbenko:2026zcu}. For $\lambda\gg N_5^2$ its two expansion parameters are those of (\ref{eq:twoparameters}), both small. On the gauge theory side, $\mc N=4$ SYM on the
half-space is then coupled to a three-dimensional theory, the infrared limit of a linear quiver gauge theory
\cite{Gaiotto:2008ak}, and besides the lines of $U(N)$ there are the lines of the gauge groups of the quiver. In the brane picture these are strings that end on different segments of D3-branes \cite{Hatsuda:2026OrthoSymplectic}. For a line of the
four-dimensional gauge group the planar index was computed in \cite{Gorbenko:2026zcu} for $N_5\to\infty$: compared with the Neumann boundary it has
one more bosonic letter, $u$ in our variables, carried by the fluctuations of the string in the directions transverse to the five-branes, so that the index is $f_1$ of the Schur index, (\ref{eq:dictfull}). The half-index of this system at finite $N$ is not of the form
(\ref{eq:introZ}), and its expansion in giants is not known. Once it is found, the weights of the strings that end on the giants
could be compared with the one-loop partition function of a string stretched from the boundary to a D3-brane of the
end-of-the-world region, as was done for the full index in \cite{Beccaria:2024lbt}. For a single five-brane, the world-sheet
description suggested in \cite{Gorbenko:2026zcu} should account for the weights (\ref{eq:dicthalf}) of the string ends.

\acknowledgments

This work is supported by the INFN grant GAST.
The use of AI models of the Claude family (Anthropic) is acknowledged for assistance with
computations and the TikZ code of the figures. The authors take full responsibility for the accuracy
and content of the manuscript.

\appendix

%%%%%%%%%%%%%%%%%%%%%%%%%%%%%%%%%%%%%%%%%%%%%%%%%%%%%%%%%
\section{Conventions}
\label{app:conventions}
We collect the notation and the few facts about symmetric functions that are used in the text and in the other appendices. For the
symmetric functions the reference is \cite{Macdonald:1995HallPolynomials}.

\paragraph{Special functions.}
We use the $q$-Pochhammer symbols and the theta function
\be
(a;q)_n=\prod_{j=0}^{n-1}(1-a\,q^j),\qquad(a;q)_\infty=\prod_{j\ge0}(1-a\,q^j),\qquad\theta(x;q)=(x;q)_\infty\,(q/x;q)_\infty .
\ee
 The function $\theta(x;q)$ is the modified theta function of \cite{gasper2011basic}. It vanishes at $x=q^l$, $l\in\mathbb Z$, it obeys $\theta(qx;q)=\theta(1/x;q)=-\theta(x;q)/x$, and it is related to the Jacobi theta function by $\theta_1(z|\tau)=i\,q^{1/8}e^{-i\pi z}(q;q)_\infty\,\theta(e^{2\pi iz};q)$ with $q=e^{2\pi i\tau}$. Euler's identities, used several times, are
\be
\label{eq:Euler}
(z;q)_\infty=\sum_{K\ge0}\frac{(-1)^Kq^{K(K-1)/2}}{(q;q)_K}\,z^K,\qquad\frac{1}{(z;q)_\infty}=\sum_{K\ge0}\frac{z^K}{(q;q)_K} .
\ee

\paragraph{Plethystic exponential.} For a function $f$ of the fugacities we write
\be
\label{eq:PE}
\mathrm{PE}[f]=\exp\sum_{k\ge1}\frac1k\,f(t^k,u^k,Q^k),
\ee
 with all the variables of $f$ raised to the power $k$: the fugacities and, where present, other expansion variables such as
$T=t^N$ in appendix~\ref{app:gas}. It turns the index of a set of letters into the index of the free gas made of them: for a single fugacity $x$, $\mathrm{PE}[x]=1/(1-x)$ for a bosonic letter and $\mathrm{PE}[-x]=1-x$ for a fermionic one.

\paragraph{Partitions.} We denote partitions by Greek letters, $\lambda,\mu,\nu$ (the 't~Hooft coupling, also called $\lambda$, appears only where no partition is used), and integers by Latin letters. A partition $\lambda=(\lambda_1,\lambda_2,\dots)$ is a sequence of integers $\lambda_1\ge\lambda_2\ge\dots\ge0$ with
finitely many non-zero terms, called its parts. Its size is $|\lambda|=\sum_i\lambda_i$, and $\lambda\vdash n$ means $|\lambda|=n$. The
length $\ell(\lambda)$ is the number of parts, and $m_k$ is the number of parts equal to $k$; we also write
$\lambda=(1^{m_1}2^{m_2}\cdots)$. The diagram of $\lambda$ has $\lambda_i$ boxes in row $i$; the box in row $i$ and column $j$ is denoted by
$(i,j)$, and $\lambda'_j$ is the height of column $j$. To each partition we associate a product of power sums,
$p_\lambda=\prod_ip_{\lambda_i}=\prod_kp_k^{m_k}$ with $p_k(U)=\Tr U^k$ (the Latin index distinguishes the single power sum $p_k$ from the product $p_\lambda$), and the number $z_\lambda=\prod_kk^{m_k}\,m_k!$.
For example, $\lambda=(3,1)$, with diagram

\begin{tikzpicture}[scale=0.28,baseline=-1.7mm]\draw (0,0) grid (3,1);\draw (0,-1) rectangle (1,0);\end{tikzpicture}\,,
has $|\lambda|=4$, $\ell(\lambda)=2$, $m_1=m_3=1$, column heights $\lambda'=(2,1,1)$, $p_\lambda=p_3\,p_1$ and $z_\lambda=3$. The insertion $(\Tr U)^n$ of the $n$ fundamental lines of section~\ref{sec:half} is $p_{(1^n)}$, with $\lambda=(1^n)$ a single column and $z_{(1^n)}=n!$.

\paragraph{Macdonald polynomials.} At $N=\infty$ the half-index with insertions defines an inner product on the functions of the
traces, for which the products $p_\lambda$ are orthogonal,
\be
\label{eq:Macscalar}
\langle p_\lambda,p_\mu\rangle_{Q,t}=\lim_{N\to\infty}\frac{\HI_N\big[p_\lambda(U)\,p_\mu(U^{-1})\big]}{\HI_N}
=\delta_{\lambda\mu}\,z_\lambda\prod_{i=1}^{\ell(\lambda)}\frac{1-Q^{\lambda_i}}{1-t^{\lambda_i}} .
\ee
For instance $\langle p_1,p_1\rangle_{Q,t}=(1-Q)/(1-t)=\sigma^2$, the propagator (\ref{eq:propagator}) of one pair of fundamental lines
at $u=0$, and $\langle p_1^n,p_1^n\rangle_{Q,t}=n!\,\sigma^{2n}$. Let $m_\lambda$ be the monomial symmetric function (not to be confused with the multiplicities $m_k$), the sum of the distinct
monomials obtained from $z_1^{\lambda_1}z_2^{\lambda_2}\cdots$ by permuting the eigenvalues $z_i$ of $U$. The Macdonald polynomials
$P_\lambda(U;Q,t)$, with parameters $(q,t)=(Q,t)$ in the notation of \cite{Macdonald:1995HallPolynomials}, are fixed by two conditions \cite[VI~(4.7)]{Macdonald:1995HallPolynomials}: they are orthogonal, $\langle P_\lambda,P_\mu\rangle_{Q,t}=0$ for $\lambda\ne\mu$, and
$P_\lambda=m_\lambda+\sum_{\mu<\lambda}(\dots)\,m_\mu$, where $\mu<\lambda$ means $\mu\ne\lambda$, $|\mu|=|\lambda|$ and
$\mu_1+\dots+\mu_i\le\lambda_1+\dots+\lambda_i$ for all $i$ (the dominance order). They are homogeneous of degree $|\lambda|$, and their norms are \cite[VI~(6.19)]{Macdonald:1995HallPolynomials}
\be
\label{eq:Macnorm}
\langle P_\lambda,P_\mu\rangle_{Q,t}=\frac{\delta_{\lambda\mu}}{b_\lambda(Q,t)},\qquad
b_\lambda(Q,t)=\prod_{(i,j)\in\lambda}\frac{1-Q^{\lambda_i-j}\,t^{\,\lambda'_j-i+1}}{1-Q^{\lambda_i-j+1}\,t^{\,\lambda'_j-i}} .
\ee
Moreover, $P_\lambda(U)=0$ for $U\in U(N)$ if $\ell(\lambda)>N$. For example $P_{(1)}=p_1$, with norm $\sigma^2$, and at degree two
\be
\label{eq:Macexamples}
\begin{aligned}
&P_{(1,1)}=m_{(1,1)}=\tfrac12\big(p_1^2-p_2\big),\qquad P_{(2)}=m_{(2)}+\frac{(1+Q)(1-t)}{1-Qt}\,m_{(1,1)},\qquad m_{(2)}=p_2,\\
&\frac{1}{b_{(1,1)}}=\frac{(1-Q)(1-Qt)}{(1-t)(1-t^2)},\qquad\frac{1}{b_{(2)}}=\frac{(1-Q)(1-Q^2)}{(1-t)(1-Qt)} .
\end{aligned}
\ee
At $Q=t$ the coefficient in $P_{(2)}$ is one, and the $P_\lambda$ are the Schur functions. As elements of the Fock space of the traces, i.e.\ as functions of the power sums $p_k$ (section~\ref{sec:half} and appendix~\ref{app:general}), we call them Macdonald functions.

The Macdonald polynomials remain orthogonal at finite $N$, for the weight of the half-index (\ref{eq:halfindexdef}), and their norm
differs from the norm at $N=\infty$ by a product over the boxes \cite[VI~(9.6)]{Macdonald:1995HallPolynomials}:
\be
\label{eq:normbox}
\frac{\HI_N\big[P_\lambda(U)P_\lambda(U^{-1})\big]}{\HI_N}=\langle P_\lambda,P_\lambda\rangle_{Q,t}\prod_{(i,j)\in\lambda}\frac{1-Q^{j-1}t^{N-i+1}}{1-Q^{j}t^{N-i}} .
\ee
The same ratio is written as a product over pairs of rows in eq.~(3.60) of \cite{Hatsuda:2025yzp}.

\paragraph{Hall--Littlewood functions.} At $Q=0$ the Macdonald polynomials reduce to the Hall--Littlewood functions
$P_\lambda(U;t)$, with $b_\lambda(t)=b_\lambda(0,t)=\prod_k(t;t)_{m_k}$. We use this customary name both for the polynomials in the eigenvalues and for the functions of the power sums. They are the basis used in appendix~\ref{app:general}, with the
inner product (\ref{eq:Macscalar}) at $Q=0$.

%%%%%%%%%%%%%%%%%%%%%%%%%%%%%%%%%%%%%%%%%%%%%%%%%%%%%%%%%
\section{Proof of the general expansion}
\label{app:general}

We prove Theorem~\ref{thm:general}. The case without lines was proven in \cite{Huang:2026GGE}, and we follow the argument of that paper, with the lines added as sources at each step.

\paragraph{The $U(N)$ traces as free bosons.} General insertions of lines are functions of the $U(N)$ traces; we denote such functions by
$F(U)$, $G(U)$, \dots. They are polynomials in the variables $p_1,p_2,\dots$, and a basis is given by the products
$p_\lambda=\prod_kp_k^{m_k}$, labelled by partitions $\lambda$. An insertion is a sum of products $F(U)\,G(U^{-1})$. Let us first
consider the integral (\ref{eq:introZ}) with such an insertion and with the letter $\varphi_k=t^k$ of the solvable example of section~\ref{sec:general}, which we call the reference letter. At $N=\infty$ the $p_k$ are independent Gaussian variables, eq.~(\ref{eq:propagator}), and the correlator of
$F(U)\,G(U^{-1})$ defines an inner product on the polynomials,
\be
\label{eq:inner}
\langle F,G\rangle=\lim_{N\to\infty}\frac{Z_N\big[\varphi;F(U)\,G(U^{-1})\big]}{Z_N[\varphi]}\bigg|_{\varphi_k=t^k},\qquad
\langle p_\lambda,p_\mu\rangle=\delta_{\lambda\mu}\prod_km_k!\Big(\frac{k}{1-t^k}\Big)^{m_k},
\ee
where the second formula follows from Wick's theorem with the propagator (\ref{eq:propagator}) at $\varphi_k=t^k$. It is $\langle\,,\rangle_{0,t}$ of (\ref{eq:Macscalar}), which in this appendix we write $\langle\,,\rangle$. With this inner product the adjoint of the multiplication by $p_k$ is
$p_k^\perp=\frac{k}{1-t^k}\,\partial_{p_k}$.\footnote{On the basis $p_\lambda$: $\langle p_k\,p_\lambda,p_\mu\rangle$ is non-zero only
if $\mu$ is $\lambda$ with one more part equal to $k$, and then by (\ref{eq:inner}) it is
$\langle p_\mu,p_\mu\rangle=(m_k+1)\frac{k}{1-t^k}\langle p_\lambda,p_\lambda\rangle$, with $m_k$ the number of parts $k$ of $\lambda$. This is
$\langle p_\lambda,\frac{k}{1-t^k}\partial_{p_k}p_\mu\rangle$, because $\partial_{p_k}p_\mu=(m_k+1)\,p_\lambda$.} The polynomials in the $p_k$ thus form a Fock space: each mode $k$ is an oscillator, with $c^\dagger=p_k$, $c=\partial_{p_k}$
and $[c,c^\dagger]=1$. The operator $c$ differs from the adjoint $p_k^\perp$ by the factor $k/(1-t^k)$, which does not matter for the traces below. The product $p_\lambda$ is the state with $m_k$ quanta in the mode $k$, and the vacuum is $p_\emptyset=1$. For a function $G$ of the traces we write
$G^\perp$ for the adjoint of the multiplication by $G$. It is $G$ with each $p_k$ replaced by $p_k^\perp$: for instance
$(p_1p_2)^\perp=\frac{2}{(1-t)(1-t^2)}\,\partial_{p_1}\partial_{p_2}$, and for the sources of (\ref{eq:sources}),
$G=\exp\sum_kb_kp_k$ gives $G^\perp=\exp\sum_k\frac{k\,b_k}{1-t^k}\,\partial_{p_k}$, which shifts each $p_k$ by $k\,b_k/(1-t^k)$.

\paragraph{Finite $N$: the reference letter $\varphi_k=t^k$.} For a matrix $U\in U(N)$ the traces $p_k(U)$ with $k>N$ are functions of
$p_1(U),\dots,p_N(U)$. Therefore some polynomials in the $p_k$, the trace relations, vanish identically on $U(N)$, and they are the reason why the
integral at finite $N$ differs from its large-$N$ limit. For the letter $\varphi_k=t^k$ there is a basis in which their effect on the
integral is explicit. The Hall--Littlewood functions $P_\mu(\,\cdot\,;t)$ are another basis of the Fock space, again labelled
by the partitions $\mu$, and orthogonal for (\ref{eq:inner}), $\langle P_\mu,P_\nu\rangle=\delta_{\mu\nu}/b_\mu(t)$. The functions with $\ell(\mu)>N$ vanish on $U(N)$, and they span the trace
relations; the others remain orthogonal at finite $N$ \cite[VI~(9.6) at $Q=0$]{Macdonald:1995HallPolynomials}, \cite[(2.15)]{Huang:2026GGE},
\be
\label{eq:HLorth}
\int_{U(N)}dU\,e^{\sum_k\frac{t^k}{k}p_k(U)p_k(U^{-1})}\,P_\mu(U)\,P_\nu(U^{-1})=\frac{\delta_{\mu\nu}}{b_\mu(t)\,(t;t)_{N-\ell(\mu)}}\quad(\ell(\mu)\le N).
\ee
Compared with $N=\infty$, where the right-hand side is $\delta_{\mu\nu}/\big(b_\mu(t)\,(t;t)_\infty\big)$, the only
effect of finite $N$ in this basis is the factor $(t;t)_\infty/(t;t)_{N-\ell}=(t^{N+1-\ell};t)_\infty$, which depends on the state only through $\ell$,
and which vanishes for $\ell>N$ because it contains $1-t^0$. Define now the diagonal operator $\Pi(T)$ by
$\Pi(T)P_\mu=\big(T\,t^{1-\ell(\mu)};t\big)_\infty P_\mu$, where $T$ is a variable independent of $t$, so that $\Pi(t^N)$ multiplies $P_\mu$ by the factor
$(t^{N+1-\ell(\mu)};t)_\infty$. We keep $T$ separate from $t$ because the expansion in the number of giants is an expansion in powers
of $T$, with coefficients that are rational functions of $t$, as in section~\ref{sec:general}. Expanding $F=\sum_\mu F_\mu P_\mu$ and $G=\sum_\nu G_\nu P_\nu$ and using
(\ref{eq:HLorth}), the integral with the insertion $F(U)\,G(U^{-1})$ is
\be
\sum_{\ell(\mu)\le N}\frac{F_\mu G_\mu}{b_\mu(t)\,(t;t)_{N-\ell(\mu)}}
=\frac{1}{(t;t)_\infty}\sum_\mu\frac{F_\mu G_\mu}{b_\mu(t)}\,\big(t^{N+1-\ell(\mu)};t\big)_\infty ,
\ee
and since $\langle P_\mu,P_\nu\rangle=\delta_{\mu\nu}/b_\mu(t)$ this is
\be
\label{eq:PiN}
\int_{U(N)}dU\,e^{\sum_k\frac{t^k}{k}p_k(U)p_k(U^{-1})}\,F(U)\,G(U^{-1})=\frac{\langle G,\Pi(t^N)F\rangle}{(t;t)_\infty} .
\ee
The operator $\Pi(t^N)$ carries all the dependence on $N$. Two examples. For $F=G=1$ one has $\ell=0$, and (\ref{eq:PiN}) gives
$Z_N/Z_\infty=(t^{N+1};t)_\infty$. For $F=G=p_1=P_{(1)}$ one has $\ell=1$ and $\langle p_1,p_1\rangle=1/(1-t)$, and (\ref{eq:PiN}) gives
$Z_N[\varphi;\Tr U\,\Tr U^{-1}]/Z_\infty=$
$(t^N;t)_\infty/(1-t)$. Their ratio is $\langle\Tr U\,\Tr U^{-1}\rangle_N=(1-t^N)/(1-t)$, the two-point function of the solvable
example of section~\ref{sec:general}.

\paragraph{General letter: a thermal trace.} For a general letter, $\varphi_k=t^k+(1-t^k)\gamma_k$, the integrand contains, besides the weight of the reference letter, an extra exponential, which we expand in the basis $p_\lambda$,\footnote{With $c_k=(1-t^k)\gamma_k/k$, the exponential factorises over the modes,
$\exp\big(c_k\,p_k(U)p_k(U^{-1})\big)=\sum_{m_k\ge0}c_k^{m_k}\big(p_k(U)p_k(U^{-1})\big)^{m_k}/m_k!$; a choice of $m_k$ for every $k$ is a
partition $\lambda=(1^{m_1}2^{m_2}\cdots)$, and by (\ref{eq:inner}) $\prod_kc_k^{m_k}/m_k!=\prod_k\gamma_k^{m_k}/\langle p_\lambda,p_\lambda\rangle$.}
\be
\exp\Big(\sum_k\frac{(1-t^k)\gamma_k}{k}\,p_k(U)\,p_k(U^{-1})\Big)=\sum_\lambda\Big(\prod_k\gamma_k^{m_k}\Big)\,\frac{p_\lambda(U)\,p_\lambda(U^{-1})}{\langle p_\lambda,p_\lambda\rangle}.
\ee
By (\ref{eq:PiN}) with $F\to p_\lambda F$ and $G\to p_\lambda G$, each term is, up to the factor $1/(t;t)_\infty$ of (\ref{eq:PiN}),
$\langle p_\lambda,G^\perp\,\Pi(t^N)\,F\,p_\lambda\rangle/\langle p_\lambda,p_\lambda\rangle$, a diagonal matrix element in the
orthogonal basis $p_\lambda$, weighted by $\gamma_k$ for each quantum of the mode $k$. The sum over $\lambda$ is therefore a trace
over the Fock space. With $Z_\infty[\varphi]=\prod_k(1-t^k)^{-1}(1-\gamma_k)^{-1}$, whose first factor cancels $1/(t;t)_\infty$, we obtain
\be
\label{eq:tracerep}
\frac{Z_N\big[\varphi;F(U)\,G(U^{-1})\big]}{Z_\infty[\varphi]}=\frac{\tr\big(\Theta_\gamma\,G^\perp\,\Pi(t^N)\,F\big)}{\tr\,\Theta_\gamma},\qquad\Theta_\gamma=\prod_k\gamma_k^{\,p_k\partial_{p_k}},
\ee
where $F$ acts by multiplication. This has the form of a thermal expectation value of free bosons:
$p_k\partial_{p_k}$ is the number operator of the mode $k$, and $\Theta_\gamma$ is a Boltzmann weight in which $\gamma_k$ is the factor
of one quantum of that mode. Again, all the dependence on $N$ is in the operator $\Pi(t^N)$.

\paragraph{Giants as vertex operators.} By Euler's identity (\ref{eq:Euler}) with base $t$, written in terms of $x=t^{-1}$ by means of $1/(x;x)_K=(-1)^Kt^{K(K+1)/2}/(t;t)_K$, the eigenvalue of $\Pi(T)$ on $P_\mu$ is, with $\ell=\ell(\mu)$,
\be
\big(T\,t^{1-\ell};t\big)_\infty=\sum_{K\ge0}\frac{T^K\,x^{K\ell}}{(x;x)_K}=1-\frac{t^{1-\ell}}{1-t}\,T+\frac{t^{3-2\ell}}{(1-t)(1-t^2)}\,T^2-\dots
\ee
 For $|t|<1$ this series converges for every $T$. The coefficient of each monomial in the $\gamma_k$ and in the sources in (\ref{eq:tracerep}) is a finite sum of such eigenvalues, so the sum over $K$ in (\ref{eq:general}) converges at each order.
By this expansion we can write $\Pi(T)=\sum_KT^KH^K/(x;x)_K$, where $H$ is the operator diagonal in the Hall--Littlewood basis, with
$H\,P_\mu=t^{-\ell(\mu)}P_\mu$. This operator is known to be the zero mode of a vertex operator of the free bosons
\cite{Feigin:2009FHHSY}, \cite[(2.33)--(2.35)]{Huang:2026GGE},
\be
\label{eq:vertex}
H=\oint\frac{dz}{2\pi iz}\,\eta(z),\qquad\eta(z)=\exp\Big(\sum_{k\ge1}\frac{1-t^{-k}}{k}\,p_k\,z^k\Big)\exp\Big(-\sum_{k\ge1}z^{-k}\frac{\partial}{\partial p_k}\Big).
\ee
For instance, one reproduces $H\cdot1=1$ and $H\,p_1=t^{-1}p_1$ from the first terms of the two exponentials. A term with $K$
giants is therefore a product of $K$ vertex operators, integrated over their positions,
$H^K=\oint\prod_a\frac{dz_a}{2\pi iz_a}\eta(z_1)\cdots\eta(z_K)$. Normal ordering, i.e.\ moving all the derivatives to the right, gives\footnote{The second exponential of $\eta(z_i)$ is a translation,
$p_k\to p_k-z_i^{-k}$. Moving it to the right of the first exponential of $\eta(z_j)$, with $j>i$, gives the factor
$\exp\big(-\sum_k\frac{1-x^k}{k}(z_j/z_i)^k\big)=\frac{1-z_j/z_i}{1-x\,z_j/z_i}$, by $-\sum_ky^k/k=\log(1-y)$; see (2.47) of
\cite{Huang:2026GGE}.}
\be
\eta(z_1)\cdots\eta(z_K)=\prod_{i<j}\frac{z_i-z_j}{z_i-x\,z_j}\;:\!\eta(z_1)\cdots\eta(z_K)\!:\,,
\ee
and the normal-ordered product is symmetric in the $z_a$. For $|x|<1$ the contours can be taken on a common circle, and the
prefactor factorises as
\[
\prod_{i<j}\frac{z_i-z_j}{z_i-x\,z_j}=\prod_{a\ne b}\frac{1-z_a/z_b}{1-x\,z_a/z_b}\;\prod_{i<j}\frac{z_j-x\,z_i}{z_j-z_i} .
\]
The first factor is symmetric, and with
\[
\exp\Big(\sum_{k\ge1}\frac{x^k}{k}\,p_k(z)\,p_k(z^{-1})\Big)=\frac{1}{(1-x)^K}\prod_{a\ne b}\frac{1}{1-x\,z_a/z_b}
\]
it gives the measure below. Since the rest of the integrand is symmetric in the $z_a$, the second factor can be replaced by its average over the permutations of the $z_a$, i.e.\ by $1/K!$ times the sum \cite[III~(1.4)]{Macdonald:1995HallPolynomials}
\[
\sum_{\sigma\in S_K}\sigma\Big[\prod_{i<j}\frac{z_j-x\,z_i}{z_j-z_i}\Big]=\frac{(x;x)_K}{(1-x)^K} .
\]
This gives \cite[(2.52)]{Huang:2026GGE}
\be
\label{eq:HK}
\frac{H^K}{(x;x)_K}=\frac{1}{K!}\oint\prod_{a=1}^K\frac{dz_a}{2\pi iz_a}\;\prod_{a\ne b}\Big(1-\frac{z_a}{z_b}\Big)\;
\exp\Big(\sum_{k\ge1}\frac{x^k}{k}\,p_k(z)\,p_k(z^{-1})\Big)\;:\!\eta(z_1)\cdots\eta(z_K)\!:\,,
\ee
where $p_k(z)=\sum_az_a^k$. The first two factors are the Haar measure of $U(K)$ and the weight of an adjoint field with letter
$x^k=t^{-k}$: the positions of the vertex operators are the eigenvalues of the holonomy on the giants. The condition $|x|<1$ is the
origin of the continuation in $t$. At a given order in the $\gamma_k$ and in the sources the coefficient of $T^K$ in
(\ref{eq:tracerep}) is a rational function of $t$, and (\ref{eq:HK}) computes it for $|t|>1$.

\paragraph{Including the lines as sources.} Take $F=\mc O_{\bm a,0}$ and $G=\mc O_{\bm b,0}$, so that $F(U)\,G(U^{-1})$ is the insertion
(\ref{eq:sources}). In (\ref{eq:tracerep}), with (\ref{eq:HK}) for the term of order $T^K$, all the operators are exponentials
linear in the $p_k$ or in the $\partial_{p_k}$, and the trace factorises over the modes. For the mode $k$ it is the trace
(\ref{eq:onemode}) with
\be
\beta=\frac{k\,b_k}{1-t^k},\qquad A=\frac{1-t^{-k}}{k}\,p_k(z),\qquad B=-p_k(z^{-1}),\qquad\alpha=a_k,
\ee
which come from $G^\perp$, from the two exponentials of the normal-ordered product, and from $F$, in this order. To prove
(\ref{eq:onemode}), move the annihilation operators to the right,
$e^{\beta c}e^{Ac^\dagger}e^{Bc}e^{\alpha c^\dagger}=e^{\beta A+\alpha\beta+\alpha B}\,e^{(A+\alpha)c^\dagger}e^{(B+\beta)c}$, and use the trace formula \cite[(2.55)]{Huang:2026GGE}:
\[
\tr\big(\gamma^{c^\dagger c}e^{(A+\alpha)c^\dagger}e^{(B+\beta)c}\big)=\sum_m\gamma^m\sum_j\binom mj\frac{\big((A+\alpha)(B+\beta)\big)^j}{j!}
=\frac{1}{1-\gamma}\,e^{(A+\alpha)(B+\beta)\gamma/(1-\gamma)} .
\]
Divided by $\tr\,\gamma^{c^\dagger c}=1/(1-\gamma)$ and multiplied by the factor $e^{\beta A+\alpha\beta+\alpha B}$ of the reordering, this is (\ref{eq:onemode}), since $\beta A+\alpha\beta+\alpha B+(A+\alpha)(B+\beta)\gamma/(1-\gamma)$ is its exponent.
With the values of $\alpha$, $\beta$, $A$, $B$ given above, this exponent reads
\be
-\frac{(1-x^k)\,\gamma_k}{k\,(1-\gamma_k)}\,p_k(z)\,p_k(z^{-1})\;+\;k\,a_kb_k\,f_k\;-\;g_k\big(t^{-k}\,b_k\,p_k(z)+a_k\,p_k(z^{-1})\big).
\ee
The first term adds to the adjoint letter of (\ref{eq:HK}), $x^k-(1-x^k)\gamma_k/(1-\gamma_k)=\hat\varphi_k$: the integral over the
positions is $Z_K[\hat\varphi;\,\cdot\,]$. The second term does not depend on the positions and gives the free-string factor. The
third is the insertion in $Z_K$. The measure depends only on the ratios $z_a/z_b$, so only terms of zero total charge contribute
and the rescaling $z_a\to t^{1/2}z_a$ is allowed. This rescaling puts the third term in the symmetric form of (\ref{eq:general}), with $z_a$
the eigenvalues of $V$. This completes the proof of Theorem~\ref{thm:general}.

%%%%%%%%%%%%%%%%%%%%%%%%%%%%%%%%%%%%%%%%%%%%%%%%%%%%%%%%%
\section{Proof of the two-species expansion}
\label{app:double}
This appendix contains the proof of Theorem~\ref{thm:double}, whose physical content is described in section~\ref{sec:doublederiv}. 
The proof uses four properties of sums over a lattice with a Fermi sea (locality, gluing, boundary terms and continuation), which are proved in appendix~\ref{app:twoedge}.

\subsection{Reduction to three determinants}
\label{app:reduction}

\paragraph{Free fermions with lines.} At the Schur point the index is the partition function of a gas of free fermions
\cite{Bourdier:2015Schur,Hatsuda:2022N2starSchur,Huang:2026GGE}. By the elliptic Cauchy identity \cite{Frobenius:1882}, the integrand
of the index of $U(n)$, as a function of the eigenvalues $z_i$ of $U$, is proportional to the determinant $\det_{i,j}\mc K(z_i/z_j)$, with
\be
\mc K(z)=\sum_{j\in\mathbb Z}\xi_jz^j, \qquad \text{with}\qquad \xi_j=\frac{t^j}{1-wQ^j},
\ee
and $w$ a free parameter \cite[(3.12)--(3.15)]{Huang:2026GGE}, \cite[(3.25)--(3.28)]{Hatsuda:2022N2starSchur}. 
With the factor of proportionality,
\be
\label{eq:Infermi}
I_n(t,u)=\frac{\theta(w;Q)}{t^{n(n-1)/2}\,\theta(wt^n;Q)}\;\frac1{n!}\oint\prod_{i=1}^n\frac{dz_i}{2\pi iz_i}\,\det_{i,j}\mc K(z_i/z_j).
\ee
The integral is then a sum of the products $\xi_{j_1}\cdots\xi_{j_n}$ over the sets of $n$ distinct one-particle states
$j_1<\dots<j_n$. The lines correspond to the insertion of $\prod_ih(z_i)$, with $h(z)=e^{\omega(z)}$ and
$\omega(z)=\sum_k(a_kz^k+b_kz^{-k})$. In the basis of these states,
$e_j\leftrightarrow z^j$, this is the operator $h(\sS)=\exp\sum_k\big(a_k\sS^k+b_k\sS^{-k}\big)$, where $\sS$ is the shift on the lattice of the states,
$\sS e_j=e_{j+1}$. Multiplying the integral of (\ref{eq:Infermi}), with the insertion, by $\zeta^n$, where $\zeta$ is a second auxiliary parameter, and summing over $n$, one obtains a generating function of the indices with lines. It is the grand partition function of the gas of fermions, in which $\zeta$ is their fugacity, in the form of \cite[(4.1)--(4.5)]{Hatsuda:2023N2star},\footnote{The
steps are the Cauchy--Binet expansion of the determinant, Andr\'eief's identity \cite{Andreief:1886,Forrester:2018Andreief} for the integral
over the $z_i$, and the expansion of a determinant in its principal minors. The first two steps are used in \cite[appendix~A]{Imamura:2026TubularD3} to evaluate the index on the giants with an insertion of this form.}
\be
\label{eq:fermilines}
\mathcal Z[h]\equiv\sum_{n\ge0}\zeta^n\,t^{n(n-1)/2}\,\theta(wt^n;Q)\,I_n[h](t,u)=\theta(w;Q)\,\det\big(\mathbb I+\zeta\,\Xi\,h(\sS)\big),
\ee
with $\Xi=\mathrm{diag}(\xi_j)$. It depends on the two auxiliary parameters $\zeta$ and $w$. 

Without lines, $h(\sS)=\mathbb I$ and (\ref{eq:fermilines}) is just $\theta(w;Q)\prod_j(1+\zeta\xi_j)$: each state $j$ is empty, with weight $1$, or filled, with weight $\zeta\xi_j$, independently of the others. Let $\hat\pi=\zeta\Xi(\mathbb I+\zeta\Xi)^{-1}$; its entries $\hat\pi(j)=\zeta\xi_j/(1+\zeta\xi_j)$ are the mean occupation numbers of the states, a Fermi--Dirac distribution with Boltzmann factor $\zeta\xi_j$. 
Using $\mathbb I+\zeta\Xi h(\sS)=(\mathbb I+\zeta\Xi)\big(\mathbb I+\hat\pi\,(h(\sS)-\mathbb I)\big)$, we have
\be
\label{eq:ratio}
\mathcal Z[h]/\mathcal Z[1]=\det\mathsf M, \qquad \text{with}\qquad \mathsf M\equiv \mathbb I+\hat\pi\,(h(\sS)-\mathbb I).
\ee
 For $|t|,|u|<1$ the occupations $\hat\pi(j)$ decay at both ends of the lattice, and the determinant converges.

\paragraph{Three grand partition functions.} We use the variables of \cite{Huang:2026GGE}, $A=\zeta$ and $B=-w/\zeta$. In terms of 
\be
\label{eq:nj}
X_j=A\,t^j,\qquad Y_j=AB\,Q^j,\qquad n_j=1+X_j+Y_j ,
\ee
one has $\zeta\,\xi_j=X_j/(1+Y_j)$, hence $1+\zeta\,\xi_j=n_j/(1+Y_j)$, and the occupations can be written
 $\hat\pi(j)=\zeta\xi_j/(1+\zeta\xi_j)=X_j/n_j$. The operator $\mathsf M$ of (\ref{eq:ratio}) is thus
\be
\mathsf M=\mathsf N^{-1}\,\big(\mathbb I+X\,h(\sS)+Y\big),
\ee
where $X=\mathrm{diag}(X_j)$, $Y=\mathrm{diag}(Y_j)$ and $\mathsf N=\mathrm{diag}(n_j)$.

As in \cite{Huang:2026GGE}, we collect the indices on the giants of each species into a grand partition function of the same kind as
$\mathcal Z[h]$, and compare $\mathcal Z[h]$ with the product of the two. All three are Laurent series in the auxiliary parameters, whose
coefficients are the indices up to known factors, and the expansion in giants is obtained by comparing one specific coefficient. 

 The two grand partition functions are \cite[(3.27)]{Huang:2026GGE}
\be
\label{eq:Fprimes}
\begin{aligned}
\mathcal Z'[h]&=\sum_{K\ge0}A^{-K}\,t^{-K(K-1)/2}\,\theta(-B\,t^{-K};u)\,I_K[h](t^{-1},Q),\\
\mathcal Z''[h]&=\sum_{L\ge0}B^{L}\,u^{-L(L-1)/2}\,\theta(-A^{-1}u^{-L};t)\,I_L[h](u^{-1},Q).
\end{aligned}
\ee
 Each of them is (\ref{eq:fermilines}) for the index on one species of giants. $\mathcal Z'$ has fugacities $(t^{-1},Q)$ in place of $(t,u)$ and auxiliary parameters, the analogues of $\zeta$ and $w$, equal to $A^{-1}$ and $-B$. $\mathcal Z''$ has similarly $(u^{-1},Q)$ and $B$, $-A^{-1}$. Expressing all the auxiliary parameters through the same $A$ and $B$ puts the three gases on the same lattice. Without lines, $\mathcal Z[1]=A\,\mathcal Z'[1]\,\mathcal Z''[1]$ \cite[(3.17)]{Huang:2026GGE}, as an identity between the expansions in $\eps$ of the coefficients of all powers of $A$ and $B$.

The one-particle weights of $\mathcal Z'$ and $\mathcal Z''$ are $\xi'_j=t^{-j}/(1+B\,u^j)$ and $\xi''_j=u^{-j}/(1+A^{-1}t^{j})$.
In terms of
\[
\bar X_j=X_j^{-1}=A^{-1}t^{-j},\qquad\bar Y_j=Y_j/X_j=B\,u^j ,
\]
one has $n_j/X_j=1+\bar X_j+\bar Y_j$ and $1+A^{-1}\xi'_j=(n_j/X_j)/(1+\bar Y_j)$, so the occupation of the first species is $\hat\pi_t(j)=A^{-1}\xi'_j/(1+A^{-1}\xi'_j)=1/n_j$. The second species is the mirror image of the first. Under
\be
\label{eq:mirror}
j\to-j,\qquad t\leftrightarrow u,\qquad A^{-1}\leftrightarrow B,\qquad a_k\leftrightarrow b_k ,
\ee
the variables $\bar X_j$ and $\bar Y_j$ are exchanged, hence also $A^{-1}\xi'_j$ and $B\,\xi''_{-j}$, while
$n_j/X_j$ is unchanged; the reflection $j\to-j$ only relabels the states. The occupation of the second species, that of the state $-j$ of its gas, is therefore the image
of $\hat\pi_t$, $\hat\pi_u(j)=Y_j/n_j$, and $\hat\pi$ is mapped to itself. Where the indices on the giants are given by their integrals, i.e.\ for $1<|t|<|u|^{-1}$ and $1<|u|<|t|^{-1}$ respectively, the lines enter their grand partition functions in the same way as in (\ref{eq:ratio}), and the determinants converge because the occupations $\hat\pi_t$, $\hat\pi_u$ decay at both ends of the lattice:
\[
\mathcal Z'[h_t]/\mathcal Z'[1]=\det\mathsf M',\qquad\mathcal Z''[h_u]/\mathcal Z''[1]=\det\mathsf M'',\qquad\text{with}
\]
\be
\label{eq:threedets}
\begin{aligned}
\mathsf M'&=\mathbb I+\hat\pi_t\big(h_t(\sS)-\mathbb I\big)=\mathsf N^{-1}\big(h_t(\sS)+X+Y\big),\\
\mathsf M''&=\mathbb I+\hat\pi_u\big(h_u(\sS)-\mathbb I\big)=\mathsf N^{-1}\big(\mathbb I+X+Y\,h_u(\sS)\big),
\end{aligned}
\ee
where the lines are written as functions of one eigenvalue, with $g^{(t)}_k$ and $g^{(u)}_k$ of (\ref{eq:gtu}),
\be
\label{eq:htu}
h_t(z)=\exp\Big(-\sum_kg^{(t)}_k\big(a_kz^k+t^{-k}b_kz^{-k}\big)\Big),\qquad h_u(z)=\exp\Big(-\sum_kg^{(u)}_k\big(u^{-k}a_kz^k+b_kz^{-k}\big)\Big).
\ee
These are $E^{(t)}(V)$ and $E^{(u)}(W)$ of (\ref{eq:Etu}) after the change of variables $V\to t^{-1/2}V^{-1}$ and $W\to u^{1/2}W^{-1}$
(with $z$ being an eigenvalue of the new $V$, respectively $W$).\footnote{This change does not alter the indices on the giants: their measure is
invariant under $V\to V^{-1}$, and a rescaling of $V$ multiplies only insertions of non-zero total charge, which do not contribute.  }  The symmetry (\ref{eq:mirror}) also takes $\sS\to\sS^{-1}$ and exchanges $h_t(\sS)$ and $h_u(\sS)$, leaving $h(\sS)$ unchanged: $\mathsf M$ is mapped to itself, and $\mathsf M'$ and $\mathsf M''$ are exchanged. 

We need these ratios for $|t|,|u|<1$. There the index $I_K(t^{-1},Q)$ on the giants of the first species is defined by analytic
continuation in $t$ (Theorem~\ref{thm:double}), and the determinant of the infinite matrix $\mathsf M'$ does not converge. The ratio $\mathcal Z'[h_t]/\mathcal Z'[1]$ is still well defined, by (\ref{eq:Fprimes}) with the continued indices, and we take it as the definition of the continued determinant. The same holds for the second species, continued from $|u|>1$:
\[
{\det}_{\rm c}\mathsf M'\equiv\frac{\mathcal Z'[h_t]}{\mathcal Z'[1]},\qquad{\det}_{\rm c}\mathsf M''\equiv\frac{\mathcal Z''[h_u]}{\mathcal Z''[1]}\qquad(|t|,|u|<1) .
\]
Section~\ref{app:apply} shows how they are computed on the lattice.

\paragraph{Recovering the index.} The coefficient of $A^NB^0$ of $\mathcal Z[h]$ is, up to a known factor, the index $I_N[h](t,u)$ that we want to expand. The extraction of this coefficient from $\mathcal Z[h]$ and from $A\,\mathcal Z'[h_t]\,\mathcal Z''[h_u]$, with the Jacobi triple
product as in \cite[section~3.4]{Huang:2026GGE}, produces the prefactor $I_\infty$ and the weights $t^{KN}u^{LN}Q^{KL}$ of
(\ref{eq:double}). The theta-function prefactors do not involve the lines, so the statement of the theorem (\ref{eq:double}) follows from
$\mathcal Z[h]=e^{\sum_kk\,a_kb_kf_k}A\,\mathcal Z'[h_t]\,\mathcal Z''[h_u]$. By (\ref{eq:ratio}), (\ref{eq:threedets}) and the factorisation without lines, this is the relation that we need to prove:
\be
\label{eq:toprove}
\log\det\mathsf M-\log{\det}_{\rm c}\mathsf M'-\log{\det}_{\rm c}\mathsf M''=\sum_kk\,a_kb_k\,f_k .
\ee
Theorem~\ref{thm:double} compares the coefficients of series in $\eps$, with $t=\eps t_0$ and $u=\eps u_0$, and we prove
(\ref{eq:toprove}) in this sense.

\subsection{The three determinants as sums over the lattice}
\label{app:apply}
We scale the lines by $s$, $\omega\to s\,\omega$, and call $\rho_j=(\mathsf M^{-1}\partial_s\mathsf M)_{jj}$, $\rho'_j$ and $\rho''_j$
the densities of $\mathsf M$, $\mathsf M'$ and $\mathsf M''$. For the index, $\partial_s\log\det\mathsf M$ is the sum of $\rho_j$ over all the
sites $j$ of the lattice of the one-particle states, on which the fermions of the index form the Fermi sea of
section~\ref{sec:doublederiv}, with two edges. As in Theorem~\ref{thm:double}, we expand in $\eps$, with $t=\eps t_0$ and $u=\eps u_0$. In appendix~\ref{app:twoedge} the fugacities $A$ and $B$ are also rescaled by powers of $\eps$, so that at each order the
sea is wide enough to separate its two edges. Each $\rho_j$ is then expanded in $\eps$. The sum of these expansions is $\Lambda(\rho)$
of (\ref{eq:Lambdas}), and by property~(iv) of section~\ref{app:props} it is the expansion of $\partial_s\log\det\mathsf M$. For the giants, the same property with $x=t$ and $y=u$ gives
\be
\label{eq:threetracesC}
\partial_s\log{\det}_{\rm c}\mathsf M'=\Lambda_{\rm L}(\rho'),\qquad\partial_s\log{\det}_{\rm c}\mathsf M''=\Lambda_{\rm R}(\rho'') ,
\ee
where $\Lambda_{\rm L}$ and $\Lambda_{\rm R}$ are the sums over the lattices with the left or the right edge only, on which the sea is
continued past the missing edge (\ref{eq:Lambdas}). These are identities between expansions in $\eps$:\footnote{These are Laurent series in $\eps^{1/2}$, whose coefficients are
polynomials in the rescaled fugacities and in the sources (section~\ref{app:radial}).} the index sees the lattice with two edges, and each species of giants a lattice with one edge.

\paragraph{The continued determinants.} In section~\ref{app:reduction}, ${\det}_{\rm c}\mathsf M'$ was defined as the ratio
$\mathcal Z'[h_t]/\mathcal Z'[1]$ with the continued indices, and in property~(iv) of section~\ref{app:props} as the continuation of the determinant of the
gas $0$ there, which is that of the first species, order by order in $A^{-1}$. The two definitions agree. For $1<|t|<|u|^{-1}$ both are the convergent determinant $\det\mathsf M'$. By property~(iv), the coefficients of the powers of $A^{-1}$ of its logarithm continue to meromorphic functions of $t$. Without lines, by (\ref{eq:Fprimes}) the coefficient of $A^{-K}$ of $\mathcal Z'[1]$ is $t^{-K(K-1)/2}\,\theta(-B\,t^{-K};u)$, which is analytic for $t\ne0$, times the index $I_K(t^{-1},Q)$, which is meromorphic in $t$ \cite{Lee:2022vig,Imamura:2022AnalyticGG} (section~\ref{sec:background}). Hence the coefficient of $A^{-K}$ of $\mathcal Z'[h_t]=\mathcal Z'[1]\,\det\mathsf M'$ is meromorphic in $t$, and so is $I_K[h_t](t^{-1},Q)$. This gives the meromorphic continuation of the indices with lines stated in Theorem~\ref{thm:double}, and the ratio $\mathcal Z'[h_t]/\mathcal Z'[1]$ built with them is the continued determinant. The two are also expanded in the same way. In property~(iv) the continued sum is expanded in powers of $B$ in the range $|u|^{\nu_B+1/2}<|B|<|u|^{\nu_B-1/2}$, which is fixed by the rescaling $B=\eps^{\nu_B}\tilde B$ of (\ref{eq:rescale}). The ratio $\mathcal Z'[h_t]/\mathcal Z'[1]$ is expanded in the same range: the series of $\theta(-B;u)$ in powers of $B$ has a single term of lowest order in $\eps$, so its inverse is its Laurent expansion there. The same holds for the second species.

The example at the end of property~(iv) of section~\ref{app:props} (again with $x=t$ and $y=u$) is the case of one giant, the coefficient of $A^{-1}$ of
$\log\mathcal Z'[1]$: the poles of the index of one giant at $t=u^l$ are those of the geometric series of the continued sea.

\subsection{The anomaly associated with each edge}
\label{app:argument}

\paragraph{The lowest order.} Before the general argument we show how (\ref{eq:toprove}) comes about for the terms $a_kb_k$, with one value of $k\ge1$, where everything is explicit. At this order $h^s=e^{s\omega(\sS)}$ with $\omega(\sS)=a_k\sS^k+b_k\sS^{-k}$. Since $\mathsf M=\mathbb I+\hat\pi\,(h^s-\mathbb I)$ and $\partial_sh^s=\omega\,h^s$,
\[
\mathsf M^{-1}\partial_s\mathsf M=\hat\pi\,\omega\,h^s-\hat\pi\,(h^s-\mathbb I)\,\hat\pi\,\omega\,h^s+\dots,
\]
where the dots are of higher order in the sources. At order $a_kb_k$ the first term contributes to the diagonal $s\,\hat\pi(j)\,(\omega^2)_{jj}=2s\,a_kb_k\,\hat\pi(j)$, a hop by $k$ sites and back, and the second $-s\,\hat\pi(j)\sum_l\omega_{jl}\,\hat\pi(l)\,\omega_{lj}=-s\,a_kb_k\,\hat\pi(j)\big[\hat\pi(j-k)+\hat\pi(j+k)\big]$, a hop to $j\pm k$ and back, weighted by the occupation there. Hence
\be
\label{eq:lowest}
\rho_j=2s\,a_kb_k\,\hat\pi(j)\Big[1-\frac{\hat\pi(j-k)+\hat\pi(j+k)}{2}\Big].
\ee
The densities $\rho'_j$ and $\rho''_j$ are the same expression with $\hat\pi_t$ and $\hat\pi_u$ in place of $\hat\pi$, and with $a_kb_k$ replaced by the product of the coefficients of $z^k$ and $z^{-k}$ in $\log h_t$ and $\log h_u$ of (\ref{eq:htu}), i.e.\ by $a_kb_k\,(g^{(t)}_k)^2/t^k$ and $a_kb_k\,(g^{(u)}_k)^2/u^k$. The three densities vanish where the occupations are all $0$ or all $1$, i.e.\ in the three regimes: the sea (III), and the regions to its right (I) and to its left (II). Only the edges contribute. Consider the right edge. With
$\hat\pi=X/n$ and $\hat\pi_u=Y/n$ one checks directly that
\be
\label{eq:lowestR}
\rho_j-\rho''_j=2s\,a_kb_k\Big[\frac{\hat\pi(j)-\hat\pi(j+k)}{1-t^k}-\frac12\Big(\hat\pi(j-k)\hat\pi(j)-\hat\pi(j)\hat\pi(j+k)\Big)+\dots\Big],
\ee
where the dots in the bracket are two differences of the same form built with $\hat\pi_u$.\footnote{Explicitly,
$-\frac{1-Q^k}{u^k(1-t^k)^2}\big(\hat\pi_u(j)-\hat\pi_u(j+k)\big)+\frac{(g^{(u)}_k)^2}{2u^k}\big(\hat\pi_u(j-k)\hat\pi_u(j)-\hat\pi_u(j)\hat\pi_u(j+k)\big)$.}
Each term in the bracket is the difference of a local quantity between two sites $k$ apart, i.e.\ minus a sum of $k$ differences of neighbouring sites. By the boundary-term property~(iii), (\ref{eq:rule2}), its sum over the lattice with the right edge only is $k$ times the difference between the value of that quantity in the sea and its value to the right of the edge. Since $\hat\pi$ is $1$ in the sea and $0$ to
its right, while $\hat\pi_u$ vanishes in both,
\be
\la{eq:c29}
\Lambda_{\rm R}(\rho)-\Lambda_{\rm R}(\rho'')=2s\,a_kb_k\Big(\frac{k}{1-t^k}-\frac k2\Big)=s\,k\,a_kb_k\,\frac{1+t^k}{1-t^k} .
\ee
The left edge is the image of the right one under the symmetry (\ref{eq:mirror}), which exchanges $\rho'$ and $\rho''$,
$\Lambda_{\rm L}$ and $\Lambda_{\rm R}$: $\Lambda_{\rm L}(\rho)-\Lambda_{\rm L}(\rho')=s\,k\,a_kb_k\,(1+u^k)/(1-u^k)$. Finally
$\Lambda(\rho)=\Lambda_{\rm L}(\rho)+\Lambda_{\rm R}(\rho)$ by the gluing property~(ii), (\ref{eq:glue}), and the sum of the two edges is
\be
\la{eq:comb}
\Lambda(\rho)-\Lambda_{\rm L}(\rho')-\Lambda_{\rm R}(\rho'')=s\,k\,a_kb_k\Big(\frac{1+t^k}{1-t^k}+\frac{1+u^k}{1-u^k}\Big)=2s\,k\,a_kb_k\,f_k .
\ee
By section~\ref{app:apply} this is the derivative in $s$ of (\ref{eq:toprove}) at this order, whose right-hand side is $s^2k\,a_kb_kf_k$ when the lines are scaled by $s$. In the general argument the explicit identity (\ref{eq:lowestR}) is replaced by a change of basis.

\paragraph{The fermion change of basis.} We look for a function $\psi(\sS)$ of the shift that removes the lines from the fermions of the
index, i.e.\ from the term $X$ of $\mathsf N\,\mathsf M=\mathbb I+X\,h(\sS)^s+Y$, where the lines are scaled by $s$ as in the densities. It will move them onto the giants of the second
species; the case of the first species, described in section~\ref{sec:doublederiv}, is the mirror image.
Since $X_{j+1}=t\,X_j$ and $Y_{j+1}=Q\,Y_j$, one has $\sS X=X\,\sS/t$ and $\sS Y=Y\,\sS/Q$: a function of the shift moves through the
diagonal matrices with its argument rescaled, and
\[
\psi\,X\,h^s\,\psi^{-1}=X\,\psi(\sS/t)\,h(\sS)^s\,\psi(\sS)^{-1},\qquad\psi\,Y\,\psi^{-1}=Y\,\psi(\sS/Q)\,\psi(\sS)^{-1} .
\]
The first is $X$ if $\psi(z/t)\,\psi(z)^{-1}=h(z)^{-s}$. This is solved by
\be
\label{eq:chitilde}
\psi=e^{s\chi},\qquad\chi(z)=\sum_k\frac{-a_kt^kz^k+b_kz^{-k}}{1-t^k},
\ee
as one checks mode by mode, and for this $\chi$, using $Q^k/t^k=u^k$, the second conjugation is also fixed:
\be
\label{eq:chi}
e^{\chi(z/t)-\chi(z)}=h(z)^{-1},\qquad e^{\chi(z/Q)-\chi(z)}=h_u(z),
\ee
with $h_u$ of (\ref{eq:htu}): the string-end weight $g^{(u)}_k$, the sign of each end and the factor $u^{-k}$ of a pair of ends
come out of the computation. Therefore
\be
\label{eq:conj}
\psi(\sS)\big(\mathbb I+X\,h(\sS)^{s}+Y\big)\psi(\sS)^{-1}=\mathbb I+X+Y\,h_u(\sS)^{s} .
\ee
By (\ref{eq:threedets}) the right-hand side is $\mathsf N\,\mathsf M''$: the change of basis moves the lines from the fermions of
the index, the term $X$ of $n_j$, to those of the giants of the second species, the term $Y$. For finite matrices $\det\mathsf M$ and
$\det\mathsf M''$ would then be equal. On the lattice they differ by a boundary term, which we now compute.

\paragraph{The boundary terms at the two edges.} We now compare the sums of the densities $\rho''$ and $\rho$ over the lattice with the
right edge only. These sums are well defined, by the locality property~(i) of section~\ref{app:props}. By (\ref{eq:conj}), $\mathsf M''=\mathsf N^{-1}\psi\,\mathsf N\,\mathsf M\,\psi^{-1}$. Differentiating in $s$, with
$\partial_s\psi=\chi\,\psi$, the derivatives of $\psi$, of $\mathsf M$ and of $\psi^{-1}$ give the three terms of
\be
\label{eq:rhodiff}
\mathsf M''^{-1}\partial_s\mathsf M''=\psi\,\mathsf Z\,\psi^{-1},\qquad
\mathsf Z=\mathsf M^{-1}\hat\chi\,\mathsf M+\mathsf M^{-1}\partial_s\mathsf M-\chi,\qquad\hat\chi=\mathsf N^{-1}\chi\,\mathsf N .
\ee
Moving $\mathsf M^{-1}$ to the right of $\hat\chi\,\mathsf M$ in the first term,
\[
\mathsf Z=\mathsf M^{-1}\partial_s\mathsf M+(\hat\chi-\chi)+[\mathsf M^{-1},\hat\chi\,\mathsf M] .
\]
The diagonal of the first term is $\rho_j$. The second term has zero diagonal, since the conjugation by the diagonal matrix $\mathsf N$
does not change the diagonal of $\chi$. Hence $\mathsf Z_{jj}=\rho_j+[\mathsf M^{-1},\hat\chi\,\mathsf M]_{jj}$.

The symbol of an operator in a regime (section~\ref{app:radial}) is the function of $z$ obtained by setting the occupations to their values $0$ or $1$ in that regime and replacing $\sS$ with $z$. The symbols of $\mathsf Z$ vanish at the two ends of this lattice. The symbol of the commutator vanishes in every regime, since the
symbol of a product is the product of the symbols. In (I) the symbols of $\mathsf M$ and of $\mathsf N$ are $1$, and the first two terms vanish. In the
sea the symbol of $\mathsf M$ is $h^s$. That of $\hat\chi$ is $\chi(z/t)$: indeed $n_j=X_j(1+\bar X_j+\bar Y_j)$, where the second factor tends to $1$ in the sea, and $X^{-1}\sS X=\sS/t$. The first term then gives $\omega(z)$ and the second $\chi(z/t)-\chi(z)=-\omega(z)$, by (\ref{eq:chi}), since $h=e^{\omega}$, so they cancel. A conjugation by a function of the shift does not change the sum of such an operator, (\ref{eq:conjinv}), so the conjugation by
$\psi$ drops out, $\Lambda_{\rm R}(\rho'')=\Lambda_{\rm R}(\mathsf Z)$. Since the trace of a commutator over this lattice is a boundary
term, (\ref{eq:telescope}),
\be
\Lambda_{\rm R}(\rho'')-\Lambda_{\rm R}(\rho)=\Lambda_{\rm R}\big([\mathsf M^{-1},\hat\chi\,\mathsf M]\big)=\mathcal W_{\mathrm I}-\mathcal W_{\mathrm{III}} ,
\ee
with $\mathcal W_\varrho=\CT_z\big[\mathsf P(\varrho)\,z\partial_z\mathsf R(\varrho)\big]$, where $\CT_z$ is the constant
term in $z$ and $\mathsf P(\varrho)$, $\mathsf R(\varrho)$ are the symbols of $\mathsf P=\mathsf M^{-1}$ and $\mathsf R=\hat\chi\,\mathsf M$ in
the regime $\varrho$. In (I) these are $1$ and $\chi(z)$, and
$\mathcal W_{\mathrm I}=\CT_z[z\partial_z\chi]=0$. In the sea they are $h^{-s}$ and $\chi(z/t)\,h^s$, and
\[
\mathcal W_{\mathrm{III}}=\CT_z\big[z\partial_z\chi(z/t)\big]+s\,\CT_z\big[\chi(z/t)\,z\partial_z\omega\big]=s\sum_kk\,a_kb_k\,\frac{1+t^k}{1-t^k} .
\]
The first term vanishes, and the second is the constant term of the product of
$\chi(z/t)=\sum_k(-a_kz^k+b_kt^kz^{-k})/(1-t^k)$ and $z\partial_z\omega=\sum_kk(a_kz^k-b_kz^{-k})$. Therefore
\be
\label{eq:rightedge}
\Lambda_{\rm R}(\rho)-\Lambda_{\rm R}(\rho'')=s\sum_kk\,a_kb_k\,\frac{1+t^k}{1-t^k} .
\ee
At order $a_kb_k$ this is (\ref{eq:c29}). Integrated over $s$ from $0$ to $1$, which gives the factor $\tfrac12$, this boundary term is the anomaly of the right edge of section~\ref{sec:doublederiv}.

For the left edge, the symmetry (\ref{eq:mirror}) exchanges $\mathsf M'$ and $\mathsf M''$, hence $\rho'_j$ and $\rho''_{-j}$, while $\rho_j\to\rho_{-j}$. It exchanges the
regimes (I) and (II), and therefore $\Lambda_{\rm L}$ and $\Lambda_{\rm R}$. Applied to (\ref{eq:rightedge}) it gives
\be
\label{eq:leftedge}
\Lambda_{\rm L}(\rho)-\Lambda_{\rm L}(\rho')=s\sum_kk\,a_kb_k\,\frac{1+u^k}{1-u^k} .
\ee

\subsection{Completion of the proof}
\label{app:assembly}

The two edges are now glued. By the locality property~(i) of section~\ref{app:props}, the density of the index vanishes in the three regimes, so that by the gluing
property~(ii), (\ref{eq:glue}),
$\Lambda(\rho)=\Lambda_{\rm L}(\rho)+\Lambda_{\rm R}(\rho)$. Adding (\ref{eq:rightedge}) and (\ref{eq:leftedge}),
with $(1+t^k)/(1-t^k)+(1+u^k)/(1-u^k)=2f_k$,
\be
\Lambda(\rho)-\Lambda_{\rm L}(\rho')-\Lambda_{\rm R}(\rho'')=2s\sum_kk\,a_kb_k\,f_k .
\ee
 The exponent of the free-string factor is thus the sum of the anomalies of the two edges.

By section~\ref{app:apply} the left-hand side is the derivative in $s$ of the left-hand side of (\ref{eq:toprove}). At $s=0$ there are
no lines and the three determinants are equal to one, so integrating over $s$ from $0$ to $1$ gives (\ref{eq:toprove}). This is an identity between the expansions in $\eps$ of the coefficients of all powers of $A$ and $B$
(section~\ref{app:radial}), which is the sense of \cite[(3.17)]{Huang:2026GGE}. As shown in section~\ref{app:reduction}, this is
\be
\mathcal Z[h]=e^{\sum_kk\,a_kb_kf_k}\,A\,\mathcal Z'[h_t]\,\mathcal Z''[h_u] ,
\ee
and its coefficient of $A^NB^0$, taken as in section~\ref{app:reduction}, is (\ref{eq:double}). The sum over $(K,L)$ is a coefficient
of a product of Laurent series in $\eps^{1/2}$, so only finitely many $(K,L)$ contribute at each order in $\eps$.

%%%%%%%%%%
\section{A Fermi sea with two edges at different temperatures}
\label{app:twoedge}
In this appendix we consider free fermions on a one-dimensional lattice whose Fermi sea has two edges at different temperatures,
and a one-body insertion that moves each fermion by finitely many sites. The insertion multiplies the grand partition function of the gas by
the determinant of an operator on the lattice, and the derivative of its logarithm with respect to the strength of the insertion is a sum
over the lattice of a local density. We set up these sums and prove four of their properties, which are
the physical inputs of the argument of section~\ref{sec:doublederiv}:
\begin{itemize}
\item[(i)] \emph{Locality}: the insertion is felt only at the edges.
\item[(ii)] \emph{Gluing}: the two edges do not interact.
\item[(iii)] \emph{Boundary terms}: the sum over the lattice of a total difference, i.e.\ of the change of a local quantity from one site to the next, is a boundary term at an edge.\footnote{This is the lattice analogue of the fact that the integral of a total derivative depends only on the values of the function at the two ends of the interval. Here the sum of the changes of a local quantity from one site to the next, over a stretch of the lattice, telescopes to the difference between its values at the two ends of the stretch. On a lattice with one edge, one end is deep in the sea and the other is far outside it, and the difference between the two values is what we call a boundary term at the edge.} This holds in particular for the trace of a commutator.
\item[(iv)] \emph{Continuation}: the continued determinant of a gas of holes is a sum over a lattice with a single edge, on which the sea extends past the missing edge.
\end{itemize}
\noindent The appendix is self-contained and has its own notation: it does not refer to indices, giants
or Wilson lines, and appendix~\ref{app:double} applies it with $x=t$ and $y=u$.

\subsection{Setting}
\label{app:setting}

\paragraph{Free fermion gas.} We consider a gas of free fermions whose one-particle states are labelled by an integer $j$. These states form a one-dimensional lattice, with a basis vector $e_j$ for each site $j\in\mathbb Z$, and $\sS$ is the shift, $\sS e_j=e_{j+1}$. The gas is specified by a weight $w_j$ for each state $j$. With $n$ fermions its partition function $Z_n$ is the sum, over the sets of $n$ distinct states, of the product of their weights. The grand partition function with fugacity $\zeta$ is
\be
\label{eq:grandpf}
\sum_{n\ge0}\zeta^n Z_n=\prod_{j}(1+\zeta\,w_j):
\ee
each state is empty, with weight $1$, or filled, with weight $\zeta w_j$, independently of the others, and its mean occupation, or occupation for short, is $\pi(j)=\zeta w_j/(1+\zeta w_j)$. Equivalently, $Z_n$ is the trace, over the states of $n$ fermions, of the operator that acts on each fermion as $W=\mathrm{diag}(w_j)$. A one-body insertion is a function $h(\sS)$ of the shift that acts on each fermion: the partition function with the insertion, $Z_n[h]$, is the same trace with $W\,h(\sS)$ in place of $W$, which is the sum of the principal minors of order $n$ of $W\,h(\sS)$. The grand partition function with the insertion is then a determinant, $\sum_{n\ge0}\zeta^nZ_n[h]=\det\big(\mathbb I+\zeta\,W\,h(\sS)\big)$, and for $h=1$ it is the product (\ref{eq:grandpf}). Its ratio to the value without insertion is $\det\big(\mathbb I+\pi\,(h(\sS)-\mathbb I)\big)$, where $\pi=\mathrm{diag}(\pi(j))$ is the diagonal matrix of the occupations, since $\mathbb I+\zeta W h=(\mathbb I+\zeta W)\big(\mathbb I+\pi\,(h-\mathbb I)\big)$. Below, the fugacity is included in the weights.

\paragraph{Three gases on a lattice.} We consider three such gases on the same lattice, which we call the gases $1$, $0$ and $2$. Their weights depend on two parameters $x$, $y$, with $q=xy$, and on two fugacities $A$, $B$: $A$ is the fugacity of the gas $1$, and $A^{-1}$ and $B$ are those of the gases $0$ and $2$. As we show below, $x$ and $y$ fix the temperatures of the two edges of the Fermi sea formed by the gas $1$, and $A$ and $B$ the positions of the edges. At each site let
\be
\label{eq:setting}
\begin{aligned}
&X_j=A\,x^j,\qquad Y_j=AB\,q^j,\qquad n_j=1+X_j+Y_j,\\
&\bar X_j=X_j^{-1}=A^{-1}x^{-j},\qquad\bar Y_j=Y_j/X_j=B\,y^j ,
\end{aligned}
\ee
and let $X=\mathrm{diag}(X_j)$, $Y=\mathrm{diag}(Y_j)$, $\mathsf N=\mathrm{diag}(n_j)$. The one-particle weights and the occupations of the three gases are\footnote{By the definition above, $\pi(j)=w_j/(1+w_j)$ with the weights of the table, which include the fugacities. The occupations are therefore the three terms of $n_j=1+X_j+Y_j$ divided by their sum, and they add up to one at every site.}

\be
\label{eq:gases}
\renewcommand{\arraystretch}{1.6}\setlength{\arraycolsep}{4pt}
\begin{array}{lcl}
\hline
\text{gas} & \text{weight} & \text{occupation}\\
\hline
\text{gas }1\ \text{(sea)} & \dfrac{A\,x^j}{1+AB\,q^j} & \pi_1(j)=\dfrac{X_j}{n_j}=\dfrac{1}{1+\bar X_j+\bar Y_j}=\dfrac{1}{1+A^{-1}x^{-j}+B\,y^j}\\[2mm]
\text{gas }0\ \text{(right holes)} & \dfrac{A^{-1}x^{-j}}{1+B\,y^j} & \pi_0(j)=\dfrac{1}{n_j}=\dfrac{\bar X_j}{1+\bar X_j+\bar Y_j}=\dfrac{A^{-1}x^{-j}}{1+A^{-1}x^{-j}+B\,y^j}\\[2mm]
\text{gas }2\ \text{(left holes)} & \dfrac{B\,y^j}{1+A^{-1}x^{-j}} & \pi_2(j)=\dfrac{Y_j}{n_j}=\dfrac{\bar Y_j}{1+\bar X_j+\bar Y_j}=\dfrac{B\,y^j}{1+A^{-1}x^{-j}+B\,y^j}\\[2mm]
\hline
\end{array}
\ee
For $0<|x|,|y|<1$ the sites filled by the gas $1$ form a Fermi sea: $\pi_1$ is close to one where $\bar X_j$ and
$\bar Y_j$ are both small. The sea has two edges: a right edge where $A\,x^j\sim1$ and a left edge where $B\,y^j\sim1$. For positive $x$, $y$, $A$, near the right
edge $\pi_1(j)\simeq1/(1+A^{-1}x^{-j})=1/\big(1+e^{(j-j_{\rm R})/T_{\rm R}}\big)$, with $j_{\rm R}$ of (\ref{eq:edges}): a Fermi--Dirac
distribution for levels at unit spacing with temperature $T_{\rm R}=1/\log(1/x)$. Near the left edge the same holds, for levels ordered in the opposite direction, with
$T_{\rm L}=1/\log(1/y)$. Thus $x=e^{-1/T_{\rm R}}$ and $y=e^{-1/T_{\rm L}}$ fix the temperatures of the two edges. The gas $0$ fills the sites to the right of the sea, and the gas $2$ those
to its left: the fermions of the gases $0$ and $2$ are the holes of the gas $1$, on the two sides of the sea (figure~\ref{fig:lambdas}, top).

\paragraph{Insertions and determinants.} The one-body insertions that we consider have the form $h(z)=e^{\omega(z)}$, where $\omega(z)=\sum_{k\ne0}\omega_kz^k$ has no constant term and its coefficients $\omega_k$ are linear in a set of independent variables, the sources, with coefficients that may be rational functions of $x$ and $y$. All the quantities below are power series in the sources. To each gas, with its own insertion $h_1$, $h_0$, $h_2$, we associate an operator,
\be
\label{eq:Mc}
\mathsf M_1=\mathbb I+\pi_1\big(h_1(\sS)-\mathbb I\big),\qquad\mathsf M_0=\mathbb I+\pi_0\big(h_0(\sS)-\mathbb I\big),\qquad
\mathsf M_2=\mathbb I+\pi_2\big(h_2(\sS)-\mathbb I\big).
\ee
The determinant of each of them, which we call the determinant of the gas, is the ratio of the grand partition functions of that gas with and without its insertion, as above. Since $\pi_1(j)=X_j/n_j$, $\mathsf N\mathsf M_1=\mathbb I+X\,h_1(\sS)+Y$. The determinant of the gas $1$ converges for
$|x|,|y|<1$, where $\pi_1$ decays at both ends of the lattice. That of the gas $0$ converges for $1<|x|<|y|^{-1}$, where $\pi_0$ decays at
both ends: there $X_j$ grows for $j\to+\infty$, and the sea has no right edge. That of the gas $2$ converges for
$1<|y|<|x|^{-1}$, where the sea has no left edge. At $|x|,|y|<1$ the determinants of the gases $0$ and $2$ are defined by continuation. At each order in the sources and in
$A^{-1}$, the logarithm of the determinant of the gas $0$ is a meromorphic function of $x$ (as shown in property~(iv) of
section~\ref{app:props}), and ${\det}_{\rm c}\mathsf M_0$ denotes its continuation in $x$ at fixed $y$ from $1<|x|<|y|^{-1}$. In the same
way ${\det}_{\rm c}\mathsf M_2$ is the continuation in $y$ at fixed $x$ from $1<|y|<|x|^{-1}$, at each order in the sources and in $B$.

\paragraph{Mirror symmetry.} The setting has a mirror symmetry,
\be
\label{eq:mirrorgen}
j\to-j,\qquad x\leftrightarrow y,\qquad A^{-1}\leftrightarrow B ,
\ee
which exchanges $\bar X_j$ and $\bar Y_j$, hence $\pi_0$ and $\pi_2$, leaves $\pi_1$ unchanged, and takes $\sS\to\sS^{-1}$. It
therefore exchanges the gases $0$ and $2$, an insertion $h(z)$ becoming $h(1/z)$, with $x$ and $y$ exchanged in its coefficients.

\subsection{The low-temperature expansion and the lattice sums}
\label{app:radial}

\begin{figure}[t]
\centering
\begin{tikzpicture}[font=\footnotesize,>={Stealth[length=2mm]}]
\def\xL{-3.0}\def\xR{3.0}\def\xJ{0.0}\def\h{0.9}
\def\lataxis{\draw[->] (-6.6,0)--(6.8,0) node[right] {$j$};
  \foreach \x in {-6.3,-5.9,...,6.4} \fill (\x,0) circle (0.8pt);}
% Lambda: the lattice of the gas 1, two edges
\begin{scope}
 \fill[NavyBlue!18] (\xL-0.5,0) .. controls (\xL,0) and (\xL,\h) .. (\xL+0.5,\h) -- (\xR-0.5,\h) .. controls (\xR,\h) and (\xR,0) .. (\xR+0.5,0) -- cycle;
 \draw[thick,NavyBlue] (-6.6,0)--(\xL-0.5,0) .. controls (\xL,0) and (\xL,\h) .. (\xL+0.5,\h) -- (\xR-0.5,\h) .. controls (\xR,\h) and (\xR,0) .. (\xR+0.5,0)--(6.6,0);
 \lataxis
 \node[left] at (-6.8,0.45) {$\Lambda$};
 \node at (0,0.5) {sea (gas $1$)};
 \node at (-5.2,0.45) {gas $2$};
 \node at (5.2,0.45) {gas $0$};
 \node[below] at (\xL,-0.05) {$j_{\rm L}$}; \node[below] at (\xR,-0.05) {$j_{\rm R}$};
 \fill[Mahogany] (\xL,0.45) circle (2.2pt); \fill[Mahogany] (\xR,0.45) circle (2.2pt);
\end{scope}
% Lambda_R: right edge only
\begin{scope}[yshift=-2.0cm]
 \fill[NavyBlue!18] (\xJ,0) -- (\xJ,\h) -- (\xR-0.5,\h) .. controls (\xR,\h) and (\xR,0) .. (\xR+0.5,0) -- cycle;
 \fill[NavyBlue!7] (-6.6,0) rectangle (\xJ,\h);
 \draw[thick,NavyBlue,dashed] (-6.6,\h)--(\xJ,\h);
 \draw[thick,NavyBlue] (\xJ,\h) -- (\xR-0.5,\h) .. controls (\xR,\h) and (\xR,0) .. (\xR+0.5,0)--(6.6,0);
 \lataxis
 \node[left] at (-6.8,0.45) {$\Lambda_{\rm R}$};
 \node at (-3.3,0.45) {sea continued: $d^{\rm sea}_j$, summed by (\ref{eq:geom})};
 \node at (1.4,0.45) {$d_j$};
 \fill[Mahogany] (\xR,0.45) circle (2.2pt);
 \node[below] at (\xR,-0.05) {$j_{\rm R}$};
\end{scope}
% Lambda_L: left edge only
\begin{scope}[yshift=-4.0cm]
 \fill[NavyBlue!18] (\xL-0.5,0) .. controls (\xL,0) and (\xL,\h) .. (\xL+0.5,\h) -- (\xJ,\h) -- (\xJ,0) -- cycle;
 \fill[NavyBlue!7] (\xJ,0) rectangle (6.6,\h);
 \draw[thick,NavyBlue,dashed] (\xJ,\h)--(6.6,\h);
 \draw[thick,NavyBlue] (-6.6,0)--(\xL-0.5,0) .. controls (\xL,0) and (\xL,\h) .. (\xL+0.5,\h) -- (\xJ,\h);
 \lataxis
 \node[left] at (-6.8,0.45) {$\Lambda_{\rm L}$};
 \node at (3.3,0.45) {sea continued: $d^{\rm sea}_j$, summed by (\ref{eq:geom})};
 \node at (-1.4,0.45) {$d_j$};
 \fill[Mahogany] (\xL,0.45) circle (2.2pt);
 \node[below] at (\xL,-0.05) {$j_{\rm L}$};
\end{scope}
% the cut J
\draw[densely dotted,thick] (\xJ,-4.35)--(\xJ,-1.0);
\node[below] at (\xJ,-4.35) {$J$};
\end{tikzpicture}
\caption{The three sums (\ref{eq:Lambdas}). Top: $\Lambda$, the sum over the lattice of the gas $1$, with the gases $2$ and $0$ on the two sides of the sea; the densities are concentrated at the two edges of the sea (dots; property~(i) of section~\ref{app:props}). Middle: $\Lambda_{\rm R}$, on the lattice with the right edge only: to the right of the cut $J$ the function $d_j$ is summed as it is, and to its left the sea is continued to $j\to-\infty$ and its expansion $d^{\rm sea}_j$ is summed term by term with (\ref{eq:geom}). Bottom: $\Lambda_{\rm L}$, the mirror image. When $\Lambda_{\rm L}$ and $\Lambda_{\rm R}$ are added, the two continued seas cancel, which gives (\ref{eq:glue}).}
\label{fig:lambdas}
\end{figure}
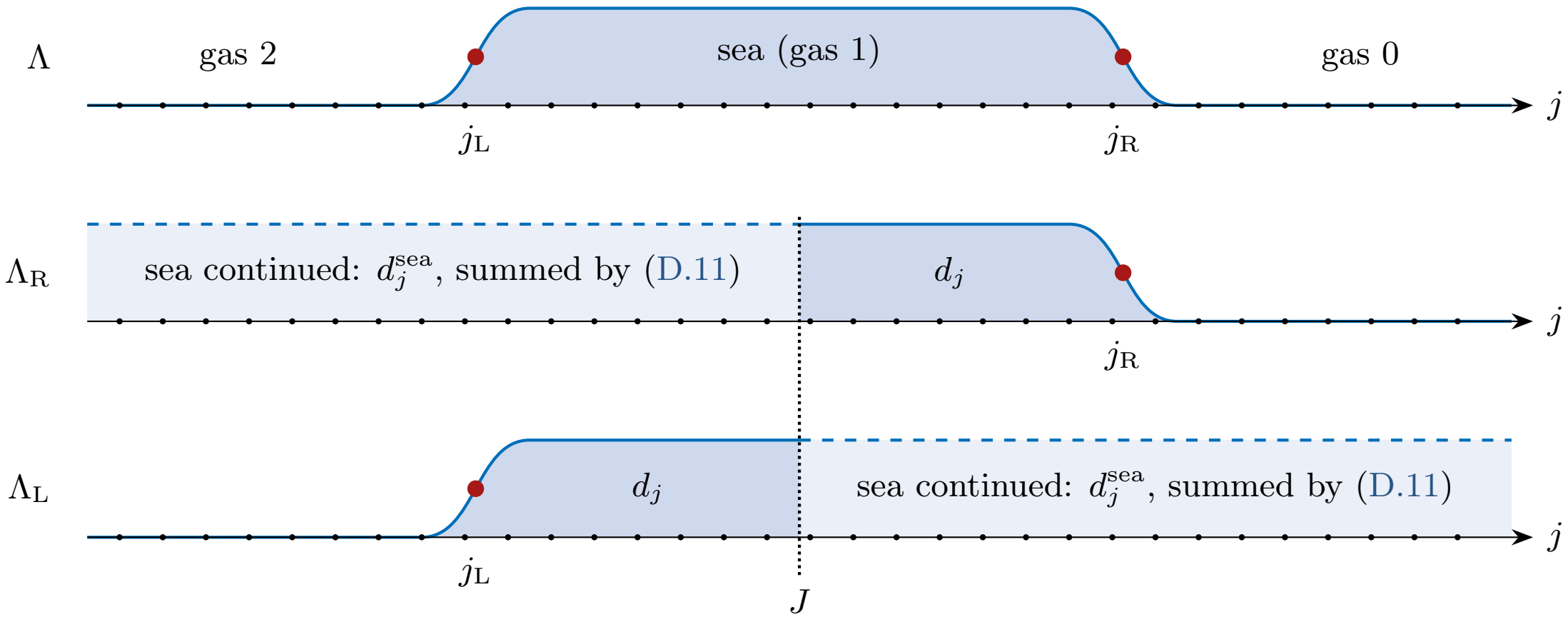

\paragraph{The three regimes.} The sums over the lattice are organised by the term of $n_j$ that dominates at each site,
which fixes the occupations there: at a site where one term of $n_j$ is much larger than the other
two the corresponding occupation is close to one and the other two are close to zero. For $A$ large and $B$ small,
$X_j=A\,x^j$ is larger than $1$ in modulus for $j<j_{\rm R}$, and $\bar Y_j=B\,y^j$ is larger than $1$ for $j<j_{\rm L}$, with
$j_{\rm L}<0<j_{\rm R}$ given by
\be
\label{eq:edges}
j_{\rm R}=\frac{\log|A|}{\log(1/|x|)},\qquad j_{\rm L}=-\frac{\log(1/|B|)}{\log(1/|y|)} .
\ee
 Away from $j_{\rm L}$ and $j_{\rm R}$ each site is therefore in one of three regimes:
\be
\label{eq:regimes}
\renewcommand{\arraystretch}{1.3}\setlength{\arraycolsep}{8pt}
\begin{array}{llcccc}
\hline
\text{regime} & \text{sites} & \text{dominant term} & \pi_2 & \pi_1 & \pi_0\\
\hline
\text{(II)} & j<j_{\rm L} & Y_j & \approx1 & \approx0 & \approx0\\
\text{(III)} & j_{\rm L}<j<j_{\rm R} & X_j & \approx0 & \approx1 & \approx0\\
\text{(I)} & j>j_{\rm R} & 1 & \approx0 & \approx0 & \approx1\\
\hline
\end{array}
\ee
The regime (III) is the Fermi sea, with edges at $j_{\rm L}$ and $j_{\rm R}$ (figure~\ref{fig:lambdas}, top).
We consider low temperatures, $x=\eps x_0$ and $y=\eps y_0$ with $\eps\to0$ at fixed $x_0$, $y_0$, so that
$T_{\rm R},T_{\rm L}\to0$, and we expand in $\eps$. At fixed $A$ and $B$ the sea then has no width: both $j_{\rm R}$ and $j_{\rm L}$ in (\ref{eq:edges}) tend to zero for
$\eps\to0$. We therefore first make the sea wide.

We work at a fixed order in the sources, by which we mean on the coefficient of a given monomial in them. Only finitely many sources appear in the monomial, and each brings a power of the shift $\sS$. We call $K$\footnote{In the notation of this appendix, which is self-contained, $K$ is not to be confused with the number of giants of the main text.} the sum of the absolute values of these powers: no product of the operators below moves a fermion by more than $K$ sites. To make the sea wide, fix
half-odd integers $\nu_A,\nu_B>2K+2$ and set
\be
\label{eq:rescale}
A=\eps^{-\nu_A}\tilde A,\qquad B=\eps^{\nu_B}\tilde B,\qquad\text{so that, by (\ref{eq:edges}),}\qquad j_{\rm R}\to\nu_A,\quad j_{\rm L}\to-\nu_B\quad(\eps\to0) .
\ee
The three regimes of (\ref{eq:regimes}) therefore occupy fixed ranges of sites, (I) $j>\nu_A$, (III) $-\nu_B<j<\nu_A$,
(II) $j<-\nu_B$, and the sea has $\nu_A+\nu_B$ sites. We assume $x_0^n\ne y_0^n$ for $n\ge1$.\footnote{At $x_0^p=y_0^p$ a geometric series of the continued sea has
ratio $1$ (see below (\ref{eq:Lambdas})). With $x=t$ and $y=u$ this is the condition $t_0^n\ne u_0^n$ of Theorem~\ref{thm:double}.}

At every site we call \emph{site variables} the two terms of $n_j$ that do not dominate there, divided by the one that does. With $\bar X_j$, $\bar Y_j$ of (\ref{eq:setting}) they are
\be
\label{eq:sitevars}
(X_j,\,Y_j)\ \ \text{in (I)},\qquad(\bar X_j,\,\bar Y_j)\ \ \text{in the sea (III)},\qquad(\bar X_j/\bar Y_j,\,\bar Y_j^{-1})\ \ \text{in (II)} .
\ee
 By (\ref{eq:rescale}), $X_j=\tilde A\,x_0^j\,\eps^{\,j-\nu_A}$
and $\bar Y_j=\tilde B\,y_0^j\,\eps^{\,j+\nu_B}$, so each site variable is a monomial in $\tilde A^{\pm1}$, $\tilde B^{\pm1}$, $x_0^{\pm1}$, $y_0^{\pm1}$ times a positive power
of $\eps^{1/2}$, and the occupations at the site are expanded in powers of
them: in the sea, for instance, $\pi_0(j)=1/n_j=\bar X_j/(1+\bar X_j+\bar Y_j)$. With half-odd $\nu_A$, $\nu_B$ the edges fall between two sites, so at no site is a site variable
independent of $\eps$.

\paragraph{The expansion in $\eps$.} We expand in $\eps$ at fixed $\tilde A$, $\tilde B$. All the quantities below are understood as such expansions: series in $\eps^{1/2}$
whose coefficients are polynomials in $\tilde A^{\pm1}$, $\tilde B^{\pm1}$ and in the sources, and rational functions of $x_0$, $y_0$. We call
$\mathcal R$ the set of these series. It is closed under sums and products, and an identity in $\mathcal R$ means that the coefficients of
all the monomials $\eps^D\tilde A^\alpha\tilde B^\beta$, denoted $[\eps^D\tilde A^\alpha\tilde B^\beta]$, agree. The series may start at a
negative power of $\eps$. The
rescaling (\ref{eq:rescale}) is only a device to make the sea wide. It multiplies the coefficient of $A^\alpha B^\beta$ of a Laurent series in $A$ and $B$ by the fixed power $\eps^{\nu_B\beta-\nu_A\alpha}$. An identity in $\mathcal R$ between two such series is therefore an identity between the expansions in $\eps$ of their coefficients of $A^\alpha B^\beta$, whatever $\nu_A$, $\nu_B$.

\paragraph{Local functions and densities.} The quantities that we sum over the lattice are local functions of the occupations: $d_j$
is a polynomial in the occupations at the sites $j+\sigma$ with $|\sigma|\le K$, with coefficients that may be rational functions of $x$ and $y$. Since $X_{j+\sigma}=X_j\,x^{\sigma}$ and
$Y_{j+\sigma}=Y_j\,q^{\sigma}$, the occupation at $j+\sigma$ is that at $j$ with $X_j\to X_j\,x^{\sigma}$ and $Y_j\to Y_j\,q^{\sigma}$,
so that $d_j=d(X_j,Y_j)$, where $d(X,Y)$ is a rational function of two variables, the same at every site.

We use the same symbol $d_j$ for its expansion in $\eps$ at fixed $\tilde A$, $\tilde B$, with each occupation expanded in its site variables (\ref{eq:sitevars}); this expansion is an element of $\mathcal R$. Away from the edges, where the sites $j+\sigma$ are all in the same regime, it is the expansion of $d(X_j,Y_j)$ in powers of the site variables of $j$ (\ref{eq:sitevars}), in which $X_j$ and $Y_j$ are rational: in the sea, for instance, $X_j=1/\bar X_j$ and $Y_j=\bar Y_j/\bar X_j$. Each occupation is a power series in the site variables, so this expansion contains only non-negative powers of them. We write $d(\varrho)$, with $\varrho=\mathrm I,\mathrm{II},\mathrm{III}$, for its term of order zero at a site of the regime $\varrho$, and call it the constant term. When the site variables vanish, the occupation of the dominant term of $n_j$ is $1$ and the other two are $0$, and the site variables of $j+\sigma$, which are those of $j$ times fixed powers of $x$ and $y$, vanish with them. The constant terms are therefore the values of $d$ with all the occupations set to $(\pi_0,\pi_1,\pi_2)=(1,0,0)$ in (I), $(0,0,1)$ in (II) and $(0,1,0)$ in (III), the values of (\ref{eq:regimes}).

The densities of the determinants are local functions. We scale the sources by $s$, so that each insertion $h$ becomes $h^s$, and
define
\be
\label{eq:densities}
\rho^{(1)}_j=\big(\mathsf M_1^{-1}\partial_s\mathsf M_1\big)_{jj},\qquad\rho^{(0)}_j=\big(\mathsf M_0^{-1}\partial_s\mathsf M_0\big)_{jj},\qquad
\rho^{(2)}_j=\big(\mathsf M_2^{-1}\partial_s\mathsf M_2\big)_{jj} ,
\ee
so called because $\partial_s\log\det\mathsf M_1=\mathrm{tr}\big(\mathsf M_1^{-1}\partial_s\mathsf M_1\big)=\sum_j\rho^{(1)}_j$, and
similarly for $\mathsf M_0$ and $\mathsf M_2$. At a fixed order in the sources the inverses of $\mathsf M_1$, $\mathsf M_0$, $\mathsf M_2$
are finite sums of powers of $\pi_1(h_1^s-\mathbb I)$, $\pi_0(h_0^s-\mathbb I)$, $\pi_2(h_2^s-\mathbb I)$, so each density is a polynomial in
the occupations at the sites $j+\sigma$ with $|\sigma|\le K$.

\paragraph{Symbols of operators.} For an operator of the form $\mathsf O=\sum_\sigma\mathsf O_\sigma\sS^\sigma$, where the $\mathsf O_\sigma$ are diagonal
matrices whose entries are local functions, we denote by $\mathsf O(\varrho)$ the function $\sum_\sigma\mathsf
O_\sigma(\varrho)\,z^\sigma$, obtained by replacing each $\mathsf O_\sigma$ with its constant term and $\sS$ with $z$, and call it the
\emph{symbol} of $\mathsf O$ in that regime; for instance $\mathsf M_1(\mathrm{III})=h_1(z)^{s}$ and $\mathsf M_1(\mathrm I)=\mathsf
M_1(\mathrm{II})=1$. The symbol of a product is the product of the symbols: moving a power of $\sS$ through a diagonal matrix shifts its
site, and in a given regime the constant term is the same at all sites.

\paragraph{Lattices with one edge.} Where the determinant of the gas $0$ converges, $|x|>1$, the sea has no right
edge and extends to $j\to+\infty$; where that of the gas $2$ converges, it has no left edge and extends to $j\to-\infty$
(section~\ref{app:setting}). Besides the sum over the lattice with two edges, we therefore need sums over lattices on which the sea has
a single edge. We define them for a general local function $d$.

Fix a site $J$ with $-\nu_B+K<J<\nu_A-K$, so that the sites $J+\sigma$, $|\sigma|\le K$, on which $d_J$ depends, are in the sea.
In the sea a local function is a sum of powers of the site variables (\ref{eq:sitevars}), i.e.\ a sum of monomials $\bar X_j^{\,p}\,\bar Y_j^{\,r}=A^{-p}B^r\,\xi^j$, with integers $p,r\ge0$ and $\xi=x^{-p}y^r$. Since $d$ is the same function at every site, this expansion can be written at any site $j$, also outside the sea. We denote it by $d^{\rm sea}_j$: it is the value that $d$ would have at the site $j$ if the sea extended to it. It coincides with $d_j$ at the sites with $-\nu_B+K<j<\nu_A-K$, such as $J$, and differs from it near the edges and beyond them (see the toy example below). A sum of $d^{\rm sea}_j$ over
a half-line is done term by term as a geometric series,
\be
\label{eq:geom}
\sum_{j\ge J}\xi^j\;\to\;\frac{\xi^J}{1-\xi},\qquad\sum_{j<J}\xi^j\;\to\;\frac{\xi^J}{\xi-1}\qquad(\xi\ne1) .
\ee
For each $\xi$ one of the two series converges and the other is defined by its continuation in $\xi$: this is how the continuation of the determinants is realised on the lattice (property~(iv) of section~\ref{app:props}). With this rule we define three sums,
\be
\label{eq:Lambdas}
\Lambda(d)=\sum_{j\in\mathbb Z}d_j,\qquad
\Lambda_{\rm R}(d)=\sum_{j<J}d^{\rm sea}_j+\sum_{j\ge J}d_j,\qquad
\Lambda_{\rm L}(d)=\sum_{j<J}d_j+\sum_{j\ge J}d^{\rm sea}_j .
\ee
The sum $\Lambda$ runs over the lattice of the gas $1$, with its two edges. The sum $\Lambda_{\rm R}$ runs over a lattice with the right edge only, where the sea continues to $j\to-\infty$: this is the lattice used for the gas $2$ in property~(iv). The sum $\Lambda_{\rm L}$ runs over a lattice with the left edge only, used for the gas $0$ (figure~\ref{fig:lambdas}).

The three sums are well defined when the constant
terms of $d$ vanish at the two ends of the corresponding lattice. In (I) and (II) the other terms of $d_j$ contain the site variables, which are suppressed by powers of $\eps$ that grow with the distance from the sea, while a constant term would contribute at the same order at infinitely many sites. In the continued sea every term is summed by (\ref{eq:geom}), which requires $\xi\ne1$. The conditions are $d(\mathrm I)=d(\mathrm{II})=0$ for $\Lambda$,
$d(\mathrm I)=d(\mathrm{III})=0$ for $\Lambda_{\rm R}$ and $d(\mathrm{II})=d(\mathrm{III})=0$ for $\Lambda_{\rm L}$. With these conditions each coefficient $[\eps^D\tilde A^\alpha\tilde B^\beta]$ of the three sums receives finitely many contributions, and no question of convergence arises. The term $p=r=0$ of the expansion in the sea is $d(\mathrm{III})$, and the other terms have $\xi\ne1$: since $\xi=\eps^{\,r-p}y_0^r/x_0^p$, $\xi=1$ would require $p=r$ and $x_0^p=y_0^p$, which we have excluded. At $x_0^p=y_0^p$ the factor $1/(1-\xi)$ has a pole, a pole of the continued determinants of property~(iv) of section~\ref{app:props}. The poles of the continued determinants at $x^n=y^l$ accumulate at $x=0$, but they do not obstruct the expansion in $\eps$. In the coefficient of $A^{-p}B^{r}$ the continued sea enters through the single factor $1/(1-\xi)$, with $\xi=\eps^{\,r-p}y_0^r/x_0^p$. For $r\ne p$ it is expanded at $\eps=0$ in powers of $\xi$ or of $\xi^{-1}$, and for $r=p$ it does not depend on $\eps$. The poles accumulate only when infinitely many powers of $B$ are summed, and at each order in $\eps$ only finitely many of them contribute: the coefficients of the series of $\mathcal R$ are polynomials in $\tilde B^{\pm1}$. The sums $\Lambda_{\rm R}$ and $\Lambda_{\rm L}$ do not depend on $J$: moving the cut by one site, inside the sea, moves a term $\xi^J$ from one
sum to the other, in agreement with (\ref{eq:geom}).

For an operator $\mathsf O$ built as above from the occupations and from functions of $\sS$, the diagonal elements $\mathsf O_{jj}$ are a local function, and we define its trace on the three lattices by applying (\ref{eq:Lambdas}) to it:
\be
\label{eq:Lambdaop}
\Lambda(\mathsf O)=\sum_{j\in\mathbb Z}\mathsf O_{jj},\qquad\Lambda_{\rm R}(\mathsf O)=\sum_{j<J}\mathsf O^{\rm sea}_{jj}+\sum_{j\ge J}\mathsf O_{jj},\qquad\Lambda_{\rm L}(\mathsf O)=\sum_{j<J}\mathsf O_{jj}+\sum_{j\ge J}\mathsf O^{\rm sea}_{jj},
\ee
with $\mathsf O^{\rm sea}_{jj}$ the expansion of $\mathsf O_{jj}$ in the sea.

\paragraph{A toy example.} The construction does not depend on the specific form of $d$, so we can see all these quantities at work in a toy function, in which they can be written out: $d_j=\pi_1(j)-\pi_1(j+1)$, the change of the occupation $\pi_1$ between two
neighbouring sites, so that $d(X,Y)=X/(1+X+Y)-xX/(1+xX+qY)$. In each regime $\pi_1$ is $0$ or $1$ at both sites, so
$d(\mathrm I)=d(\mathrm{II})=d(\mathrm{III})=0$. In the sea, expanding $\pi_1(j)=1/(1+\bar X_j+\bar Y_j)$ in powers of the site variables (\ref{eq:sitevars}), and using
$\bar X_{j+1}=x^{-1}\bar X_j$ and $\bar Y_{j+1}=y\,\bar Y_j$,
\be
\label{eq:example}
\begin{aligned}
d^{\rm sea}_j&=\sum_{(p,r)\ne(0,0)}(-1)^{p+r}\binom{p+r}{p}\,\big(1-x^{-p}y^r\big)\,\bar X_j^{\,p}\,\bar Y_j^{\,r}\\
&=-\big(1-x^{-1}\big)\bar X_j-(1-y)\,\bar Y_j+\dots\\
&=\sum_{(p,r)\ne(0,0)}(-1)^{p+r}\binom{p+r}{p}\,(1-\xi)\,A^{-p}B^r\,\xi^j ,\qquad \xi=x^{-p}y^r .
\end{aligned}
\ee

\noindent The last line uses $\bar X_j=A^{-1}x^{-j}$ and $\bar Y_j=B\,y^j$, which by (\ref{eq:rescale}) are of order $\eps^{\nu_A-j}$ and
$\eps^{\nu_B+j}$. The toy function depends on the sites $j$ and $j+1$, so $K=1$. Regime by regime:
\begin{itemize}
\item \emph{Sea}, $-\nu_B<j\le\nu_A-\tfrac32$: both sites are in the sea, and $d_j=d^{\rm sea}_j$. Its leading terms are
$-(1-x^{-1})\bar X_j$ near the right edge and $-(1-y)\bar Y_j$ near the left edge.
\item \emph{Right edge and (I)}: at the last site of the sea, $j=\nu_A-\tfrac12$, the site $j+1$ is in (I), where
$\pi_1(j+1)=X_{j+1}+\dots$ with $X_{j+1}=\tilde A\,x_0^{j+1}\eps^{1/2}$. Hence $d_j=1-\bar X_j-X_{j+1}+\dots=1+O(\eps^{1/2})$, while
$d^{\rm sea}_j=\bar X_{j+1}-\bar X_j+\dots$ is of order $\eps^{-1/2}$. Further into (I), $\pi_1(j)=X_j-X_j^2-X_jY_j+\dots$ and
$d_j=(1-x)X_j+\dots$, suppressed further away from the edge, while $d^{\rm sea}_j$ contains $\bar X_{j+1}$, which grows.
\item \emph{Left edge and (II)}: the mirror image. At the last site of (II), $j=-\nu_B-\tfrac12$, $d_j=-1+O(\eps^{1/2})$, while
$d^{\rm sea}_j$ is of order $\eps^{-1/2}$. Further into (II), $\pi_1(j)=\bar Y_j^{-1}+\dots$ and $d_j=(1-y^{-1})\bar Y_j^{-1}+\dots$,
again suppressed, while $d^{\rm sea}_j$ contains $\bar Y_j$, which grows.
\end{itemize}
The three sums are then:
\begin{itemize}
\item $\Lambda(d)$: $d_j$ telescopes, and $\Lambda(d)=\pi_1(-\infty)-\pi_1(+\infty)=0$.
\item $\Lambda_{\rm R}(d)$: the sites $j\ge J$ give $\pi_1(J)$. In the sea part each term gives, by (\ref{eq:geom}),
$\sum_{j<J}(1-\xi)\xi^j\to-\xi^J$, and together they give $-\big(\pi_1(J)-1\big)$, since $\pi_1(J)$ is the sea expansion at $J$ and
its term $p=r=0$ is $1$. Hence $\Lambda_{\rm R}(d)=1$.
\item $\Lambda_{\rm L}(d)$: in the same way, $\Lambda_{\rm L}(d)=-1$.
\end{itemize}
Both results are independent of $J$: each lattice with one edge counts the jump of the occupation at its edge, from $1$ in the
sea to $0$ outside, and $\Lambda=\Lambda_{\rm L}+\Lambda_{\rm R}$, as stated in general by the gluing property~(ii) below.

The symbols of operators are seen in the same way. For example, 
the operator $\pi_1\,\sS$, which moves a fermion by one site and multiplies by the occupation $\pi_1$, has $\mathsf O_1=\pi_1$ and no other term, so its symbol is $\pi_1(\varrho)\,z$: $0$ in (I) and (II), and $z$ in the sea.

\subsection{Four properties of the sums}
\label{app:props}

We now prove four properties of the three sums in (\ref{eq:Lambdas}).
The first concerns the densities of the determinants, the second and the third hold for any local function or
operator, and the fourth relates the sums to the determinants.

\paragraph{(i) Locality: the insertion is felt only at the edges.} \emph{At a fixed order in the sources, the constant terms of the
three densities (\ref{eq:densities}) vanish in the three regimes, so that the sums $\Lambda$, $\Lambda_{\rm L}$, $\Lambda_{\rm R}$ of each of them are well defined.}

\noindent Indeed, in each regime the occupations are $0$ or $1$, so $\mathsf M_1$, $\mathsf M_0$, $\mathsf M_2$ reduce there to $\mathbb I$
or to $h^s(\sS)$. In the first case the constant term of the density is $0$; in the second $\mathsf M^{-1}\partial_s\mathsf M=\omega(\sS)$, whose
diagonal is the constant term of $\omega$, which vanishes. A completely filled stretch of the lattice is not changed by an insertion
without constant term, and an empty one has nothing to move. On the lattice with two edges the densities are therefore concentrated where the occupations jump, at
the edges of the sea: $\rho^{(1)}$ at both edges, $\rho^{(0)}$ at the right edge, where $\pi_0$ goes from $0$ to $1$, and $\rho^{(2)}$ at the left edge. Since the constant terms vanish in all three regimes, the conditions of section~\ref{app:radial} hold for each of the three lattices, whichever edge is absent, which is the second part of the statement.

\paragraph{(ii) Gluing: the two edges do not interact.} \emph{If $d(\mathrm I)=d(\mathrm{II})=d(\mathrm{III})=0$ (so that $\Lambda$, $\Lambda_{\rm R}$ and $\Lambda_{\rm L}$ are well defined), then}
\be
\label{eq:glue}
\Lambda(d)=\Lambda_{\rm L}(d)+\Lambda_{\rm R}(d) .
\ee
Indeed, when $\Lambda_{\rm L}$ and $\Lambda_{\rm R}$ in (\ref{eq:Lambdas}) are added, the sums of the $d_j$ make up $\Lambda(d)$. The sums of the
$d^{\rm sea}_j$ make up a sum over a sea without edges, which vanishes term by term by (\ref{eq:geom}): $\xi^J/(1-\xi)+\xi^J/(\xi-1)=0$.

\paragraph{(iii) Boundary terms: a total difference sums to a term at the edge.} \emph{For a local function $\eta_j$,}
\be
\label{eq:rule2}
\Lambda_{\rm R}(\eta_j-\eta_{j-1})=\eta(\mathrm I)-\eta(\mathrm{III}),\qquad\Lambda_{\rm L}(\eta_j-\eta_{j-1})=\eta(\mathrm{III})-\eta(\mathrm{II}) .
\ee
\emph{Let $\mathsf P$ and $\mathsf R$ be two operators built from the occupations and from finitely many powers of $\sS$, as in (\ref{eq:Lambdaop}), and $\mathsf P(\varrho)$, $\mathsf R(\varrho)$ their symbols. Then}
\be
\label{eq:telescope}
\Lambda_{\rm R}\big([\mathsf P,\mathsf R]\big)=\mathcal W_{\mathrm I}-\mathcal W_{\mathrm{III}},\qquad
\Lambda_{\rm L}\big([\mathsf P,\mathsf R]\big)=\mathcal W_{\mathrm{III}}-\mathcal W_{\mathrm{II}},\qquad
\mathcal W_\varrho=\CT_z\big[\mathsf P(\varrho)\,z\partial_z\mathsf R(\varrho)\big],
\ee
\emph{where $\CT_z$ is the constant term in $z$.}

\noindent To prove (\ref{eq:rule2}), consider first $\Lambda_{\rm R}$: the sites $j\ge J$ telescope to $\eta(\mathrm I)-\eta_{J-1}$. In the sea part, a term $\xi^j$ of $\eta^{\rm sea}_j$ gives
$\sum_{j<J}(\xi^j-\xi^{j-1})\to \xi^{J-1}$ by (\ref{eq:geom}), and the constant term $\eta(\mathrm{III})$ drops out of the difference, so the sea
part is $\eta_{J-1}-\eta(\mathrm{III})$. $\Lambda_{\rm L}$ is the mirror image.
To prove (\ref{eq:telescope}), note that the diagonal of a commutator is a total difference: with
$\Phi_\sigma(j)=\mathsf P_{j,j+\sigma}\,\mathsf R_{j+\sigma,j}$, where $\sigma$ runs over the integers and only finitely many $\Phi_\sigma$ are non-zero,
\be
\begin{aligned}
&[\mathsf P,\mathsf R]_{jj}=\sum_\sigma\big(\Phi_\sigma(j)-\Phi_\sigma(j-\sigma)\big)=\eta_j-\eta_{j-1},\\
&\eta_j=\sum_{\sigma>0}\sum_{i=0}^{\sigma-1}\Phi_\sigma(j-i)-\sum_{\sigma<0}\sum_{i=1}^{|\sigma|}\Phi_\sigma(j+i).
\end{aligned}
\ee
Its constant terms are
$\eta(\varrho)=\sum_\sigma\sigma\,\Phi_\sigma(\varrho)=\mathcal W_\varrho$, and (\ref{eq:telescope}) follows from (\ref{eq:rule2}).
For finite matrices the trace of a commutator vanishes. On the lattice it is the difference between the values of $\mathcal W_\varrho$
at the two ends, deep in the sea and outside it: a boundary term at the edge, independent of the profile of the edge.

We shall use (\ref{eq:telescope})
also in the following form. At a fixed order in the sources, let $\phi(z)$ be a function with finitely many modes and $\mathsf Z$ an operator whose symbols vanish at the two ends
of a lattice with one edge. Then
\be
\label{eq:conjinv}
\begin{aligned}
\Lambda_{\rm R}\big(e^{\phi(\sS)}\,\mathsf Z\,e^{-\phi(\sS)}\big)&=\Lambda_{\rm R}(\mathsf Z)\qquad\text{if }\mathsf Z(\mathrm I)=\mathsf Z(\mathrm{III})=0,\\
\Lambda_{\rm L}\big(e^{\phi(\sS)}\,\mathsf Z\,e^{-\phi(\sS)}\big)&=\Lambda_{\rm L}(\mathsf Z)\qquad\text{if }\mathsf Z(\mathrm{II})=\mathsf Z(\mathrm{III})=0 .
\end{aligned}
\ee
Indeed
\[
e^{\phi(\sS)}\,\mathsf Z\,e^{-\phi(\sS)}-\mathsf Z=\int_0^1d\tau\;\big[\phi(\sS),\,e^{\tau\phi(\sS)}\,\mathsf Z\,e^{-\tau\phi(\sS)}\big],
\]
and the symbols of $e^{\tau\phi}\mathsf Ze^{-\tau\phi}$ are those of $\mathsf Z$, since the symbol of a product is the
product of the symbols, so that by (\ref{eq:telescope}) the trace of the commutator vanishes.

\paragraph{(iv) Continuation: each gas sees its own lattice.} \emph{As identities in $\mathcal R$, for the densities (\ref{eq:densities}),}
\be
\label{eq:threetraces}
\partial_s\log\det\mathsf M_1=\Lambda(\rho^{(1)}),\qquad\partial_s\log{\det}_{\rm c}\mathsf M_0=\Lambda_{\rm L}(\rho^{(0)}),\qquad\partial_s\log{\det}_{\rm c}\mathsf M_2=\Lambda_{\rm R}(\rho^{(2)}) .
\ee
\emph{Here the continued determinants of section~\ref{app:setting} are expanded as follows: ${\det}_{\rm c}\mathsf M_0$ in powers of $B$, for $|y|^{\nu_B+1/2}<|B|<|y|^{\nu_B-1/2}$, and ${\det}_{\rm c}\mathsf M_2$ in powers of $A^{-1}$, for $|x|^{\nu_A+1/2}<|A|^{-1}<|x|^{\nu_A-1/2}$.} In words, the determinant of the gas $1$ is computed on the lattice with its two edges. The continued determinant of a gas of holes is computed instead on a lattice with a single edge, on which the sea extends indefinitely on the side of the missing edge: the lattice with the left edge only for the gas $0$, and the one with the right edge only for the gas $2$. On such a lattice the density of the gas is not concentrated at the edge: for the gas $0$, $\pi_0$
is close to zero on both sides of the left edge, and $\Lambda_{\rm L}(\rho^{(0)})$ is made of the terms of higher order in the site
variables, those of the continued sea being summed with (\ref{eq:geom}).

For the gas $1$, $\partial_s\log\det\mathsf M_1$ is the trace of
$\mathsf M_1^{-1}\partial_s\mathsf M_1$, with each site expanded in its site variables. The expansions at the different sites are compatible: they are expansions of the
same functions of $A$ and $B$ in one common range, $|A|\sim|x|^{-\nu_A}$ and $|B|\sim|y|^{\nu_B}$, where every site is in its regime. At a site of (I) a monomial $X_j^{\,p}\,Y_j^{\,r}$ of the site variables is of order $\eps^{\,p(j-\nu_A)+r(2j+\nu_B-\nu_A)}$, which grows with $j$, and similarly in (II), while the sea has finitely many sites; a coefficient $[\eps^D\tilde A^\alpha\tilde B^\beta]$ fixes $p$ and $r$, so it receives contributions from finitely many sites.

Consider now the gas $0$. By (\ref{eq:gases}) its occupation is
\[
\pi_0(j)=\frac{A^{-1}x^{-j}}{1+A^{-1}x^{-j}+B\,y^j}=\sum_{n\ge1}(-1)^{n-1}A^{-n}\,\frac{x^{-nj}}{(1+B\,y^j)^n} ,
\]
so the coefficient of $A^{-n}$ is $x^{-nj}$ times a rational function of $y^j$, regular at $y^j=0$. The occupations at the sites
$j+\sigma$ have the same form, with fixed powers of $x$ and $y$. At a fixed order in the sources the density $\rho^{(0)}_j$ is a polynomial
in these occupations, in which each term contains at least one of them. The coefficient of $A^{-n}$ of $\sum_j\rho^{(0)}_j$ is therefore a
sum of lattice sums $\sum_j\tau^jF(y^j)$, with $\tau=x^{-n}$, $n\ge1$, and $F$ a rational function regular at $0$, with coefficients that do not depend on $j$ and are rational in $x$. The simplest of them is worked out in the example at the end of this section.

These sums converge for $1<|x|<|y|^{-1}$, where the determinant of the gas $0$ converges. Their continuation
to $|x|<1$ is obtained by expanding $F$ and summing each geometric series in $j$: for $j_0$ such that the poles of $F$ lie outside the
disc of radius $|y|^{j_0}$,
\be
\label{eq:contrule}
\sum_{j\in\mathbb Z}\tau^jF(y^j)=\sum_{j<j_0}\tau^jF(y^j)+\tau^{j_0}\sum_{l\ge0}\frac{F^{(j_0)}_l}{1-\tau\,y^l},\qquad F(y^j)=\sum_{l\ge0}F^{(j_0)}_l\,y^{\,l(j-j_0)}\quad(j\ge j_0) .
\ee
The right-hand side is meromorphic in $\tau$, with at most simple poles at $\tau=y^{-l}$, i.e.\ at $x^n=y^l$: it is the continuation in $x$
at fixed $y$ that defines ${\det}_{\rm c}\mathsf M_0$. With $j_0=J$ it is $\Lambda_{\rm L}$. At the sites $j<J$ the function $F(y^j)$ is rational in $\bar Y_j=B\,y^j$, and in $\mathcal R$ it is replaced by the expansion of each occupation in its site variables. At a site $j'=j+\sigma$ on which the density depends, this is an expansion in powers of $\bar Y_{j'}$ if $j'>-\nu_B$, and of $\bar Y_{j'}^{-1}$ if $j'<-\nu_B$. These expansions converge for $|y|^{\nu_B+1/2}<|B|<|y|^{\nu_B-1/2}$, so $\Lambda_{\rm L}$ is the Laurent expansion in $B$ of the continued sum in this range, as in the statement. For $j\ge J$
the expansion of $F$ in powers of $y^j$ is the expansion in the site variables of the sea, with the monomials
$\bar X_j^{\,n}\,\bar Y_j^{\,l}\propto(\tau y^l)^j$, those of section~\ref{app:radial} with $(p,r)=(n,l)$ and $\xi=\tau y^l$, and each of them is summed with (\ref{eq:geom}). This is the second identity of
(\ref{eq:threetraces}). The third follows by the symmetry (\ref{eq:mirrorgen}), with $\tau=y^{-n}$, $x$ in place of $y$ and $\Lambda_{\rm R}$.

\begin{figure}[t]
\centering
\begin{tikzpicture}[font=\footnotesize,>={Stealth[length=2mm]}]
\def\R{1.9}\def\Ro{3.45}
% annulus where the sum over the lattice converges
\fill[NavyBlue!18,even odd rule] (0,0) circle (\Ro) (0,0) circle (\R);
\draw[thick,NavyBlue] (0,0) circle (\R);
\draw[thick,NavyBlue,dashed] (0,0) circle (\Ro);
\draw[->] (-3.9,0)--(4.3,0) node[right] {$\mathrm{Re}\,x$};
\draw[->] (0,-3.7)--(0,3.9) node[above] {$\mathrm{Im}\,x$};
% poles x=y^l, drawn for y=0.55
\foreach \p in {1,0.55,0.3025,0.1664,0.0915,0.0503,1.8182}
  \draw[Mahogany,thick] ({\R*\p-0.07},-0.07)--({\R*\p+0.07},0.07) ({\R*\p-0.07},0.07)--({\R*\p+0.07},-0.07);
\node[below,Mahogany] at (\R+0.16,-0.1) {$1$};
\node[below,Mahogany] at ({\R*0.55},-0.1) {$y$};
\node[below,Mahogany] at ({\R*0.3025},-0.1) {$y^2$};
\node[below right,Mahogany] at ({\Ro-0.02},-0.1) {$y^{-1}$};
\node at (-0.85,0.85) {$|x|<1$};
\node[NavyBlue,anchor=south west] at (0.08,\R-0.85) {$|x|=1$};
\node[NavyBlue,anchor=west] at (40:\Ro+0.1) {$|x|=|y|^{-1}$};
\node[align=right,anchor=east] (conv) at (-4.0,2.3) {the sum over the\\ lattice converges};
\draw[thin] (conv.east)--(152:2.7);
\draw[->,thick] (-58:3.0)--(-58:1.05);
\node[anchor=west] at (-45:2.05) {continuation};
\node[anchor=west] at (5.2,2.0) {$\displaystyle\sum_{j\in\mathbb Z}\frac{x^{-j}}{1+B\,y^{j}}$};
\draw[Mahogany,thick] (5.33,0.63)--(5.47,0.77) (5.33,0.77)--(5.47,0.63);
\node[anchor=west,Mahogany] at (5.6,0.7) {poles at $x=y^{l}$};
\end{tikzpicture}
\caption{The continuation of the example, in the plane of $x$ at fixed $y$ (drawn for real $y$, $0<y<1$). The sum (\ref{eq:onegiantsum}) over the lattice converges in the shaded annulus $1<|x|<|y|^{-1}$. The expression (\ref{eq:onegiantcont}) continues it to the disc $|x|<1$, where it is needed. Its poles there are at $x=y^l$, $l\ge0$: one lies on the circle $|x|=1$ that is crossed, and the others accumulate at $x=0$. For the coefficient of $A^{-n}$ of a general determinant the poles are at $x^n=y^l$.}
\label{fig:continuation}
\end{figure}
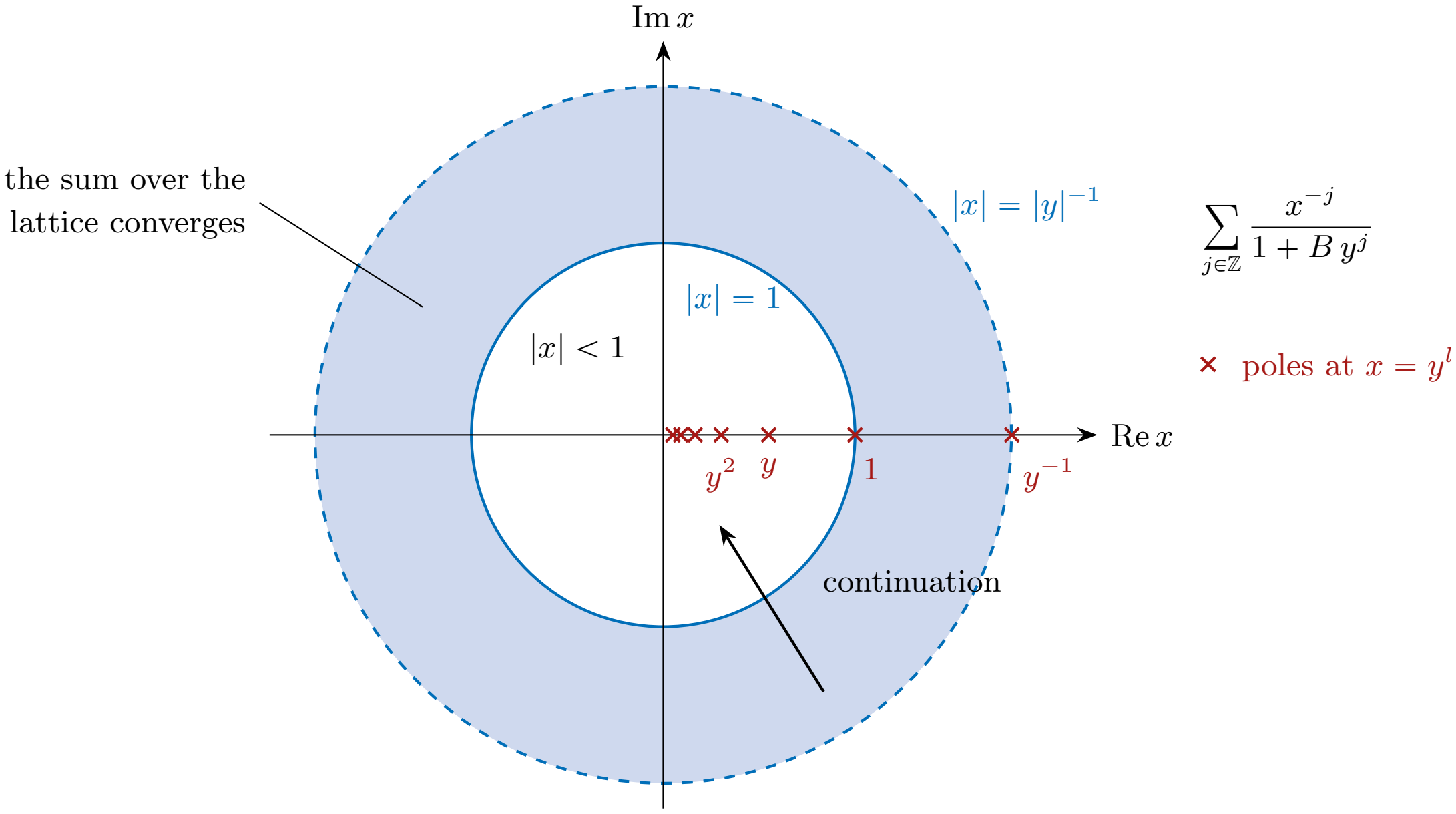

\paragraph{An example of the continuation.} To make it concrete, consider the simplest of these lattice sums, which is present even without an insertion. For $1<|x|<|y|^{-1}$ the grand partition function of the gas $0$ is $\prod_j\big(1+A^{-1}x^{-j}/(1+B\,y^j)\big)$, by
(\ref{eq:gases}), and the coefficient of $A^{-1}$ of its logarithm is
\be
\label{eq:onegiantsum}
\sum_{j\in\mathbb Z}\frac{x^{-j}}{1+B\,y^j}=\frac{(y;y)_\infty^2\,\theta(-B\,x^{-1};y)}{\theta(-B;y)\,\theta(x^{-1};y)},
\ee
by Kronecker's identity \cite{Kronecker:1881,Zagier:1991}, with $(a;y)_\infty=\prod_{n\ge0}(1-a\,y^n)$ and $\theta(a;y)=(a;y)_\infty(y/a;y)_\infty$. Now fix $j_0$ to the right of the left
edge, $|B\,y^{j_0}|<1$, expand $1/(1+B\,y^j)$ in powers of $B\,y^j$ at the sites $j\ge j_0$, and sum over $j$ term by term. This is
(\ref{eq:contrule}) with $\tau=x^{-1}$, $F(v)=1/(1+B\,v)$ and $F^{(j_0)}_l=(-B\,y^{j_0})^l$, and the sum becomes
\be
\label{eq:onegiantcont}
\sum_{j<j_0}\frac{x^{-j}}{1+B\,y^j}+x^{-j_0}\sum_{l\ge0}\frac{(-B\,y^{j_0})^l}{1-y^l/x}.
\ee
This expression no longer requires $|x|>1$ (figure~\ref{fig:continuation}). It converges for $|x|<|y|^{-1}$, away from simple poles at $x=y^l$, $l\ge0$, which are zeros of $\theta(x^{-1};y)$. It is therefore a meromorphic function of $x$ that coincides with the sum (\ref{eq:onegiantsum}) for $1<|x|<|y|^{-1}$: it is the analytic continuation of that sum to $|x|<1$, and its closed form is the right-hand side of (\ref{eq:onegiantsum}). A meromorphic function has no branch
points, so the pole at $x=1$ met on the way causes no ambiguity. In the language of section~\ref{app:radial},
$A^{-1}x^{-j}/(1+B\,y^j)=\bar X_j/(1+\bar Y_j)$. The term $l$ of (\ref{eq:onegiantcont}) comes from the monomial $\bar X_j\bar Y_j^{\,l}$ of the expansion of this function in the site variables of the sea, summed over $j\ge j_0$ by (\ref{eq:geom}) with ratio $y^l/x$; the poles of the continued sum are the points where this ratio is $1$. Finally, $A^{-1}$ times (\ref{eq:onegiantcont}) has the form of $\Lambda_{\rm L}$ in (\ref{eq:Lambdas}), with $J=j_0$: the sites $j<j_0$ are summed as they are, and the continued sea is summed with (\ref{eq:geom}).

\section{The gas of giants}
\label{app:gas}
We give the steps that lead to (\ref{eq:gas}). 

\paragraph{The lines in the Macdonald basis.}
The weights $w_\lambda$ in (\ref{eq:gas}) come from the expansion of the insertion in Macdonald polynomials. As in section~\ref{sec:half}, the coefficients $c_\lambda$ are defined by
\be
\label{eq:cw}
(\Tr U)^n=\sum_{\lambda\vdash n}c_\lambda\,P_\lambda(U;Q,t),
\ee
 and the weight of the component $\lambda$ is its norm relative to $\sigma^{2n}$,
\be
w_\lambda=\frac{c_\lambda^2\,\langle P_\lambda,P_\lambda\rangle_{Q,t}}{\sigma^{2n}}=\frac{c_\lambda^2}{\sigma^{2n}\,b_\lambda(Q,t)} .
\ee
The weights add up to $n!$. Indeed, $(\Tr U)^n=p_{(1^n)}$ has norm $n!\,\sigma^{2n}$ by (\ref{eq:Macscalar}). In the Macdonald basis the
same norm is $\sum_\lambda c_\lambda^2\langle P_\lambda,P_\lambda\rangle_{Q,t}=\sigma^{2n}\sum_\lambda w_\lambda$, because the $P_\lambda$ are orthogonal.
The coefficients $c_\lambda$ are obtained by the Pieri rule of \cite{Macdonald:1995HallPolynomials}.\footnote{The Pieri rule gives the product of $\Tr U=p_1$ with a
Macdonald polynomial: $p_1P_\mu=\sum_\lambda\psi'_{\lambda/\mu}P_\lambda$, where $\lambda$ runs over the diagrams obtained from $\mu$ by adding one
box, and the coefficients are explicit products over the boxes that lie in the column of the new box and not in its row
\cite[VI~(6.24)]{Macdonald:1995HallPolynomials}. So $c_\lambda$ is a sum over the ways of building $\lambda$ one box at a time. The explicit values are not needed for the derivation below, only to evaluate (\ref{eq:gas}) in
explicit cases.}
For $n=1$, $P_{(1)}=\Tr U$ and $w_{(1)}=1$. For $n=2$, from (\ref{eq:Macexamples}),
$p_1^2=m_{(2)}+2m_{(1,1)}=P_{(2)}+c_{(1,1)}P_{(1,1)}$, so that
$c_{(2)}=1$, $c_{(1,1)}=(1+t)(1-Q)/(1-Qt)$, and
\be
w_{(2)}=\frac{(1+Q)(1-t)}{1-Qt},\qquad w_{(1,1)}=\frac{(1+t)(1-Q)}{1-Qt} .
\ee
At $Q=t$, where the $P_\lambda$ are the Schur functions, $w_\lambda$ is the square of the dimension $f^\lambda$ of the representation $\lambda$ of the
symmetric group, given by the hook-length formula $f^\lambda=n!/\prod_{(i,j)\in\lambda}(\lambda_i-j+\lambda'_j-i+1)$.

\paragraph{The sum over the boxes.}
Using (\ref{eq:cw}), the orthogonality of the $P_\lambda$ at finite $N$, and their norms
(\ref{eq:normbox}), we get
\be
\label{eq:boxsum}
\frac{\HI_N\big[(\Tr U)^n(\Tr U^{-1})^n\big]}{\sigma^{2n}\,\HI_\infty}=\sum_{\lambda\vdash n,\ \ell(\lambda)\le N}w_\lambda\;\frac{\HI_N}{\HI_\infty}\prod_{(i,j)\in\lambda}\frac{1-Q^{j-1}t^{1-i}\,T}{1-Q^{j}t^{-i}\,T},\qquad T=t^N .
\ee

To write the product over the boxes as an exponential, we take its logarithm and expand it in $T$. In row $i$ the sum over
$j=1,\dots,\lambda_i$ is a geometric sum,
\be
\la{eq:first-exp}
\sum_{j=1}^{\lambda_i}\Big[\log\big(1-Q^{j-1}t^{1-i}T\big)-\log\big(1-Q^{j}t^{-i}T\big)\Big]
=\sum_{k\ge1}\frac{T^k}{k}\,\frac{t^k-Q^k}{1-Q^k}\,\big(Q^{k\lambda_i}-1\big)\,t^{-ik} .
\ee
The prefactor $\HI_N/\HI_\infty$ in (\ref{eq:boxsum}) can be written in the same form,
\be
\frac{\HI_N}{\HI_\infty}=\frac{(tT;t)_\infty}{(QT;Q)_\infty}=\exp\Big(\sum_{k\ge1}\frac{T^k}{k}\,\frac{t^k-Q^k}{1-Q^k}\,\frac{1}{t^k-1}\Big) .
\ee

Summing (\ref{eq:first-exp}) over the rows of $\lambda$ and adding the exponent of the prefactor gives
\be
\sum_{k\ge1}\frac{T^k}{k}\,\frac{t^k-Q^k}{1-Q^k}\Big[\sum_{i=1}^{\ell(\lambda)}\big(Q^{k\lambda_i}-1\big)t^{-ik}+\frac1{t^k-1}\Big],
\ee
which is the exponent of $\Phi_\lambda(T)$ in (\ref{eq:gas}), with $p_k(\mathsf s_\lambda)$ as given after (\ref{eq:gas}). Hence the prefactor
times the product over the boxes is $\Phi_\lambda(T)$,
\be
\label{eq:Phiprod}
\Phi_\lambda(T)=\frac{(tT;t)_\infty}{(QT;Q)_\infty}\prod_{(i,j)\in\lambda}\frac{1-Q^{j-1}t^{1-i}\,T}{1-Q^{j}t^{-i}\,T} ,
\ee
and (\ref{eq:boxsum}) becomes (\ref{eq:gas}).

\paragraph{The one-giant letter.} We now show that $p_k(\mathsf s_\lambda)$ is a power sum, as stated after (\ref{eq:gas}), so that $\Phi_\lambda$ is a
plethystic exponential: this is the free gas of giants of section~\ref{sec:half}. For $|t|>1$, the power sums of the variables $Q^{\lambda_i}t^{-i}$, $i\ge1$, are
\be
\sum_{i\ge1}\big(Q^{\lambda_i}t^{-i}\big)^k=\sum_{i=1}^{\ell(\lambda)}\big(Q^{k\lambda_i}-1\big)t^{-ik}+\sum_{i\ge1}t^{-ik}
=\sum_{i=1}^{\ell(\lambda)}\big(Q^{k\lambda_i}-1\big)t^{-ik}+\frac{1}{t^k-1} .
\ee
 The first term is the contribution of the lines, and the second gives the half-index without lines. For $|t|<1$ the
right-hand side is the definition of $p_k(\mathsf s_\lambda)$.
Hence, with the plethystic exponential (\ref{eq:PE}),
\be
\Phi_\lambda(T)=\mathrm{PE}\Big[\,T\,\frac{t-Q}{1-Q}\sum_{i\ge1}Q^{\lambda_i}t^{-i}\Big] .
\ee
 The argument of the plethystic exponential, $T\,\frac{t-Q}{1-Q}\sum_iQ^{\lambda_i}t^{-i}$, is the weight of a single giant in the gas, which we call the one-giant letter. The lines enter only through it, by shifting the variable of row $i$ from $t^{-i}$ to $Q^{\lambda_i}t^{-i}$. For $\lambda=\emptyset$ the letter
is $T\,\frac{t-Q}{1-Q}\,\frac{1}{t-1}=T\,I_1$, with $I_1$ the index on one giant (\ref{eq:I1I2}), that of the half-index without lines. The gas is free in the sense that $\log\Phi_\lambda$ contains only this letter and its images under $t,Q,T\to t^k,Q^k,T^k$, with no term that couples the giants. Like the indices on the giants, the letter is defined by continuation from $|t|>1$ and is not a positive counting function.

\paragraph{The rank enters only through $T=t^N$.}
In (\ref{eq:boxsum}) only the $\lambda$ with $\ell(\lambda)\le N$ appear, since $P_\lambda$ vanishes on $U(N)$ for $\ell(\lambda)>N$. The sum can
nevertheless be extended to all $\lambda\vdash n$: for $\ell(\lambda)>N$ the box $(N+1,1)$ gives the factor $1-t^0=0$ in (\ref{eq:Phiprod}) at $T=t^N$,
while for $\ell(\lambda)\le N$ no factor vanishes or diverges when $|t|,|Q|<1$. In this form $N$ enters (\ref{eq:gas}) only through $T=t^N$,
and the expansion in powers of $T$, with coefficients independent of $N$, is the expansion in the number of giants (\ref{eq:braneGGE}).
This holds for generic $Q$ and $t$. At special points a denominator of a box below row $N$ can vanish as well, as at $Q=t^2$ for the
box $(N+2,1)$: the terms with $\ell(\lambda)>N+1$ are then of the form $0/0$, and the sum cannot be extended. The correct result is still
(\ref{eq:boxsum}), with $\ell(\lambda)\le N$, as in (\ref{eq:N4fermi}). Since $\ell(\lambda)\le n$, this happens only for $N\le n-2$, which is
why at $Q=t^2$ the expansion in giants (\ref{eq:braneN4}) holds for $N\ge n-1$.

\paragraph{The Fredholm determinant at the unrefined point.} We derive (\ref{eq:N4fred}). Keep only $a=a_1$ and $b=b_1$ in Theorem~\ref{thm:general} at $u=0$, $t=q$, $Q=q^2$. The free-string factor is $e^{ab\,f_1}$ with $f_1=1+q$, and the insertion on the giants is $\exp\big(-(1-q^2)\,q^{-1/2}(a\,\Tr V^{-1}+b\,\Tr V)\big)$. The measure of (\ref{eq:MQM}) depends only on the ratios of the eigenvalues, so only the terms with equal powers of $a$ and $b$ contribute, and the insertion can be replaced by $\prod_ae^{c(z_a+1/z_a)}$ with $c^2=(1-q^2)^2ab/q$. By the Cauchy determinant identity the measure of (\ref{eq:MQM}) is
\be
\frac{\prod_{a\ne b}(1-z_a/z_b)}{\prod_{a,b}(1-Q\,z_a/z_b)}=Q^{-K(K-1)/2}\,\det_{a,b}\Big[\sum_{i\ge0}Q^i\,(z_a/z_b)^i\Big],
\ee
and Andr\'eief's identity \cite{Andreief:1886,Forrester:2018Andreief} gives
\be
\mc Z_K\Big[\prod_ae^{c(z_a+1/z_a)}\Big]=Q^{-K(K-1)/2}\sum_{0\le i_1<\dots<i_K}Q^{\,i_1+\dots+i_K}\,\det_{a,b}I_{i_a-i_b}(2c),
\ee
since the Laurent coefficients of $e^{c(z+1/z)}$ are the modified Bessel functions $I_k(2c)$. With (\ref{eq:MQM}) and $Q=q^2$, the term with $K$ giants is $(-1)^Kq^{K(N+1)}$ times the sum of the principal minors of order $K$ of the matrix $q^{2i}\,I_{i-j}(2c)$, and the sum over $K$ is the determinant of (\ref{eq:N4fred}). The range $n\le N+1$ is that of (\ref{eq:braneN4}).

\bibliography{MB-Biblio}
\bibliographystyle{JHEP}
\end{document}